\documentclass[12pt]{article}

\usepackage[T1]{fontenc}
\usepackage{amsmath,amssymb,amsthm,amsfonts}
\usepackage{mathtools}

\usepackage{graphicx,epsfig,float,rotating}
\usepackage{caption}
\usepackage{subfigure}

\usepackage{booktabs,multirow,array,threeparttable}
\usepackage{nicefrac,eurosym}
\usepackage{setspace}

\usepackage[table]{xcolor}
\usepackage{soul}
\usepackage{sgame}

\usepackage{tikz}
\usetikzlibrary{
  arrows.meta,
  positioning,
  bending,
  shapes.geometric,
  fit,
  calc
}

\usepackage[textwidth=30mm]{todonotes}
\usepackage{natbib}
\usepackage{geometry}
\usepackage{kpfonts}
\usepackage[shortlabels]{enumitem}
\usepackage{needspace}

\usepackage{hyperref}

\setlist[enumerate,1]{label=(\roman*)}
\setlist[enumerate,2]{label=(\alph*)}

\allowdisplaybreaks
\hypersetup{
  colorlinks=true,
  linkcolor=blue,
  citecolor=blue,
  urlcolor=blue,
  hypertexnames=false,
  bookmarksnumbered=true,
  bookmarksdepth=2,
  pdftitle={Memory-based Algorithmic Collusion},
  pdfauthor={Hongye Liu, Zhang Xu, and Wei Zhao}
}

\bibpunct[: ]{(}{)}{;}{a}{}{,}

\newtheorem{theorem}{Theorem}
\newtheorem{lemma}{Lemma}

\newtheorem{claim}{Claim}

\newtheorem{corollary}{Corollary}

\newtheorem{definition}{Definition}
\newtheorem{example}{Example}

\newtheorem{proposition}{Proposition}
\newtheorem{remark}{Remark}

\newcommand{\Y}[1]{\cellcolor{yellow!30}#1}

\newsavebox{\qpairbox}

\newcommand{\Qpanel}[2]{%
  \begin{array}{c}
    \text{\footnotesize #1}\\[2pt]
    \begin{array}{c|cc}
      m & C & D\\
      \hline
      #2
    \end{array}
  \end{array}%
}

\newcommand{\Qpair}[4]{%
  \begingroup
  \setlength{\arraycolsep}{3pt}%
  \renewcommand{\arraystretch}{1.30}%
  \sbox{\qpairbox}{%
    \small
    \(
      \Qpanel{#1}{#2}
      \;\longrightarrow\;
      \Qpanel{#3}{#4}
    \)%
  }%
  \ifdim\wd\qpairbox>\dimexpr\linewidth-3.1em\relax
    \resizebox{\dimexpr\linewidth-3.1em\relax}{!}{%
      \usebox{\qpairbox}%
    }%
  \else
    \usebox{\qpairbox}%
  \fi
  \endgroup
}

\definecolor{accent}{gray}{0.16}
\definecolor{diagramink}{gray}{0}
\definecolor{experimentink}{gray}{0}

\tikzset{
  memory/.style={
    draw=diagramink,
    fill=none,
    semithick,
    ellipse,
    minimum width=10mm,
    minimum height=7mm,
    inner sep=2pt
  },
  transition/.style={
    -{Stealth[length=1.8mm]},
    semithick,
    draw=diagramink
  },
  experiment/.style={
    transition,
    draw=experimentink
  },
  pathlabel/.style={
    font=\footnotesize,
    fill=none,
    inner sep=1pt,
    text=diagramink
  },
  stop/.style={
    draw=diagramink,
    fill=none,
    rounded corners=2pt,
    align=center,
    inner xsep=6pt,
    inner ysep=4pt
  },
  every loop/.style={
    min distance=8mm
  }
}

\newcounter{proofstage}
\newcommand{\proofstep}[3]{%
  \par\addvspace{9pt}\Needspace{5\baselineskip}%
  \setcounter{proofstage}{\numexpr#1-1\relax}\refstepcounter{proofstage}\label{#2}%
  \noindent\textbf{Step #1.\enspace #3}\par\nobreak\vspace{2pt}\ignorespaces}
\newcounter{proofsubpart}[proofstage]
\renewcommand{\theproofsubpart}{\theproofstage-\Alph{proofsubpart}}
\newcommand{\proofpart}[2]{%
  \par\addvspace{4pt}\Needspace{2\baselineskip}%
  \refstepcounter{proofsubpart}\label{#1}%
  \noindent\textbf{\theproofsubpart.\if\relax\detokenize{#2}\relax\else\enspace #2.\fi}\enspace\ignorespaces}

\title{Memory-based Algorithmic Collusion\thanks{We thank Giacomo Calzolari for his encouragement at the early stage of the paper. All errors are ours.}}
\author{
Hongye Liu\thanks{School of Economics and Management, Tsinghua University, email: \href{mailto:liuhongy25@mails.tsinghua.edu.cn}{liuhongy25@mails.tsinghua.edu.cn}} \and
Zhang Xu\thanks{School of Economics, Renmin University of China, email: \href{mailto:xuzhang@ruc.edu.cn}{xuzhang@ruc.edu.cn}} \and Wei Zhao\thanks{
School of Economics and Management, Tsinghua University, email: \href{mailto:zhaowei@sem.tsinghua.edu.cn}{zhaowei@sem.tsinghua.edu.cn}}}
\date{\today\\ Latest Version: \href{https://xz-econ.github.io/Papers/MbAC.pdf}{Click Here}}

\begin{document}

\maketitle

\begin{abstract}
Two players in a repeated prisoner's dilemma use finite-precision Q-learning to estimate the returns to cooperation and defection after each action pair. We give conditions on payoffs, the discount factor, and the learning rate under which mutual cooperation has positive limiting stationary frequency as experimentation vanishes. This paper justifies \cite{Calvano2020}'s concern on price history in algorithmic collusion. 
\end{abstract}

\section{Introduction}

Algorithmic collusion is a new form of tacit collusion that can emerge when firms’ pricing algorithms interact without explicit communication. In the pricing experiments of \citet{Calvano2020}, two Q-learning algorithms learn to sustain high prices through punishment. Undercutting triggers a price war, followed by a gradual return to high prices. However, traditional game-theoretic arguments based on best responses leave open how nonstrategic agents learn such a punishment strategy. In their simulations, \citet{abadaLambin2023} find that even deviations toward the cartel outcome can lead to losses, raising the question of whether punishment is what sustains the apparent collusion.

In this paper, we show that, under certain conditions, introducing one period of memory allows two Q-learning players to sustain collusion in the long run. As exploration vanishes, mutual cooperation retains positive limiting stationary frequency. We show that punishment is necessary for pure cooperation to survive unilateral experiments and that pure mutual defection ($DD$) is transient at order two. Previous work on memoryless Q-learning finds that, under uniform exploration, the competitive Nash outcome is the unique stochastically stable outcome in the games studied \citep{waltman2007theoretical,dolgopolov2024reinforcement,xuZhaoMemoryless}. Taken together, these results identify punishment as a key mechanism through which memory can sustain long-run collusion.

\paragraph{Related Literature.}

Work on algorithmic collusion distinguishes high prices sustained by punishment from high prices that reflect limited exploration \citep{Calvano2020,abadaLambin2023,calvano2023genuine}. With memoryless learning and uniform exploration, mutual defection is uniquely selected in the prisoner's dilemma when players update from current payoffs \citep{waltman2007theoretical,dolgopolov2024reinforcement}. With discounted profits, \citet{xuZhaoMemoryless} obtain competitive Nash selection in a class of Bertrand-style games. Related work studies commitment to pricing rules \citep{lambaZhukPricing} and the conditions under which learners acquire particular policies \citep{bertrand2025self,possnigMonitoring,askenaziBounds}. Our result concerns the long-run frequency of cooperation when learning continues and the players may start anywhere in the communicating class.

Our contribution to the stochastic stability literature is to use order-$k$ recurrent classes to identify which outcomes receive positive limiting probability. The construction builds on resistance trees \citep{young1993evolution}, transitions on different time scales \citep{tsitsiklis1989markov}, and adjustment through intermediate classes \citep{ellison2000basins}. At each order, the stochastically stable states form the union of the classes that minimize the tree cost. If every class at a given order contains an outcome, that outcome has positive limiting probability. For mutual cooperation, order two suffices.

\section{Learning and the Main Result}

\subsection{The Learning Process}
\paragraph{Actions and payoffs.}
At each date \(t=0,1,\ldots\), the two players simultaneously choose whether to cooperate (\(C\)) or defect (\(D\)). The action set is \(\mathcal A=\{C,D\}\), and the action pair is \(\boldsymbol a_t=(a_{1,t},a_{2,t})\). If \(\tilde\pi_{ab}\) is the original stage payoff from choosing \(a\) against \(b\), normalizing the payoffs at \(DD\) and \(CC\) to zero and one gives
\[
 \rho_C=\frac{\tilde\pi_{CD}-\tilde\pi_{DD}}{\tilde\pi_{CC}-\tilde\pi_{DD}}<0,\qquad
 \rho_D=\frac{\tilde\pi_{DC}-\tilde\pi_{DD}}{\tilde\pi_{CC}-\tilde\pi_{DD}}>1 .
\]
Table~\ref{tab:model} reports the normalized payoffs $(\pi_1(\boldsymbol a),\pi_2(\boldsymbol a))$.

\begin{table}[H]
\centering\small
\caption{Normalized Stage Payoffs}\label{tab:model}
\begin{tabular}{@{}lcc@{}}\toprule
 & \multicolumn{2}{c}{Player 2}\\
 Player 1 & \(C\) & \(D\)\\\midrule
 \(C\)&\((1,1)\)&\((\rho_C,\rho_D)\)\\
 \(D\)&\((\rho_D,\rho_C)\)&\((0,0)\)\\\bottomrule
\end{tabular}
\end{table}

\paragraph{Memory and Q-values.}
The \textbf{\emph{state}} before the date-\(t\) decision is \(x_t=(m_t,\mathbf Q_{1,t},\mathbf Q_{2,t})\). The \textbf{\emph{public memory}} is \(m_t=\boldsymbol a_{t-1}\) for \(t\ge1\), with \(m_0\) given. Write \(m(x)\) for the memory in state \(x\). Player \(i\)'s \textbf{\emph{Q-matrix}} has one row for each memory and one column for each action. Her \textbf{\emph{Q-value}} \(Q_{i,t}(m,b)\) estimates the discounted return from choosing \(b\) after \(m\). We call \(Q_{i,t}(m,C)\) and \(Q_{i,t}(m,D)\) her \textbf{\emph{$C$-value}} and \textbf{\emph{$D$-value}} at \(m\). When the date is clear, we write \(Q_i(m,b)\).

\paragraph{Updating.}
Fix a \textbf{\emph{learning rate}} $\alpha\in(0,1)$ and a \textbf{\emph{discount factor}} $\delta\in(0,1)$. After the players choose $\boldsymbol a_t$, the next memory is $m_{t+1}=\boldsymbol a_t$. The \textbf{\emph{asynchronous Q-learning update}} of \citet{watkins1992q} changes only the entry for the action taken at $m_t$. In exact arithmetic,
\begin{equation}\label{eq:update}
 Q_{i,t+1}(m_t,a_{i,t})=(1-\alpha)Q_{i,t}(m_t,a_{i,t})
 +\alpha\Bigl(\pi_i(\boldsymbol a_t)+\delta\max_{b\in\mathcal A}Q_{i,t}(m_{t+1},b)\Bigr).
\end{equation}
We use \eqref{eq:update} for the Q-value calculations below. The results apply to every sufficiently precise finite-state implementation specified in Appendix~\ref{app:finite-grid}. Write $x_{t+1}=\Phi_{\boldsymbol a_t}(x_t)$ for the state transition in that process.

\paragraph{Greedy play and experiments.}
At state \(x\), player \(i\) selects her \textbf{\emph{greedy action}} by maximizing \(Q_i(m(x),b)\) over \(b\in\mathcal A\), breaking ties according to her fixed priority. Write \(\sigma_i^0(b\mid x)\) for the resulting choice probability. Switching to the other action is an \textbf{\emph{experiment}}. Its probability \(\varepsilon\in[0,1]\) is the \textbf{\emph{exploration rate}}. The players draw independently whether to experiment at each date, using fresh draws across dates.\footnote{Uniform exploration over both actions at rate \(2\varepsilon\) gives the same choice probabilities for \(0\le\varepsilon\le1/2\).} With \(\bar C=D\) and \(\bar D=C\), the choice probabilities and the entries of the \textbf{\emph{transition matrix}} \(\mathbf P_\varepsilon\) are
\[
 \sigma_i^\varepsilon(b\mid x)=(1-\varepsilon)\sigma_i^0(b\mid x)+\varepsilon\sigma_i^0(\bar b\mid x),
 \qquad
 P_\varepsilon(x,y)=\sum_{\boldsymbol a:\,\Phi_{\boldsymbol a}(x)=y}
              \prod_{i=1}^2\sigma_i^\varepsilon(a_i\mid x).
\]

\paragraph{Stationary cooperation.}

For every \(\varepsilon\in(0,1)\), each action pair has positive probability at every state. The finite Markov chain with transition matrix \(\mathbf P_\varepsilon\) therefore has the same closed communicating classes for all such \(\varepsilon\). Fix any such class \(\mathcal X\). Let \(\mu_\varepsilon\) denote the unique \textbf{\emph{stationary distribution}} of the chain restricted to \(\mathcal X\). The stationarity equations have polynomial coefficients in \(\varepsilon\). Thus each stationary probability is a bounded rational function of \(\varepsilon\), and the limit \(\mu_0=\lim_{\varepsilon\downarrow0}\mu_\varepsilon\) exists. A state \(x\in\mathcal X\) is \textbf{\emph{stochastically stable}} if \(\mu_0(x)>0\). This is a \textbf{global} criterion within $\mathcal X$ because every initial state in that class yields the same stationary frequencies.

Today's action pair is tomorrow's memory. Thus the \textbf{\emph{stationary frequency of mutual cooperation}} and its limit are
\[
 \mu_\varepsilon(CC)
 =\sum_{x\in\mathcal X:\,m(x)=CC}\mu_\varepsilon(x),
 \qquad
 \mu_0(CC)=\lim_{\varepsilon\downarrow0}\mu_\varepsilon(CC).
\]

\subsection{Positive Limiting Cooperation}

On the cycle \(DD\to CC\to DD\), the discounted returns from \((DD,C)\) and \((CC,D)\) are \(1/(1-\delta^2)\) and \(\delta/(1-\delta^2)\), respectively. Consider the vector of differences between these cycle returns and the current Q-values, in the same order. Suppose both cycle actions are greedy at the corresponding successor memories. One traversal then multiplies this vector by
\begin{equation}\label{eq:replay-matrix}
 \mathbf M=
 \begin{pmatrix}
  1-\alpha & \alpha\delta\\
  \alpha(1-\alpha)\delta & 1-\alpha+\alpha^2\delta^2
 \end{pmatrix}.
\end{equation}
For $n\ge1$, the entry \((\mathbf M^n)_{21}\) gives the change in the \(D\)-value at \(CC\) after \(n\) traversals per unit change in the initial \(C\)-value at \(DD\), holding the initial \(D\)-value at \(CC\) fixed. Since \(\mathbf M\) is nonnegative and both row sums are below one, \((\mathbf M^n)_{21}\) tends to zero. Its maximum over integers $n\ge1$ is attained because $(\mathbf M)_{21}>0$.

\begin{theorem}[Positive limiting cooperation]\label{thm:main}
In every closed communicating class $\mathcal X$ of the finite-state learning process with $0<\varepsilon<1$, the limiting stationary frequency of mutual cooperation satisfies \(\mu_0(CC)>0\) whenever
\begin{gather}
 \rho_D<1-\delta\rho_C,
 \qquad
 \alpha+(1-\alpha)\rho_C>0,
 \label{eq:main-pay}\\
 \frac{(2-\alpha)\alpha(1+\delta-\rho_C)}
      {1-\alpha\delta^3}
 <1+\delta-\rho_D,
 \label{eq:main-stay}\\
 \max_{n\ge1}(\mathbf M^n)_{21}
 \left(\frac{1}{1-\delta^2}-\rho_C\right)
 >\frac{\delta}{1+\delta}-\rho_C.
 \label{eq:main-enter}
\end{gather}
\end{theorem}

\begin{remark}[Two sufficient parameter regions]\label{rem:payoff-regions}
Suppose $\rho_C>-\alpha/(1-\alpha)$.
\begin{enumerate}
\item Mutual cooperation has positive limiting frequency whenever
\begin{equation}\label{eq:small-learning-strip}
 \alpha\le0.1,\qquad \delta\ge0.7,\qquad
 \rho_D<1-\delta\rho_C .
\end{equation}
\item Fix $\alpha,\rho_C,\rho_D$ satisfying
\[
 \rho_D<1-\rho_C,\qquad
 \alpha(2-\alpha)(2-\rho_C)<(1-\alpha)(2-\rho_D).
\]
Then $\mu_0(CC)>0$ for all $\delta$ sufficiently close to one.
\end{enumerate}
\end{remark}

\begin{remark}[Random tie-breaking]\label{rem:random-ties}
Under {\upshape\textbf{\emph{full-support tie-breaking}}}, each player assigns positive probability to every maximizing action at a tie. The players draw independently conditional on the state. Fix these probabilities across dates and exploration rates. For fixed $\rho_C,\rho_D$, Theorem~\ref{thm:main} continues to hold outside the finite set of discount factors characterized in Appendix~\ref{sec:prescribed}.
\end{remark}

\begin{remark}[Stationary frequencies]\label{rem:stationary-frequencies}
Fix a constant exploration rate $\varepsilon\in(0,1)$ and an initial state $x_0\in\mathcal X$. By the finite-chain ergodic theorem \citep[Theorem~1.10.2]{norris},
\[
 \begin{aligned}
 \frac1T\sum_{t=0}^{T-1}\mathbf{1}\{x_t=y\}
    &\xrightarrow[T\to\infty]{\mathrm{a.s.}}\mu_\varepsilon(y)
        &&(y\in\mathcal X),\\
 \frac1T\sum_{t=0}^{T-1}\mathbf{1}\{m_t=CC\}
    &\xrightarrow[T\to\infty]{\mathrm{a.s.}}\mu_\varepsilon(CC),
        &&\mu_\varepsilon(CC)=\sum_{y:\,m(y)=CC}\mu_\varepsilon(y).
 \end{aligned}
\]
Theorem~\ref{thm:main} gives $\lim_{\varepsilon\downarrow0}\mu_\varepsilon(CC)=\mu_0(CC)>0$. Both frequency limits also hold when a deterministic schedule $\varepsilon_t\in[0,1]$ converges to $\varepsilon\in(0,1)$ (Appendix~\ref{app:positive-exploration}). A small positive exploration rate can persist through most of training.\footnote{For example, \cite{mnih2015human} lower the exploration rate to $0.1$ over the first million frames and hold it there for the remaining 49 million.}
\end{remark}

\paragraph{Time-decaying exploration.}
An alternative to keeping exploration at a small positive rate is to let $\varepsilon_t$ tend to zero. For example, the exponential schedule $\varepsilon_t=\varepsilon_0 e^{-\beta t}$, with $0<\varepsilon_0<1$ and $\beta>0$, has the form used by \citet{Calvano2020}. The rate of decay matters for the frequency of cooperation in an individual simulation.

Write $\Pr(\,\cdot\mid x_0)$ for probability conditional on the learning process starting at $x_0$.

\begin{corollary}[Declining exploration]\label{cor:cooling}
Under the hypotheses of Theorem~\ref{thm:main}, fix an initial state $x_0\in\mathcal X$ and an eventually positive deterministic exploration rate $\varepsilon_t\to0$. All rate bounds are for sufficiently large $t$.
\begin{enumerate}
\item {\upshape\textbf{Fast decay.}} If $\varepsilon_t\le c\,t^{-\lambda}$ for some $c\ge1$ and $\lambda>1/2$, then for each $m\in\{CC,DD\}$,
\[
 \Pr\!\left(
   \lim_{T\to\infty}\frac1T\sum_{t=0}^{T-1}\mathbf{1}\{m_t=m\}=1
   \,\middle|\, x_0
 \right)>0.
\]

\item {\upshape\textbf{Slow decay.}} If $\varepsilon_t$ is eventually nonincreasing and $c^{-1}t^{-\lambda}\le\varepsilon_t\le c\,t^{-\lambda}$ for some $c\ge1$ and $0<\lambda\le1/2$, then
\[
 \Pr\!\left(
   \liminf_{T\to\infty}\frac1T\sum_{t=0}^{T-1}\mathbf{1}\{m_t=CC\}>0
   \,\middle|\, x_0
 \right)=1.
\]
\end{enumerate}
\end{corollary}

With fast decay, two simulations from the same initial state can have opposite long-run outcomes. The frequency of $CC$ tends to one with positive probability, as does the frequency of $DD$. Under exponential decay, each outcome can persist in every period after a finite date with positive probability.

With slow decay, for example $\varepsilon_t=\varepsilon_0/\sqrt{t}$ for $t\ge1$, the lower limiting frequency of $CC$ is positive on almost every sample path from every $x_0\in\mathcal X$. Thus a limiting $DD$ frequency of one has probability zero. Appendix~\ref{app:cooling} gives the exact condition $\sum_t\varepsilon_t^2=\infty$ for this exclusion under eventually positive, nonincreasing schedules tending to zero. Part~\textup{(ii)} leaves open whether the frequency of $CC$ converges to one with positive probability.

\cite{pak2008stochastic} shows that sufficiently slow decay yields convergence of the date-$t$ state distribution to $\mu_0$. Our second-order analysis establishes that the support of $\mu_0$ includes a state with memory $CC$. With only partial information about the stable states and the costs of moving between their classes, applying such a bound here may require very slow decay.

\section{Recurrent Classes by Order}\label{sec:orders}

\paragraph{Paths and resistance.}
The \textbf{\emph{one-period resistance}} is the minimum number of experiments that produce a transition,
\[
 r(x,x')=\min_{\boldsymbol a:\,\Phi_{\boldsymbol a}(x)=x'}
 \sum_{i=1}^2\mathbf{1}\{\sigma_i^0(a_i\mid x)=0\},
 \qquad \min\varnothing=\infty .
\]
A directed \textbf{\emph{edge}} $x\to x'$ exists exactly when $r(x,x')<\infty$. For such an edge, independence of experiments gives $0<\lim_{\varepsilon\downarrow0}\varepsilon^{-r(x,x')}P_\varepsilon(x,x')<\infty$. A \textbf{\emph{path}} $\operatorname{path}(x,x')=(x_0,\ldots,x_T)$ is a finite vertex sequence with $x_0=x$, $x_T=x'$, and an edge $x_t\to x_{t+1}$ for each $0\le t<T$. The \textbf{\emph{path cost}} is $\sum_{t=0}^{T-1}r(x_t,x_{t+1})$. A \textbf{\emph{simple path}} visits no vertex twice. A \textbf{\emph{closed path}} has $x_T=x_0$ and $T\ge1$.

In any directed graph $\mathcal G$, write $y\leadsto_{\mathcal G}y'$ if a path from $y$ to $y'$ exists, allowing a path of length zero. Then $y'$ is \textbf{\emph{reachable}} from $y$. A nonempty vertex set $\mathcal C$ is a \textbf{\emph{closed communicating class}} if
\[
 \{y':y\leadsto_{\mathcal G}y'\}=\mathcal C
 \qquad\text{for every }y\in\mathcal C .
\]

\paragraph{Greedy play.}
Under \textbf{\emph{greedy play}} ($\varepsilon=0$), the transition graph is
\[
 \mathcal G_0=(\mathcal X,\mathcal E_0),\qquad
 \mathcal E_0=\{(x,x')\in\mathcal X^2:P_0(x,x')>0\}=\{(x,x')\in\mathcal X^2:r(x,x')=0\}.
\]
Its closed communicating classes are the \textbf{\emph{zero-order recurrent classes}}. Write $\mathcal R_0$ for their family. For $X_0\in\mathcal R_0$ and initial state $x_0\in\mathcal X$, closure gives $\lim_{t\to\infty}\Pr(x_t\in X_0\mid x_0)>0$ under greedy play exactly when $x_0\leadsto_{\mathcal G_0}x$ for some $x\in X_0$. If the initial distribution has full support on $\mathcal X$, every zero-order recurrent class therefore has positive limiting probability.

\paragraph{One experiment.}
A \textbf{\emph{single perturbation}} begins when exactly one player experiments in a zero-order recurrent class. Both players then follow their greedy actions until the next visit to a zero-order recurrent class. We call this continuation \textbf{\emph{greedy recovery}}. Leaving $X_0\in\mathcal R_0$ requires at least one experiment. The \textbf{\emph{first-order resistance}} $r_1$ allows one free experiment to leave $X_0$ and counts any further experiments on the path.

In all path minima below, $\min\varnothing=\infty$. Choose one state in each zero-order recurrent class. For distinct $X_0,X'_0\in\mathcal R_0$, let $\operatorname{path}(X_0,X'_0)=(x_0,\ldots,x_T)$ range over simple paths between their chosen states with no chosen state in the interior. Define
\[
 r_1(X_0,X'_0)=\min_{\operatorname{path}(X_0,X'_0)}
             \left\{\sum_{t=0}^{T-1}r(x_t,x_{t+1})-1\right\}.
\]
Since any two states in $X_0$ communicate at zero cost, $r_1(X_0,X'_0)=0$ exactly when one experiment followed by greedy recovery can take play from $X_0$ to $X'_0$. Set
\[
 \mathcal G_1=(\mathcal R_0,\mathcal E_1),\qquad
 \mathcal E_1=\{(X_0,X'_0)\in\mathcal R_0^2:X_0\ne X'_0,\ r_1(X_0,X'_0)=0\}.
\]
For each closed communicating class of $\mathcal G_1$, the union of its vertices is a \textbf{\emph{first-order recurrent class}}. These unions form $\mathcal R_1$.

\paragraph{Two experiments.}
A \textbf{\emph{cost-two perturbation}} uses two experiments between a visit to a zero-order recurrent class and the first subsequent visit to any zero-order recurrent class. The experiments may be simultaneous or occur at different dates before recovery.

A first-order recurrent class $X_1$ is closed under moves with $r_1=0$. Its first exit therefore has $r_1\ge1$. The \textbf{\emph{second-order resistance}} allows one \textbf{additional} free experiment to leave $X_1$, beyond the one already allowed by $r_1$ to leave a zero-order recurrent class. Choose one zero-order recurrent class in each member of $\mathcal R_1$. For distinct $X_1,X'_1\in\mathcal R_1$, let $\operatorname{path}(X_1,X'_1)=(X_0^0,\ldots,X_0^T)$ range over the simple paths of finite $r_1$ between their chosen classes, with no chosen class in the interior. Then
\[
 r_2(X_1,X'_1)
 =\min_{\operatorname{path}(X_1,X'_1)}
    \left\{\sum_{t=0}^{T-1}r_1(X_0^t,X_0^{t+1})-1\right\}.
\]
A single experiment may take play outside $X_1$ during recovery, but the next zero-order recurrent class then lies in $X_1$. Hence a first exit to a zero-order recurrent class outside $X_1$ using exactly two experiments has $r_1=2-1=1$. If the experiments occur at distinct dates, there can be no visit to a zero-order recurrent class between them. Such a visit would split the path into two single perturbations, both of which recover in $X_1$. If recovery ends in a zero-order recurrent class outside every first-order recurrent class, successive single perturbations can reach a first-order recurrent class. Each such move has $r_1=0$. If the path reaches $X'_1\ne X_1$, its total in the minimum for $r_2(X_1,X'_1)$ is $(2-1)+0-1=0$. For the interpretation conditional on departure, see \cite{ellison2000basins}.

\paragraph{Higher orders.}
For $k\ge1$, the \textbf{\emph{order-$k$ resistance}} $r_k$ assigns each ordered pair of distinct members of $\mathcal R_{k-1}$ a value in $\mathbb Z_{\ge0}\cup\{\infty\}$. Given $r_k$, form
\[
 \begin{aligned}
  \mathcal E_k&=\{(X_{k-1},X'_{k-1})\in\mathcal R_{k-1}^2:
              X_{k-1}\ne X'_{k-1},\ r_k(X_{k-1},X'_{k-1})=0\},\qquad
  \mathcal G_k=(\mathcal R_{k-1},\mathcal E_k),\\
  \mathcal R_k&=\left\{\bigcup_{X_{k-1}\in\mathcal C}X_{k-1}:
          \mathcal C\text{ is a closed communicating class of }\mathcal G_k\right\}.
 \end{aligned}
\]
The order-$(k-1)$ recurrent classes whose union forms $X_k$ are its \textbf{\emph{constituents}}. Choose one constituent $X_{k-1}$ from each $X_k\in\mathcal R_k$. For distinct $X_k,X'_k$, let $\operatorname{path}(X_k,X'_k)=(X_{k-1}^0,\ldots,X_{k-1}^T)$ range over simple paths of finite $r_k$ between their chosen constituents with no chosen constituent in the interior. Define
\begin{equation}\label{eq:graph-resistance}
 r_{k+1}(X_k,X'_k)
   =\min_{\operatorname{path}(X_k,X'_k)}
        \left\{\sum_{t=0}^{T-1}r_k(X_{k-1}^t,X_{k-1}^{t+1})-1\right\}.
\end{equation}
Every such path must leave $X_k$. By closure, its first exit has $r_k\ge1$. Subtracting one allows the first unit of resistance on that exit. Thus $r_{k+1}(X_k,X'_k)=0$ exactly when an admissible path has $r_k=1$ on its first exit and $r_k=0$ on every other edge. \citet{tsitsiklis1989markov} gives a related recursion in terms of transition-probability exponents.

\begin{definition}[Recurrent classes by order]\label{def:order-k-graph}\label{def:orders}
For $k\ge0$, the members of $\mathcal R_k$ are the {\upshape\textbf{\emph{order-$k$ recurrent classes}}}.
\end{definition}
A path in $\mathcal G_k$ \textbf{\emph{reaches}} $X_k\in\mathcal R_k$ if it ends at a constituent of $X_k$ ($k\ge1$). Individual positive path resistances may depend on the chosen constituents. The graphs $\mathcal G_k$ and families $\mathcal R_k$ are independent of these choices (Appendix~\ref{app:chosen-constituents}).

\begin{lemma}[Stationary support]\label{lem:support}
For every $k\ge0$,
\[
 \mu_0\!\left(\bigcup_{X_k\in\mathcal R_k}X_k\right)=1.
\]
If $X_k\in\mathcal R_k$ and $\mu_0(X_k)>0$, then $\mu_0(x)>0$ for every $x\in X_k$.
\end{lemma}

\paragraph{Perturbation and recovery.}
For $k\ge1$, a path realizing an edge from $X_k$ in $\mathcal G_{k+1}$ may begin with moves in $\mathcal E_k$ within $X_k$. Its first exit has $r_k=1$, and all subsequent moves lie in $\mathcal E_k$ until the path reaches another order-$k$ recurrent class. For $k\ge2$, each move in $\mathcal E_k$ decomposes by the same rule. At $k=1$ each such move consists of one experiment and greedy recovery. A new order-$(k+1)$ move can begin upon reaching the next order-$k$ recurrent class. For distinct $X_1,X'_1\in\mathcal R_1$, $(X_1,X'_1)\in\mathcal E_2$ exactly when a cost-two perturbation from $X_1$ can recover in a zero-order recurrent class from which zero or more single perturbations lead to $X'_1$.

\begin{example}[A six-state chain]\label{ex:six}
For $0<\varepsilon<1/2$, let the transition matrix, with rows and columns ordered from $1$ to $6$, be
\[
 \begin{pmatrix}
 0&1&0&0&0&0\\
 1-\varepsilon&0&\varepsilon&0&0&0\\
 0&\varepsilon&1-2\varepsilon&\varepsilon&0&0\\
 0&0&1-\varepsilon&0&\varepsilon&0\\
 0&0&0&0&1-\varepsilon&\varepsilon\\
 0&\varepsilon^2&0&0&0&1-\varepsilon^2
 \end{pmatrix}.
\]
Here the resistance of a transition with positive probability is the exponent of the lowest power of $\varepsilon$ in that probability. Choose state $2$ in $\{1,2\}$ and constituent $\{3\}$ in $\{1,2,3\}$. To reach $\{6\}$ from $\{1,2,3\}$, take $3\to4\to5$, then $5\to6$. In the reverse direction, take $6\to2$, then $2\to3$. In either direction the two moves have $r_1=2-1=1$ and $r_1=1-1=0$, giving $r_2=1+0-1=0$.
\end{example}

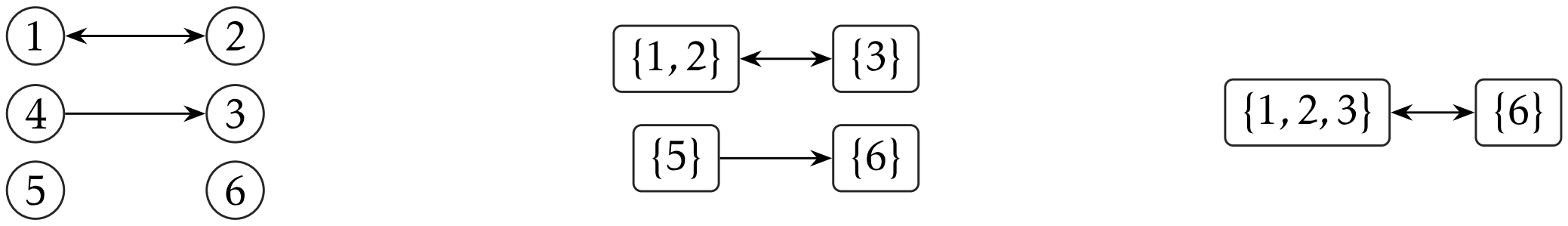
\begin{figure}[H]
\centering
\tikzset{exState/.style={circle,draw=black!85,fill=none,minimum size=5mm,inner sep=1pt,font=\small},
 exUnit/.style={rounded corners=2pt,draw=black!85,fill=none,inner xsep=4pt,inner ysep=3pt,font=\small}}
\subfigure[Order Zero]{\begin{minipage}[b]{.33\linewidth}\centering
\begin{tikzpicture}[>=Stealth,line width=.55pt]
 \path[use as bounding box] (-.6,-1.35) rectangle (2.45,.48);
 \node[exState] (a) at (0,.25) {$1$}; \node[exState] (b) at (1.75,.25) {$2$};
 \node[exState] (d) at (0,-.43) {$4$}; \node[exState] (c) at (1.75,-.43) {$3$};
 \node[exState] (e) at (0,-1.10) {$5$}; \node[exState] (f) at (1.75,-1.10) {$6$};
 \draw[<->] (a)--(b); \draw[->] (d)--(c);
\end{tikzpicture}\par\smallskip
{\footnotesize $\mathcal R_0=\{\{1,2\},\{3\},\{5\},\{6\}\}$}
\end{minipage}}\hfill
\subfigure[Order One]{\begin{minipage}[b]{.32\linewidth}\centering
\begin{tikzpicture}[>=Stealth,line width=.55pt]
 \path[use as bounding box] (-.6,-1.35) rectangle (2.45,.48);
 \node[exUnit] (a) at (0,.05) {$\{1,2\}$}; \node[exUnit] (c) at (1.75,.05) {$\{3\}$};
 \node[exUnit] (e) at (0,-.82) {$\{5\}$}; \node[exUnit] (f) at (1.75,-.82) {$\{6\}$};
 \draw[<->] (a)--(c); \draw[->] (e)--(f);
\end{tikzpicture}\par\smallskip
{\footnotesize $\mathcal R_1=\{\{1,2,3\},\{6\}\}$}
\end{minipage}}\hfill
\subfigure[Order Two]{\begin{minipage}[b]{.32\linewidth}\centering
\begin{tikzpicture}[>=Stealth,line width=.55pt]
 \path[use as bounding box] (-.65,-1.35) rectangle (2.50,.48);
 \node[exUnit] (a) at (0,-.42) {$\{1,2,3\}$}; \node[exUnit] (f) at (1.85,-.42) {$\{6\}$};
 \draw[<->] (a)--(f);
\end{tikzpicture}\par\smallskip
{\footnotesize $\mathcal R_2=\{\{1,2,3,6\}\}$}
\end{minipage}}
\caption{Recurrent Classes in the Six-State Chain. Panel (a) omits the self-loops at $3$, $5$, and $6$.}\label{fig:orders-example}
\end{figure}

\paragraph{Memories in a recurrent class.}
Under fixed action priorities, the states in each zero-order recurrent class form a cycle under greedy play. Its \textbf{\emph{memory cycle}} is the shortest repeating sequence of memories. The cycle is \textbf{\emph{simple}} if no memory repeats before the return. The asymmetric memories are $CD$ and $DC$. For $m\in\{CC,DD\}$, a recurrent class is \textbf{\emph{pure}} $m$ if every state in it has memory $m$. A \textbf{\emph{greedy fixed point}} is a state $x$ with $P_0(x,x)=1$. Each pure $m$ zero-order recurrent class consists of one such state. Indeed, while both players repeat the same action pair, each played Q-value follows a nondecreasing scalar update map. A periodic orbit of such a map is constant.

\paragraph{Proof sketch for Theorem~\ref{thm:main}.}
By Lemma~\ref{lem:support}, it suffices to show that every second-order recurrent class contains a state with memory $CC$. Suppose one did not. Then every first-order recurrent class it contains would avoid $CC$.

Under single perturbations, all such first-order recurrent classes are ruled out except pure $DD$ (Proposition~\ref{prop:avoid}). In particular, on the alternating $CD,DC$ cycle, the inequality $\rho_D+\delta\rho_C<1$ makes a deviation to mutual cooperation profitable on the return path through one period of mutual defection back to alternation. In a pure $DD$ first-order recurrent class, by contrast, either player's unilateral cooperation brings both players back to defection (Proposition~\ref{prop:collusion-defection}).

Two experiments allow both players to cooperate at $DD$. Starting from any pure $DD$ first-order recurrent class, a sequence of such moves leads to a pure $CC$ second-order recurrent class (Proposition~\ref{prop:escape}). On the alternating $DD,CC$ path used in the construction, \eqref{eq:main-enter} makes cooperation overtake defection at $CC$. Once cooperation is established, \eqref{eq:main-stay} preserves the incentive to punish a unilateral deviation and then resume cooperation (Proposition~\ref{prop:pure-cooperation}). A second-order recurrent class that avoided $CC$ would therefore have a path leaving it, contrary to closure.

\section{Characterization of Recurrent Classes}\label{sec:first-order}

A closed path restricts what can be learned at a memory where neither player experiments. This restriction lets us characterize the greedy cycles and, in the next subsection, rule out candidate successors at memories reached during recovery.

\phantomsection\label{pf:greedy-arrow}
\begin{lemma}[Greedy successors on a closed path]\label{cl:arrow}
If player $i$ never experiments at memory $m$ along a closed path, her greedy action at $m$ is constant along that path. In a zero-order recurrent class, each visited memory has a unique greedy successor, and the memory cycle consists of at most four distinct memories.
\end{lemma}
\begin{proof}
At $m$, rank player $i$'s actions lexicographically by Q-value and fixed tie priority. Only the higher-ranked action can be updated. The lower of the two pairs stays fixed unless the ranking reverses, in which case the updated pair becomes the strictly lower minimum. A closed path restores both pairs to their initial values, so the ranking cannot reverse.

On a greedy orbit this holds for both players at every visited memory. Their action pair determines the next memory. The orbit is periodic, so these successors form a cycle of distinct memories in $\{CC,CD,DC,DD\}$.
\end{proof}

\begin{figure}[t]
\centering
\subfigure[One Memory]{\makebox[.238\linewidth][c]{%
\begin{tikzpicture}
\path[use as bounding box] (-1.37,-.98) rectangle (1.37,1.1);
\node[memory] (a) at (0,0) {$m_0$};
\draw[transition] (a) edge[loop above,min distance=5mm] (a);
\end{tikzpicture}%
}}\hfill
\subfigure[Two Memories]{\makebox[.238\linewidth][c]{%
\begin{tikzpicture}
\path[use as bounding box] (-1.37,-.98) rectangle (1.37,1.1);
\node[memory] (a) at (-.72,0) {$m_0$};
\node[memory] (b) at (.72,0) {$m_1$};
\draw[transition] (a) to[bend left=32] (b);
\draw[transition] (b) to[bend left=32] (a);
\end{tikzpicture}%
}}\hfill
\subfigure[Three Memories]{\makebox[.238\linewidth][c]{%
\begin{tikzpicture}
\path[use as bounding box] (-1.37,-.98) rectangle (1.37,1.1);
\node[memory] (a) at (0,.67) {$m_0$};
\node[memory] (b) at (.73,-.57) {$m_1$};
\node[memory] (c) at (-.73,-.57) {$m_2$};
\path[transition] (a) edge (b) (b) edge (c) (c) edge (a);
\end{tikzpicture}%
}}\hfill
\subfigure[Four Memories]{\makebox[.238\linewidth][c]{%
\begin{tikzpicture}
\path[use as bounding box] (-1.37,-.98) rectangle (1.37,1.1);
\node[memory] (a) at (-.72,.60) {$m_0$};
\node[memory] (b) at (.72,.60) {$m_1$};
\node[memory] (c) at (.72,-.60) {$m_2$};
\node[memory] (d) at (-.72,-.60) {$m_3$};
\path[transition] (a) edge (b) (b) edge (c) (c) edge (d) (d) edge (a);
\end{tikzpicture}%
}}
\caption{Greedy Memory Cycles. The labels $m_0,m_1,\ldots$ denote distinct memories in $\{CC,CD,DC,DD\}$ in order of play.}\label{fig:four-memory-successors}
\end{figure}
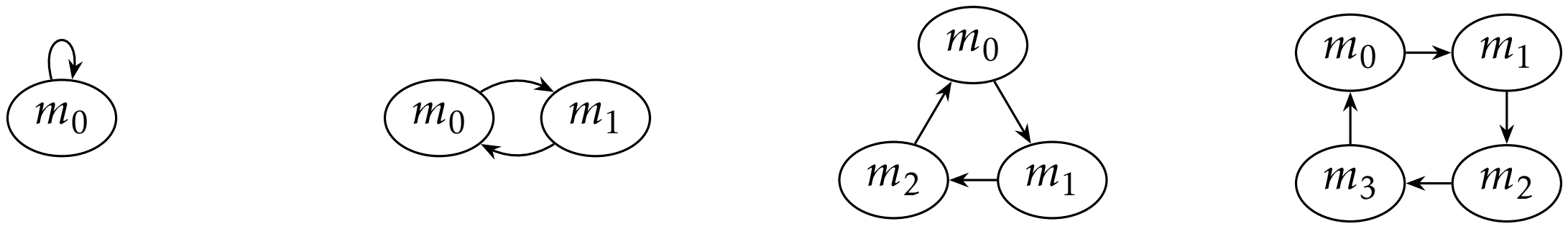

Figure~\ref{fig:four-memory-successors} describes greedy play on an orbit. First-order recurrence also restricts play off the orbit. Suppose a memory is absent from every greedy orbit in a first-order recurrent class. Since the orbits communicate, a single closed path can traverse all their single experiments and recoveries. No experiment starts at that memory. By Lemma~\ref{cl:arrow}, its greedy successor is the same throughout the class and on every visit during recovery.

\subsection{First-Order Recurrent Classes}

Consider a $DD$ fixed point. Either player can cooperate once and let greedy play resume. First-order recurrence restricts how the players respond to each of these experiments.

\begin{proposition}[Pure defection]\label{prop:collusion-defection}
If $\rho_C>-\delta$, a pure $DD$ first-order recurrent class exists. Every such class consists of a single state at which the greedy action pair is $DD$ after each memory in $\{CD,DC,DD\}$.
\end{proposition}

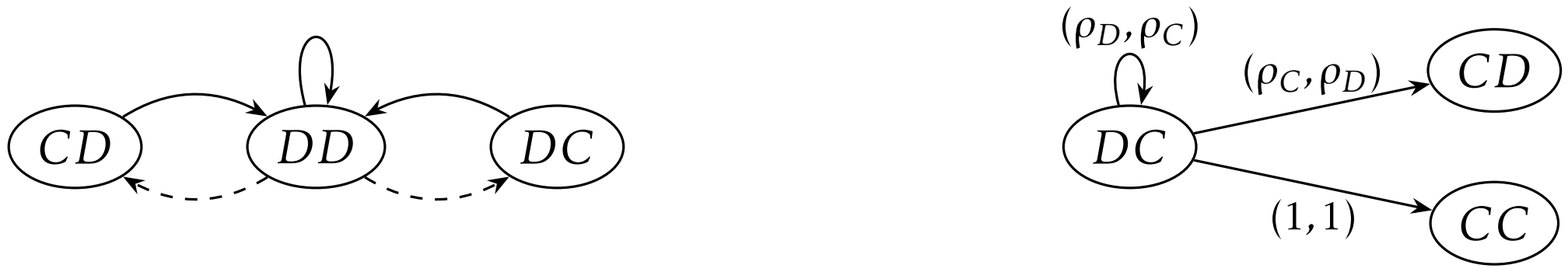
\begin{figure}[t]
\centering
\subfigure[Punishment after unilateral cooperation]{%
\begin{minipage}[b]{.51\linewidth}\centering
\begin{tikzpicture}
  \path[use as bounding box] (-2.8,-1.05) rectangle (2.8,1.55);
  \node[memory] (cd) at (-2.05,0) {$CD$};
  \node[memory] (dd) at (0,0) {$DD$};
  \node[memory] (dc) at (2.05,0) {$DC$};

  \draw[transition] (dd) edge[loop above] (dd);
  \draw[experiment,dashed] (dd) to[bend left=32] (cd);
  \draw[experiment,dashed] (dd) to[bend right=32] (dc);
  \draw[transition] (cd) to[bend left=32] (dd);
  \draw[transition] (dc) to[bend right=32] (dd);
\end{tikzpicture}
\end{minipage}}\hfill
\subfigure[Other candidate successors of $DC$]{%
\begin{minipage}[b]{.47\linewidth}\centering
\begin{tikzpicture}
  \path[use as bounding box] (-.85,-1.05) rectangle (3.85,1.55);
  \node[memory] (dc) at (0,0) {$DC$};
  \node[memory] (cd) at (3.1,.65) {$CD$};
  \node[memory] (cc) at (3.1,-.65) {$CC$};

  \draw[transition] (dc) edge[loop above,min distance=6mm]
    node[pathlabel,above] {$(\rho_D,\rho_C)$} (dc);
  \draw[transition] (dc) -- node[pathlabel,above=2pt] {$(\rho_C,\rho_D)$} (cd);
  \draw[transition] (dc) -- node[pathlabel,below=2pt] {$(1,1)$} (cc);
\end{tikzpicture}
\end{minipage}}
\caption{Single Experiments at $DD$. Dashed edges denote experiments. Solid edges show the greedy responses in panel (a) and the alternatives considered in panel (b). Payoffs in panel (b) are ordered by player.}
\label{fig:first-dd-experiments}
\end{figure}

Remind that the critical component of punishment strategy to sustain mutual cooperation is that unilateral defection induces mutual defection, i.e. $CD/DC\rightarrow DD$. Proposition \ref{prop:collusion-defection} implies that, among all pure DD first-order recurrent classes, such component has already been adapted to (see Figure~\ref{fig:first-dd-experiments}(a)). Furthermore, as these components are off the path, we can construct a path of perturbations toward forever mutual cooperation, while preserving these components. Then the emerged punishment strategy can strengthen the stability of mutual cooperation. 



\paragraph{Proof sketch.}
Let player~2 cooperate at $DD$. She earns $\rho_C$, and the next memory is $DC$. In a pure $DD$ first-order recurrent class, every experiment starts at $DD$. On a closed path through the single experiments and their recoveries, the greedy successor of $DC$ is therefore fixed. Consider the alternatives in Figure~\ref{fig:first-dd-experiments}(b). If $DC\to DC$, greedy play never returns to $DD$. If $DC\to CD$ or $DC\to CC$, player~2 earns $\rho_D>1$ or $1$, respectively, on the next move. In the exact calculation, the defection floor is zero, so the continuation value at the successor is nonnegative. Repeating player~2's experiment and recovery thus gives
\[
 \max_a Q_2(DC,a)\ge1,\qquad
 Q_2(DD,C)\ge\rho_C+\delta>0=Q_2(DD,D).
\]
This contradicts greedy defection at $DD$. Hence $DC\to DD$, and by symmetry $CD\to DD$.

A first-order recurrent class that avoids $CC$ might still contain an orbit through $CD$ or $DC$. The next proposition rules out this possibility.

\begin{proposition}[Recurrent classes avoiding mutual cooperation]\label{prop:avoid}
If $\rho_C>-\delta$ and $\rho_D<1-\delta\rho_C$, a first-order recurrent class avoids $CC$ if and only if it is pure $DD$.
\end{proposition}

\paragraph{Proof sketch.}
Suppose that a first-order recurrent class $X_1\in\mathcal R_1$ avoids $CC$ but visits $CD$ or $DC$. A greedy cycle that visits only one of these asymmetric memories gives the lone cooperator a negative return, so every nonconstant cycle must visit both. The difficulty is to fix the greedy successor of $DD$. Although $DD$ lies off the $CD\leftrightarrow DC$ cycle, experiments may start at $DD$ on other orbits in $X_1$ and change how play recovers after a visit to $DD$.

We therefore restrict the experiments and consider a closed communicating class of the resulting graph. At every $DD$ fixed point we retain both unilateral experiments. If the restricted class contained only such points, it would be closed under all single experiments and would therefore equal $X_1$, which visits an asymmetric memory. A $DD$ fixed point also cannot coexist with a nonconstant cycle: for one player, cooperating at $DD$ and then defecting at the resulting asymmetric memory gives a $C$-value of at least $\min\{1,\rho_C+\delta\rho_D\}>0$, above her $D$-value of zero.

Next consider the cycle $CD\to DD\to DC\to CD$. At $DD$, player~1 defects and receives the repeating payoffs $(\rho_D,\rho_C,0)$. Cooperating instead gives her $1$ immediately and takes play to $CC$. Since no experiment starts at $CC$, its greedy successor is fixed along the closed path by Lemma~\ref{cl:arrow}. A self-loop would lead to a $CC$ fixed point. Up to relabeling the players, $CC\to DC$ resumes the original payoff stream immediately, while $CC\to DD$ delays it by one period. Even with this delay, repeated updates give
\[
 Q_1(DD,C)
 \ge 1+\delta^2\frac{\rho_D+\delta\rho_C}{1-\delta^3}
 > \frac{\rho_D+\delta\rho_C}{1-\delta^3}
 = Q_1(DD,D),
\]
where the strict inequality follows from $\rho_D+\delta\rho_C<1$. This excludes the cycle. The other three-memory cycle, $CD\to DC\to DD\to CD$, cannot be the only one left: player~1 can cooperate at $DC$ to skip the zero payoff at $DD$ and bring forward the payoff pair $(\rho_C,\rho_D)$, whose discounted sum is positive. The restricted class must therefore contain $CD\leftrightarrow DC$.

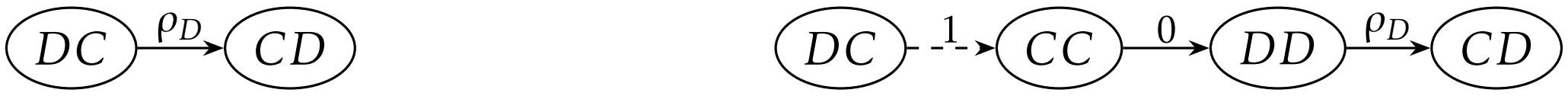
\begin{figure}[t]\centering
\subfigure[Greedy Defection]{\begin{minipage}[b]{.32\linewidth}\centering
\begin{tikzpicture}
 \node[memory] (dc) at (0,0) {$DC$};
 \node[memory] (cd) at (1.9,0) {$CD$};
 \draw[transition] (dc)--node[pathlabel,above] {$\rho_D$} (cd);
\end{tikzpicture}
\end{minipage}}\hfill
\subfigure[One Experiment with $C$]{\begin{minipage}[b]{.64\linewidth}\centering
\begin{tikzpicture}
 \node[memory] (dc) at (0,0) {$DC$}; \node[memory] (cc) at (1.9,0) {$CC$};
 \node[memory] (dd) at (3.8,0) {$DD$}; \node[memory] (cd) at (5.7,0) {$CD$};
 \draw[experiment,dashed] (dc)--node[pathlabel,above] {$1$} (cc);
 \draw[transition] (cc)--node[pathlabel,above] {$0$} (dd);
 \draw[transition] (dd)--node[pathlabel,above] {$\rho_D$} (cd);
\end{tikzpicture}
\end{minipage}}
\caption{Player~2's Payoffs from $DC$ to the First Visit to $CD$. Panel (b) shows the case $CC\to DD\to CD$.}\label{fig:first-avoid-detour}
\end{figure}

On the remaining orbits, all retained experiments start at $CD$ or $DC$. By Lemma~\ref{cl:arrow}, the greedy successor of $DD$ is now fixed even when recovery passes through $DD$. Each possible successor then either leads to an excluded orbit or contradicts a greedy action on $CD\leftrightarrow DC$. Figure~\ref{fig:first-avoid-detour} shows the case $CC\to DD\to CD$. At $DC$, player~2 can cooperate to earn $1,0$ before resuming her usual payoff stream $\rho_D,\rho_C,\ldots$. The discounted gain is $1-\rho_D-\delta\rho_C>0$, contradicting greedy defection at $DC$. Hence every first-order recurrent class that avoids $CC$ is pure $DD$.

\subsection{A Pure Cooperative Second-Order Recurrent Class}\label{sec:canonical-cooperation}

\begin{figure}[t]\centering
\subfigure[Greedy Play]{\begin{minipage}[b]{.48\linewidth}\centering
\begin{tikzpicture}
 \path[use as bounding box] (-2.25,-1.18) rectangle (2.25,1.86);
 \node[memory] (cc) at (0,.74) {$CC$};
 \node[memory] (cd) at (-1.65,0) {$CD$};
 \node[memory] (dc) at (1.65,0) {$DC$};
 \node[memory] (dd) at (0,-.80) {$DD$};
 \draw[transition] (cc) edge[loop above] (cc);
 \draw[transition] (cd)--(dd);
 \draw[transition] (dc)--(dd);
 \draw[transition] (dd)--(cc);
\end{tikzpicture}
\end{minipage}}\hfill
\subfigure[A Defection by Player 1]{\begin{minipage}[b]{.48\linewidth}\centering
\begin{tikzpicture}
 \path[use as bounding box] (-2.25,-1.18) rectangle (2.25,1.86);
 \node[memory] (cc) at (0,.74) {$CC$};
 \node[memory] (dc) at (1.65,0) {$DC$};
 \node[memory] (dd) at (0,-.80) {$DD$};
 \draw[experiment,dashed] (cc)--(dc);
 \draw[transition] (dc)--(dd);
 \draw[transition] (dd)--(cc);
\end{tikzpicture}
\end{minipage}}
\caption{One-Period Punishment. Solid edges show greedy play. The dashed edge in panel~(b) is player~1's defection at date $t$. The subsequent memories are $DC$ at $t+1$, $DD$ at $t+2$, and $CC$ at $t+3$.}\label{fig:cooperative-punishment}
\end{figure}
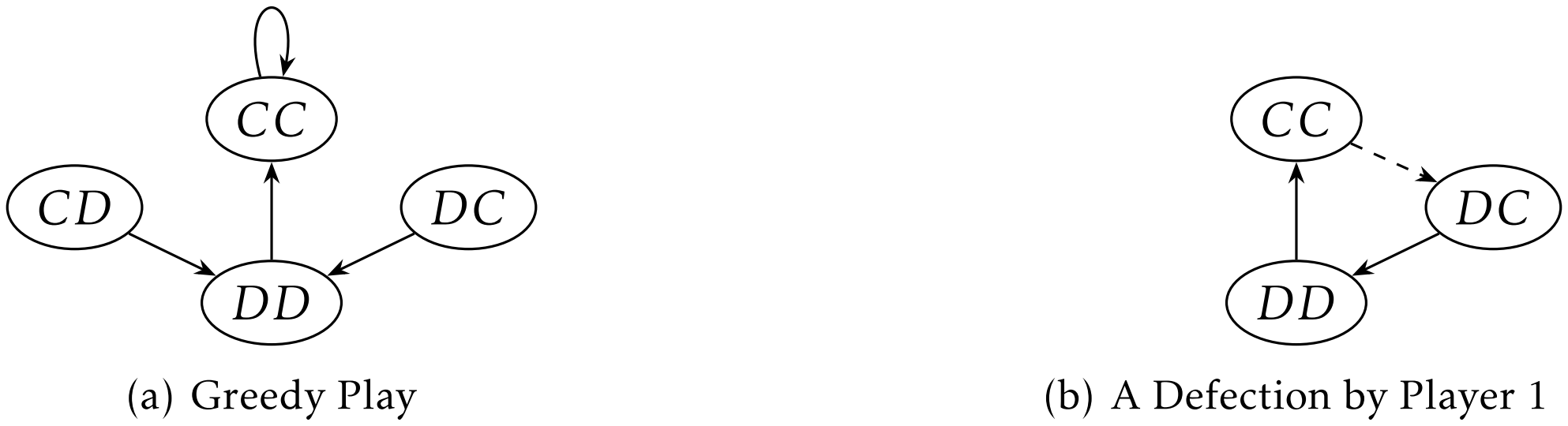

The \textbf{\emph{one-period punishment strategy}} prescribes $C$ after $CC$ or $DD$ and $D$ after $CD$ or $DC$. A state \textbf{\emph{implements}} this strategy if the prescribed action uniquely maximizes each player's Q-value at each memory. Under the strategy, a unilateral defector at $CC$ earns $\rho_D$ today. Both players then defect for one period and resume cooperation (Figure~\ref{fig:cooperative-punishment}). The gain from cooperating at $CC$ is
\[
 \frac{1}{1-\delta}
 -\left(\rho_D+\frac{\delta^2}{1-\delta}\right)
 =1+\delta-\rho_D .
\]

At a $CC$ fixed point, player~2 earns one in every period, so $Q_2(CC,C)=1/(1-\delta)$. Let $\Delta_C$ bound its decline when player~1 defects at date $t$. Along $DC\to DD\to CC$, discounting this loss back one and two periods gives bounds of $\delta\Delta_C$ at $DD$ and $\delta^2\Delta_C$ at $DC$. Using the latter in the update gives
\[
 \begin{aligned}
 \frac{1}{1-\delta}-Q_{2,t+1}(CC,C)
 &=\alpha\left[\frac{1}{1-\delta}-\rho_C-\delta Q_{2,t}(DC,D)\right]\\
 &\le\alpha\bigl(1+\delta-\rho_C+\delta^3\Delta_C\bigr).
 \end{aligned}
\]
The least $\Delta_C$ satisfying $\alpha(1+\delta-\rho_C+\delta^3\Delta_C)\le\Delta_C$ is
\begin{equation}\label{eq:delta-c}
 \Delta_C=\frac{\alpha(1+\delta-\rho_C)}{1-\alpha\delta^3}.
\end{equation}
The $CC$ row is fixed during the two moves $DC\to DD\to CC$, so the same bound applies on the first return to $CC$.

A greedy fixed point with memory $CC$ is \textbf{\emph{prepared}} if both players' Q-values satisfy the following bounds.

\begin{equation}\label{eq:prepared-main}
\renewcommand{\arraystretch}{1.4}
\begin{array}{c|cc}
 m & Q_i(m,C) & Q_i(m,D)\\ \hline
 CC & 1/(1-\delta) & \le \rho_D+\delta^2/(1-\delta)\\
 CD,DC & \le \rho_C+\delta^2/(1-\delta) & [\delta/(1-\delta)-\delta^2 \Delta_C,\,\delta/(1-\delta)]\\
 DD & [1/(1-\delta)-\delta \Delta_C,\,1/(1-\delta)] & \le \rho_D+\delta^2/(1-\delta)
\end{array}.
\end{equation}
From a prepared state, consider any first-order recurrent class reachable by single experiments and greedy recoveries, and then any second-order recurrent class reachable from it in $\mathcal G_2$.

\begin{proposition}[Punishment and pure cooperation]\label{prop:pure-cooperation}
\begin{enumerate}
\item In every pure $CC$ first-order recurrent class, a unilateral defection is followed by defection by the other player. Both players cooperate after $DD$.
\item Under \eqref{eq:main-stay}, every prepared state reaches a second-order recurrent class. Every such reachable class is pure $CC$ and implements one-period punishment at every state.
\end{enumerate}
\end{proposition}

Part~\textup{(i)} gives the necessary response to an undercut. If the opponent continued to cooperate, repeated unilateral defections would earn a higher return than cooperation. Part~\textup{(ii)} shows how one period of mutual defection suffices when the Q-values satisfy \eqref{eq:prepared-main}.

\paragraph{Proof sketch.}
Start at a prepared $CC$ fixed point. If player~1 alone defects at date~0, the punishment strategy gives
\[
 \underbrace{CC}_{0}\xrightarrow{1:D}\underbrace{DC}_{1}
 \longrightarrow\underbrace{DD}_{2}\longrightarrow\underbrace{CC}_{3}.
\]
The cooperator's $C$-value at $CC$ falls by at most $\Delta_C$ by \eqref{eq:delta-c}. Since $\Delta_C<1+\delta-\rho_D$, both players cooperate on their first return to $CC$. A \textbf{\emph{direct return}} follows this route through the asymmetric memory and $DD$, with both players choosing $C$ on their first visit back to $CC$. On each subsequent $CC$ self-loop,
\[
 Q_{i,t+1}(CC,C)-\frac1{1-\delta}
 = [1-\alpha(1-\delta)]\left(Q_{i,t}(CC,C)-\frac1{1-\delta}\right).
\]
The multiplier lies in $(0,1)$, so $Q_i(CC,C)$ converges to $1/(1-\delta)$ and cooperation remains greedy. The other rows retain the bounds in \eqref{eq:prepared-main}. Thus a single perturbation returns to a prepared state upon full recovery.

The table lists all possible dates and memories for a second experiment before full recovery. In the last column, $m'$ is the asymmetric outcome of the indicated action pair.
\[
\begin{array}{cll}
 \text{Date}&\text{Experiments}&\text{Memory path from that date}\\ \hline
 0&\text{both defect at }CC & CC\to DD\to CC\\
 1&\text{one cooperates at }DC & DC\to m'\to DD\to CC\\
 2&\text{one defects at }DD & DD\to m'\to DD\to CC\\
 t\ge3&\text{one defects at }CC & CC\to m'\to DD\to CC
\end{array}
\]
Joint defection leaves both $Q_i(CC,C)$ unchanged. In the last two rows, let $j$ be the cooperator and $m$ the memory at the second departure. Her update and the bounds in \eqref{eq:prepared-main} give
\[
 \begin{aligned}
 Q_{j,t+1}(m,C)&=(1-\alpha)Q_{j,t}(m,C)+\alpha[\rho_C+\delta Q_{j,t}(m',D)],\\
 \frac1{1-\delta}-Q_{j,t+1}(m,C)
 &\le (1-\alpha)\Delta_C+\alpha(1+\delta-\rho_C+\delta^3\Delta_C)
 =(2-\alpha)\Delta_C .
 \end{aligned}
\]
In the date-1 row, let $i$ be the player who defects at $DC$. Her target is $\rho_D+\delta Q_{i,1}(m',D)$, so $Q_{i,2}(DC,D)\le \delta/(1-\delta)+\alpha(\rho_D-\delta)$. Here $\delta/(1-\delta)$ is the return to one period of mutual defection followed by cooperation forever. The loss in the prescribed action's advantage on this branch is at most $\Delta_C+\alpha(\rho_D-\delta)$. Hence the relevant comparisons are
\[
 \Delta_C+\alpha(\rho_D-\delta)<(2-\alpha)\Delta_C
 <1+\delta-\rho_D ,
\]
where the last inequality is \eqref{eq:main-stay}. The returns in the display preserve the prescribed choices.

To see why preparation can be recovered, let the players take turns defecting at recovered $CC$ fixed points in a destination first-order recurrent class. The same bounds keep these returns direct: even after the larger loss in the last two rows, a fresh defection gives the cooperator a loss of at most $\alpha[1+\delta-\rho_C+\delta(2-\alpha)\Delta_C]<(2-\alpha)\Delta_C$. The state and the next defector eventually repeat. On the resulting closed path, let $\widehat\Delta_C$ be the largest difference $1/(1-\delta)-Q_i(CC,C)$ over players and dates. Along $DD\to CC$ and $m'\to DD$, the losses in the corresponding targets are bounded by $\delta\widehat\Delta_C$ and $\delta^2\widehat\Delta_C$. Each defection starts at a $CC$ fixed point, so
\[
 \widehat\Delta_C\le\alpha(1+\delta-\rho_C+\delta^3\widehat\Delta_C)
 \quad\Longrightarrow\quad \widehat\Delta_C\le\Delta_C .
\]
These returns restore the lower bounds in \eqref{eq:prepared-main}, and their update targets satisfy its upper bounds. The destination class thus contains a prepared state, and single perturbations preserve preparation throughout it. Applying this argument at each second-order move proves the claim.

\subsection{Entry from Pure Defection}\label{sec:escape}

A pure $DD$ first-order recurrent class already prescribes punishment at both asymmetric memories. To reach cooperation, the players must also learn to cooperate at $DD$ and to continue cooperating at $CC$.

\begin{proposition}[Entry from pure defection]\label{prop:escape}
Under $\alpha+(1-\alpha)\rho_C>0$ and \eqref{eq:main-stay}--\eqref{eq:main-enter}, every pure $DD$ first-order recurrent class has a path in $\mathcal G_2$ to a constituent of a pure $CC$ second-order recurrent class.
\end{proposition}

\begin{figure}[t]\centering
\subfigure[Joint Experiment at \(t\)]{%
  \makebox[.31\linewidth]{\begin{tikzpicture}
    \path[use as bounding box] (-1.50,-.58) rectangle (1.50,.92);
    \node[memory] (dd) at (-.88,0) {$DD$};
    \node[memory] (cc) at (.88,0) {$CC$};
    \draw[experiment,dashed] (dd) -- (cc);
  \end{tikzpicture}}}\hfill
\subfigure[Greedy Play from \(t+1\)]{%
  \makebox[.31\linewidth]{\begin{tikzpicture}
    \path[use as bounding box] (-1.50,-.58) rectangle (1.50,.92);
    \node[memory] (cc) at (-.88,0) {$CC$};
    \node[memory] (dd) at (.88,0) {$DD$};
    \draw[transition] (cc) to[bend left=24] (dd);
    \draw[transition] (dd) to[bend left=24] (cc);
  \end{tikzpicture}}}\hfill
\subfigure[Switch at \(t+2n+1\)]{%
  \makebox[.31\linewidth]{\begin{tikzpicture}[every loop/.append style={min distance=6mm}]
    \path[use as bounding box] (-1.50,-.58) rectangle (1.50,.92);
    \node[memory] (cc) at (0,0) {$CC$};
    \draw[transition] (cc) edge[loop above] (cc);
  \end{tikzpicture}}}
\caption{The Last Departure from Pure $DD$. Panel (c) shows the first visit to $CC$ at which both players choose $C$. Visit~0 is at $t+1$.}
\label{fig:entry-orders}
\end{figure}
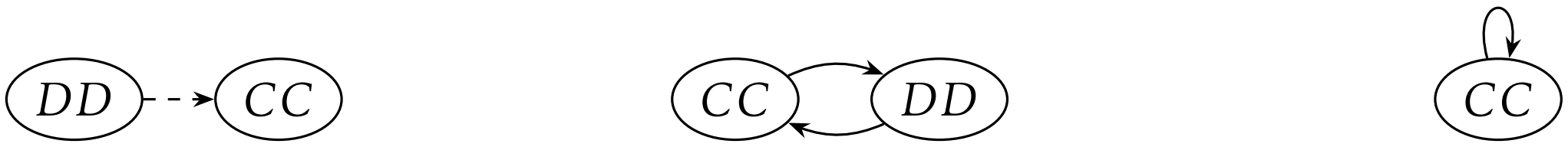

\paragraph{Proof sketch.}
Start at the $DD$ fixed point immediately before the last joint experiment in Figure~\ref{fig:entry-orders}. Before any tie adjustment, the $DD$ and $CC$ rows of player~$i$'s Q-matrix are
\[
\begin{array}{c|cc}
 m& Q_{i,t}(m,C)&Q_{i,t}(m,D)\\ \hline
 DD&\rho_C&0\\
 CC&\rho_C+\delta^2/(1-\delta^2)&\delta/(1-\delta^2)
\end{array}
\]
At date $t$ both players try $C$. Since $D$ is greedy at $CC$, the update gives
\[
 Q_{i,t+1}(DD,C)=(1-\alpha)\rho_C+\frac{\alpha}{1-\delta^2}
 > (1-\alpha)\rho_C+\alpha>0=Q_{i,t+1}(DD,D).
\]
They defect at $CC$ and cooperate at $DD$. While these moves repeat, the $C$-value at $CC$ stays fixed. After $n$ traversals, \eqref{eq:replay-matrix} gives
\[
 Q_{i,t+2n+1}(CC,D)-Q_{i,t+2n+1}(CC,C)
 =\frac{\delta}{1+\delta}-\rho_C
  -(\mathbf M^n)_{21}\!\left(\frac{1}{1-\delta^2}-\rho_C\right).
\]
This difference is positive at $n=0$ and strictly negative at some finite $n$ by \eqref{eq:main-enter}. If the players would split at a preceding tie, a small downward adjustment of the early cooperator's $C$-value before departure makes them switch together. From their first joint choice of $C$ at $CC$, the $D$-value stays fixed and the $C$-value rises toward $1/(1-\delta)$. Both players therefore continue to cooperate.

From any pure $DD$ first-order recurrent class, the preliminary experiments either reach a $CC$ fixed point directly or reach the $DD$ state displayed above, and from either resulting $CC$ fixed point single perturbations yield a prepared state to which Proposition~\ref{prop:pure-cooperation} applies.

\section{Conclusion}

Under the conditions of Theorem~\ref{thm:main}, one period of memory suffices for mutual cooperation to have positive limiting stationary frequency under uniform experimentation. In a pure $DD$ first-order recurrent class, both players defect after either asymmetric outcome. Through experimentation, they can learn to cooperate after $DD$ while preserving this response. A unilateral defection from $CC$ then triggers one period of mutual defection before cooperation resumes. This punishment lowers the discounted return to defection and helps sustain cooperation.

This mechanism parallels the punishment following a price cut in \citet{Calvano2020}. Pure cooperation can survive a single experiment only if the other player defects in the period following a unilateral defection. Every pure $DD$ first-order recurrent class can reach a pure $CC$ second-order recurrent class with one-period punishment. Pure defection is therefore transient at order two.

One direction for future work is to identify conditions under which every recurrent class is pure $CC$ at some finite order. This would imply $\mu_0(CC)=1$.

\clearpage
\bibliographystyle{chicago}
\bibliography{refs}
\clearpage

\appendix

\section{Grid Approximation}\label{app:finite-grid}

\subsection{Rounded and Unrounded Updates}\label{sec:collusion-foundations}
Fix the payoffs, learning parameters, and action priorities. Both players use a common finite grid with endpoints $\rho_C/(1-\delta)$ and $\rho_D/(1-\delta)$. Let $\eta$ be its largest adjacent gap and $[\cdot]_{\mathrm{grid}}$ the nearest grid point, with ties at midpoints resolved in a common fixed direction. The finite-state version of \eqref{eq:update} is
\begin{equation}\label{eq:grid-update}
 Q_{i,t+1}(m_t,a_{i,t})
 =\left[(1-\alpha)Q_{i,t}(m_t,a_{i,t})
 +\alpha\Bigl(\pi_i(\boldsymbol a_t)+\delta\max_{b\in\mathcal A}
             Q_{i,t}(m_{t+1},b)\Bigr)\right]_{\mathrm{grid}} .
\end{equation}
Every other entry stays fixed. The results apply on every sufficiently fine grid, for either midpoint rule and in every closed communicating class $\mathcal X$ of the positive-exploration chain.

\begin{lemma}[Rounded updates]\label{cl:last}
\begin{enumerate}[label=\textup{(\roman*)}]
\item Consider the update $q\mapsto[(1-\alpha')q+\alpha'v]_{\mathrm{grid}}$ with $0<\alpha'\le1$. If the targets lie in $[v_-,v_+]$ between the grid endpoints, the interval
\[
 [v_- -\eta/(2\alpha'),\;v_+ +\eta/(2\alpha')]
\]
is invariant and contains every value of the entry on a closed path that updates it. With a constant target, repeated updates reach a fixed point.
\item On a closed path, assign a real number $\theta_i(m,a)$ to each of a collection of entries updated on the path. Suppose that whenever action pair $\boldsymbol a$ updates a specified entry $(i,m,a_i)$, some specified entry $(i,\boldsymbol a,b)$ satisfies
\[
 \pi_i(\boldsymbol a)+\delta\theta_i(\boldsymbol a,b)\ge\theta_i(m,a_i).
\]
At every date $t$, each specified entry satisfies $Q_{i,t}(m,a)\ge\theta_i(m,a)-\eta/[2\alpha(1-\delta)]$. If the displayed inequality is reversed and $b$ attains the continuation maximum at that update, then $Q_{i,t}(m,a)\le\theta_i(m,a)+\eta/[2\alpha(1-\delta)]$.
\end{enumerate}
\end{lemma}
\begin{proof}
\textbf{(i)} The pre-rounding update is a convex combination of the old value and the target. Substituting either endpoint and allowing $\eta/2$ for rounding gives invariance. Because the path is closed and updates the entry, its minimum $q_-$ is attained immediately after some update, so $q_-\ge(1-\alpha')q_-+\alpha'v_- -\eta/2$. The upper bound follows at the maximum. With a fixed target the update map is nondecreasing, so its iterates are monotone after the first step and eventually constant on the finite grid.

\textbf{(ii)} \phantomsection\label{def:q-benchmark}The \textbf{\emph{benchmark}} $\theta_i(m,a)$ is a comparison value for the entry $Q_{i,t}(m,a)$. For a lower bound, the current payoff plus the discounted comparison value at the specified successor must be at least $\theta_i(m,a)$. Minimize $Q_{i,t}(m,a)-\theta_i(m,a)$ over the specified entries and dates. Since the path is closed and each specified entry is updated, the minimum is attained immediately after an update. Before that update, the difference at the played entry and the difference at the specified successor are both at least this same minimum. Subtracting $\theta_i(m,a)$ from \eqref{eq:grid-update} and applying the one-period inequality gives
\[
 \alpha(1-\delta)\min_{t,(i,m,a)}
       [Q_{i,t}(m,a)-\theta_i(m,a)]\ge-\eta/2.
\]
For the upper bound, take the largest difference and use the successor action attaining the continuation maximum.
\end{proof}

\begin{lemma}[Comparison with unrounded updates]\label{lem:limiting-scores}
Fix the initial memory and the sequence of action pairs. Let $\mathbf Q_{i,t}$ follow the rounded update \eqref{eq:grid-update} and $\widetilde{\mathbf Q}_{i,t}$ follow \eqref{eq:update} along this sequence. Then
\[
 \|\mathbf Q_{i,t}-\widetilde{\mathbf Q}_{i,t}\|_\infty
 \le\max\!\left\{\|\mathbf Q_{i,0}-\widetilde{\mathbf Q}_{i,0}\|_\infty,
                 \frac{\eta}{2\alpha(1-\delta)}\right\}.
\]
If the two Q-matrix sequences for player $i$ repeat over a common period and agree on its unplayed entries, their distance is at most $\eta/[2\alpha(1-\delta)]$ at every date. Here $\|\cdot\|_\infty$ is the maximum absolute entry.
\end{lemma}
\begin{proof}
The continuation maximum is $1$-Lipschitz in the maximum-entry norm. Comparing \eqref{eq:grid-update} with \eqref{eq:update}, the error at an updated entry is at most
\[
 [1-\alpha(1-\delta)]\|\mathbf Q_{i,t}-\widetilde{\mathbf Q}_{i,t}\|_\infty+\eta/2 .
\]
The other errors stay fixed, so induction gives the first bound. Over a common period, a positive maximum error is attained immediately after some update of a played entry, since the unplayed entries agree and an entry stays constant between updates. If this maximum exceeded $\eta/[2\alpha(1-\delta)]$, the displayed bound at that update would be strictly smaller than the maximum itself.
\end{proof}

\subsection{Greedy Cycle Returns and the Defection Floor}\label{pf:greedy-values}\label{app:grid}
Fix a closed communicating class $\mathcal X$ of the positive-exploration chain on a grid of maximum gap $\eta$, as in Appendix~\ref{sec:collusion-foundations}. For player $i$, write $\pi_{i,\tau}$ for her payoff at position $\tau$ in a cycle of length $\ell$. Her discounted return starting at position zero is
\begin{equation}\label{eq:cycle-return}
 V(\pi_{i,0},\ldots,\pi_{i,\ell-1})=
 \frac{\sum_{\tau=0}^{\ell-1}\delta^\tau\pi_{i,\tau}}{1-\delta^\ell}.
\end{equation}
Let $d_\eta$ be the largest grid point fixed by $q\mapsto[(1-\alpha+\alpha\delta)q]_{\mathrm{grid}}$.

\begin{lemma}[Cycle returns and Q-value bounds]\label{lem:collusion-foundations}
\begin{enumerate}[label=\textup{(\roman*)}]
\item If greedy play starts in a zero-order recurrent class (Section~\ref{sec:orders}) with memory cycle of length $\ell$, then at every date $t$,
\begin{equation}\label{eq:cycle-values}
 \left|Q_{i,t}(m_t,a_{i,t})-
 V\bigl(\pi_i(\boldsymbol a_t),\ldots,\pi_i(\boldsymbol a_{t+\ell-1})\bigr)\right|
 \le\frac{\eta}{2\alpha(1-\delta)}.
\end{equation}
If $\ell\le2$, each update fixes the played entry. On sufficiently fine grids, the cycle return in \eqref{eq:cycle-values} is nonnegative whenever $i$ cooperates alone at $t$.
\item $|d_\eta|\le\eta/[2\alpha(1-\delta)]$, with $d_\eta\ge0$ if $\alpha(1-\delta)\le1/2$. On sufficiently fine grids, at every state in $\mathcal X$ and for every $i,m$,
\[
 Q_i(m,D)\ge d_\eta,\qquad
 \rho_C+\delta d_\eta-\frac{\eta}{2\alpha}
 \le Q_i(m,C)\le1+\frac{\delta\rho_D}{1-\delta}+\frac{\eta}{2\alpha}.
\]
At every greedy fixed point in $\mathcal X$ with memory $DD$, $Q_i(DD,D)=d_\eta$.
\end{enumerate}
\end{lemma}
\begin{proof}
\textbf{Cycle returns.} By Lemma~\ref{cl:arrow}, each visited memory has a unique greedy successor. For the action played at each memory, take as its benchmark the discounted return \eqref{eq:cycle-return} from that memory along the cycle. This return equals the current payoff plus $\delta$ times the return from the successor memory. The successor action is greedy, so Lemma~\ref{cl:last}(ii) applies in both directions and gives \eqref{eq:cycle-values}.

\textbf{Cycles of length one or two.} At a single memory the update has constant target equal to the cycle return when written with step size $\alpha(1-\delta)$. A periodic sequence is therefore constant by Lemma~\ref{cl:last}(i). For two memories, consider one player's two played values at successive returns to the first memory. The return map updates the first coordinate and then the second, each by a nondecreasing function of both inputs. Distinct pairs on a periodic orbit are incomparable. Otherwise a power of the return map would take the smaller pair to the larger one, and further iterates would form a nondecreasing sequence returning to its start.

Order the pairs by their first coordinate. Their second coordinates then strictly decrease. If the first update tied or reversed the order of two first coordinates, both coordinates would be weakly ordered in the same direction. The second update would preserve this weak order. The two images would be distinct, since the return map permutes the orbit, and comparable, a contradiction. Thus the return map preserves the strict order of the first coordinates. An increasing permutation of a finite ordered set fixes every element. Each played entry is updated only once per return and hence is fixed by its update.

\textbf{The defection floor.} The map defining $d_\eta$ is nondecreasing. Iteration from the largest grid point reaches its greatest fixed point, where $\alpha(1-\delta)|d_\eta|\le\eta/2$. Suppose $\alpha(1-\delta)\le1/2$. If zero belongs to the grid, it is fixed. Otherwise the smallest positive grid point moves by at most half its value before rounding, strictly less than half the gap to its negative predecessor, so that point is fixed. Thus $d_\eta\ge0$ in either case.

An update with target $\delta d_\eta$ fixes $d_\eta$. At any grid point $q>d_\eta$,
\begin{equation}\label{eq:grid-floor-update}
 d_\eta\le[(1-\alpha)q+\alpha\delta d_\eta]_{\mathrm{grid}}
 \le[(1-\alpha+\alpha\delta)q]_{\mathrm{grid}}<q.
\end{equation}
The weak inequalities follow from monotonicity. A weak increase in the last update would yield a fixed point at or above $q$ by iteration.

Consider player~1. Prescribe $DD$ once, then repeat $DD\to DC\to DD$ until a departure state recurs. On the resulting closed path she defects twice per traversal, earning $\rho_D$ and $0$. Her discounted returns from $DD$ and $DC$ on this path are $V(\rho_D,0)$ and $V(0,\rho_D)$, respectively. They satisfy the one-period payoff equations, so Lemma~\ref{cl:last}(ii) bounds each $D$-value below by the corresponding return minus $\eta/[2\alpha(1-\delta)]$. Both returns are positive, hence both entries exceed $d_\eta=O(\eta)$ on a sufficiently fine grid.

Every defection by player~1 leads to $DD$ or $DC$. Once her two $D$-values there are at least $d_\eta$, every defection target is at least $\delta d_\eta$, so the update preserves both bounds under every action pair. By communication they hold throughout $\mathcal X$. For either remaining memory $m$, repeat $m\to DC\to m$. The first move targets at least $\rho_D+\delta d_\eta>d_\eta+\eta/(2\alpha)$ on a fine grid, and the return leaves $Q_1(m,D)$ fixed. Thus the entry strictly increases while below $d_\eta$. Finitely many repetitions bring it to the floor or above, and every subsequent update preserves the bound. Communication extends it to all states. Interchanging the players gives the result for player~2.

At a greedy fixed point with memory $DD$, the played entry is fixed by the map defining $d_\eta$. The lower bound just proved and maximality of $d_\eta$ give $Q_i(DD,D)=d_\eta$. The defection floor and the upper grid endpoint bound every cooperation target by $\rho_C+\delta d_\eta\le\pi_i(\boldsymbol a)+\delta\max_b Q_i(\boldsymbol a,b)\le1+\delta\rho_D/(1-\delta)$. Every action pair is feasible, so each memory can be reached and each cooperation entry can be updated within $\mathcal X$. By communication, these updates and any given state lie on a common closed path. Lemma~\ref{cl:last}(i) gives the claimed bounds at that state.

\textbf{Unilateral cooperation.} When $i$ cooperates alone, greediness gives $Q_{i,t}(m_t,C)\ge Q_{i,t}(m_t,D)$. The defection floor and \eqref{eq:cycle-values} then bound her cycle return below by $d_\eta-\eta/[2\alpha(1-\delta)]\ge-\eta/[\alpha(1-\delta)]$. For fixed payoffs and $\delta$, the finitely many simple memory cycles give finitely many returns. On sufficiently fine grids this bound excludes every strictly negative return.
\end{proof}

\section{Recurrent Classes}\label{app:recurrent-classes}

\subsection{Proof of Lemma~\ref{lem:support}}
\label{pf:stationary-support}\label{app:prelim-proofs}\label{app:proof-lem-1}

\begin{proof}[\nopunct]
Fix a closed communicating class $\mathcal X$ of the positive-exploration chain. Write $\mathcal T\to x$ for a directed spanning tree on $\mathcal X$ with all edges oriented toward $x$. Likewise, $\mathcal T\to X_k$ denotes a tree rooted at $X_k$ on the family $\mathcal R_k$ of order-$k$ recurrent classes (Definition~\ref{def:orders}). In each tree, any edge between distinct vertices is admissible if its resistance is finite. On $\mathcal X$, $r$ counts the fewest experiments producing the edge in one period. On $\mathcal R_k$, $r_{k+1}$ is the minimum interclass path cost less one, as defined in Section~\ref{sec:orders}. Define
\[
 \gamma(x)=\min_{\mathcal T\to x}
       \sum_{(z,z')\in\mathcal T}r(z,z'),
 \qquad
 \gamma_k(X_k)=\min_{\mathcal T\to X_k}
       \sum_{(Y_k,Y_k')\in\mathcal T}r_{k+1}(Y_k,Y_k').
\]
These minima are finite. The finite-resistance edges on $\mathcal X$ form a strongly connected graph. At each successive order, splitting a finite-cost path at the chosen vertices it visits gives a sequence of finite-cost edges between the corresponding recurrent classes.

For the limiting stationary distribution $\mu_0=\lim_{\varepsilon\downarrow0}\mu_\varepsilon$, we prove by induction that
\[
 \operatorname{supp}\mu_0
 =\bigcup_{X_k\in\arg\min_{\mathcal R_k}\gamma_k}X_k
 \qquad (k\ge0).
\]

\paragraph{Order zero.}
Fix $x\in X_0\in\mathcal R_0$. Lemma~2 of \cite{young1993evolution} gives $\gamma(x)$ as the minimum cost of a tree rooted at $X_0$, where the cost of each edge is the minimum cost of a path from its source class to its destination class. States within each class communicate at zero cost, so we may use its chosen state as an endpoint. Splitting each path at the chosen states it visits preserves its total cost. The resulting edges between classes give every class a route to $X_0$, hence contain a tree rooted there of no greater cost. Conversely, every path defining $r_1$ is admissible in Young's minimum. Thus
\[
 \begin{aligned}
 \gamma(x)
 &=\min_{\mathcal T\to X_0}
      \sum_{(Y_0,Y_0')\in\mathcal T}\bigl[1+r_1(Y_0,Y_0')\bigr]\\
 &=|\mathcal R_0|-1+\gamma_0(X_0).
 \end{aligned}
\]
The second equality counts the $|\mathcal R_0|-1$ edges of each spanning tree. To check the regularity condition in Young's theorem, prescribe $DD$ repeatedly. Once memory is $DD$, each $Q_i(DD,D)$ iterates a nondecreasing map on its finite grid, since $Q_i(DD,C)$ stays fixed. Both entries therefore become constant after finitely many updates. The resulting state has a positive-probability self-loop in the irreducible chain on $\mathcal X$. Since the tree-cost offset is independent of $X_0$, Theorem~4(ii) of \cite{young1993evolution} gives
\[
 \operatorname{supp}\mu_0
 =\bigcup_{X_0\in\arg\min_{\mathcal R_0}\gamma_0}X_0.
\]

\paragraph{From order $k-1$ to order $k$.}
Fix $k\ge1$ and $X_k\in\mathcal R_k$. We repeat the two tree constructions in the proof of Lemma~2 of \cite{young1993evolution}, using $r_k$ as the resistance on $\mathcal R_{k-1}$. We first prove that, for every constituent $X_{k-1}\subseteq X_k$,
\begin{equation}\label{eq:class-path-sum}
 \gamma_{k-1}(X_{k-1})
 =|\mathcal R_k|-1+\gamma_k(X_k).
\end{equation}
Take $X_{k-1}$ to be the chosen constituent of $X_k$ for now. By \eqref{eq:graph-resistance}, for distinct $Y_k,Y_k'\in\mathcal R_k$,
\[
 1+r_{k+1}(Y_k,Y_k')
 =\min_{\operatorname{path}(Y_k,Y_k')=(Y^0,\ldots,Y^T)}
      \sum_{t=0}^{T-1}r_k(Y^t,Y^{t+1}),
\]
where the path joins the chosen constituents of $Y_k$ and $Y_k'$ and has no chosen constituent in its interior.

\textbf{Upper bound on $\gamma_{k-1}(X_{k-1})$.} Take a tree $\mathcal T_k\to X_k$ attaining $\gamma_k(X_k)$. Replace each edge $Y_k\to Y_k'$ by a path attaining the preceding minimum. Add all edges of $\mathcal E_k$, each of which has $r_k=0$. In the finite graph $\mathcal G_k$, every vertex reaches a closed communicating class and then its chosen constituent. From there, the paths replacing the edges of $\mathcal T_k$ lead to $X_{k-1}$. The union therefore contains a spanning tree on $\mathcal R_{k-1}$ rooted at $X_{k-1}$. Consequently,
\[
 \gamma_{k-1}(X_{k-1})
 \le \sum_{(Y_k,Y_k')\in\mathcal T_k}\bigl[1+r_{k+1}(Y_k,Y_k')\bigr]
 =|\mathcal R_k|-1+\gamma_k(X_k).
\]

\textbf{Lower bound on $\gamma_{k-1}(X_{k-1})$.} Take a tree $\mathcal T_{k-1}\to X_{k-1}$ attaining $\gamma_{k-1}(X_{k-1})$. We modify it until only chosen constituents can have two or more incoming edges. For each edge of the modified tree, keep a path in the original graph with the same endpoints. Initially this path is the edge itself.

Suppose an unchosen vertex $Y$ has at least two incoming tree edges. In $\mathcal G_k$, follow a path from $Y$ to a chosen constituent, stopping at the first such constituent $\widehat Y$. This path has zero resistance. Modify the incoming edges at $Y$ as follows.
\begin{enumerate}
 \item If the tree path from $\widehat Y$ to the root does not pass through $Y$, redirect every incoming edge $Y'\to Y$ to $Y'\to\widehat Y$.
 \item If that tree path passes through $Y$, keep its incoming edge at $Y$ and redirect every other incoming edge to $\widehat Y$.
\end{enumerate}
In both cases, the tree path from $\widehat Y$ to the root stays intact. Every redirected subtree now reaches the root through $\widehat Y$, so the modified edges still form a tree.

For each redirected edge $Y'\to\widehat Y$, append the zero-cost path from $Y$ to $\widehat Y$ to the path previously kept for $Y'\to Y$. Its resistance is unchanged. It has no chosen constituent in its interior because $Y$ is unchosen and the appended path stops at its first chosen constituent. Thus the total resistance of the recorded paths remains $\gamma_{k-1}(X_{k-1})$. After the modification, $Y$ has at most one incoming edge, and only $\widehat Y$ has gained incoming edges. Repeating the operation therefore terminates.

From each nonroot chosen constituent, follow the resulting tree to the next chosen constituent. These routes give a tree $\mathcal T_k\to X_k$. They use disjoint sets of modified tree edges because any merger before the next chosen constituent would give an unchosen vertex two incoming edges. For each edge $Y_k\to Y_k'$ of $\mathcal T_k$, concatenate the recorded paths along its route and erase cycles until no vertex repeats. This gives an admissible path from the chosen constituent of $Y_k$ to that of $Y_k'$. Its resistance is at least $1+r_{k+1}(Y_k,Y_k')$ and at most the sum of the recorded resistances along that route. Since each modified tree edge is used at most once,
\[
 \begin{aligned}
 |\mathcal R_k|-1+\gamma_k(X_k)
 &\le \sum_{(Y_k,Y_k')\in\mathcal T_k}\bigl[1+r_{k+1}(Y_k,Y_k')\bigr]\\
 &\le \gamma_{k-1}(X_{k-1}).
 \end{aligned}
\]
This proves \eqref{eq:class-path-sum} at the chosen constituent. Any two constituents of $X_k$ reach each other at zero cost. Adding a zero-cost path from one root to the other to a minimizing tree gives a graph containing a tree rooted at the latter of no greater cost. Reversing their roles proves \eqref{eq:class-path-sum} for every constituent of $X_k$.

\textbf{Minimizing roots.} Suppose $Y\in\arg\min_{\mathcal R_{k-1}}\gamma_{k-1}$ lies outside every closed communicating class of $\mathcal G_k$. Choose a closed communicating class $\mathcal C$ reachable from $Y$. In a minimizing tree rooted at $Y$, follow the path from a vertex of $\mathcal C$ to $Y$ and delete its first edge $Y'\to Y''$ leaving $\mathcal C$. Closure gives $r_k(Y',Y'')\ge1$. Every vertex now reaches either $Y'$ or $Y$. Since $Y$ reaches $\mathcal C$ and its vertices communicate, there is a zero-cost path from $Y$ to $Y'$. Adding it gives every vertex a route to $Y'$. Hence
\[
 \gamma_{k-1}(Y')
 \le \gamma_{k-1}(Y)-r_k(Y',Y'')
 <\gamma_{k-1}(Y),
\]
a contradiction.

Every minimizing root is therefore a constituent of an order-$k$ recurrent class. Taking minima in \eqref{eq:class-path-sum} yields
\begin{equation}\label{eq:root-difference}
 \begin{aligned}
 \min_{Y\in\mathcal R_{k-1}}\gamma_{k-1}(Y)
 &=\min_{X_k\in\mathcal R_k}
      \min_{\substack{Y\in\mathcal R_{k-1}\\Y\subseteq X_k}}
           \gamma_{k-1}(Y)\\
 &=|\mathcal R_k|-1+\min_{X_k\in\mathcal R_k}\gamma_k(X_k).
 \end{aligned}
\end{equation}
Subtracting \eqref{eq:root-difference} from \eqref{eq:class-path-sum} shows that, for each constituent $Y\subseteq X_k$,
\[
 Y\in\arg\min_{\mathcal R_{k-1}}\gamma_{k-1}
 \quad\Longleftrightarrow\quad
 X_k\in\arg\min_{\mathcal R_k}\gamma_k.
\]
By the induction hypothesis and the definition of $X_k$ as the union of its constituents,
\[
 \operatorname{supp}\mu_0
 =\bigcup_{Y\in\arg\min_{\mathcal R_{k-1}}\gamma_{k-1}}Y
 =\bigcup_{X_k\in\arg\min_{\mathcal R_k}\gamma_k}X_k.
\]
This proves the support identity at order $k$. Its two stated consequences follow from disjointness of the order-$k$ recurrent classes.
\end{proof}

\subsection{Choice of Constituents}\label{app:chosen-constituents}

For each recurrent class, Section~\ref{sec:orders} chooses one state at order zero and one constituent of the preceding order thereafter. In \eqref{eq:graph-resistance}, a path joins two chosen constituents and has no chosen constituent in its interior. The graphs in Definition~\ref{def:orders} are independent of these choices. To see this, fix two distinct order-$k$ recurrent classes. The least unrestricted path cost between their constituents is independent of the endpoints because constituents of the same recurrent class communicate at zero cost. Splitting a minimizing path at the chosen constituents it visits shows that this cost is the shortest-path distance between the two classes for edge weights $1+r_{k+1}$. Conversely, concatenating the paths attaining these edge weights realizes that distance. Since each finite weight is at least one, the two classes are joined by an edge in $\mathcal E_{k+1}$ exactly when their distance is one.

For the next order we need the distances after subtracting one from each finite weight. Replacing a weight by its shortest-path distance before subtracting one can only lower those distances. Conversely, a distance $d$ between distinct vertices is realized by $T\ge1$ edges whose weights sum to $d$. After subtraction the same path costs $d-T\le d-1$. Thus the two procedures yield the same distances. Starting with $r$ and applying this argument at each order proves the assertion.

\subsection{Restricted Experiments and Closed Paths}\label{par:restricted-experiments}
Restrict which player may experiment at each state of a zero-order recurrent class. After a single perturbation, greedy play resumes until it reaches a zero-order recurrent class (Section~\ref{sec:orders}). Draw an edge from the departure orbit to the recovered orbit for each allowed perturbation. In each closed communicating class that contains an edge, one can traverse all its edges on a closed path, following greedy play between successive departures. A first-order recurrent class is closed under all single perturbations, so if it contains the initial orbit, it contains every orbit reachable under the restriction.

\section{Proofs of Main Results}\label{app:proofs}

\subsection{Proof of Proposition~\ref{prop:collusion-defection}}\label{pf:prop1}
\begin{proof}[\nopunct]

Fix a closed communicating class $\mathcal X$ of $\mathbf P_\varepsilon$, $0<\varepsilon<1$, on a sufficiently fine grid. We first characterize any pure $DD$ first-order recurrent class $X_1\subseteq\mathcal X$, then construct one. Each of its zero-order recurrent classes is a greedy fixed point with memory $DD$. As in Section~\ref{par:restricted-experiments}, we follow one experiment by greedy play until it reaches the next zero-order recurrent class.

\proofstep{1}{p1:arrows}{Successors of the asymmetric memories}
\proofpart{p1:arrows-A}{Restrict experiments to player \(i\)}\label{def:asymmetric-memory}
Take a closed path through all single experiments from $X_1$ and their recoveries. Every experiment starts at $DD$. Lemma~\ref{cl:arrow} fixes both players' greedy actions at $CD$ and $DC$ throughout this path, hence throughout $X_1$. Write $C_iD$ for the memory in which only player $i$ cooperated, and let $j\ne i$. Retain only player $i$'s experiments and take a closed path through a closed communicating class of the resulting graph. Player $j$ never experiments on this path, so her greedy action at $DD$ is always $D$.

\proofpart{p1:arrows-B}{Determine the successor of $C_iD$}
If $C_iD\to C_iD$, recovery never reaches $DD$. If $C_iD\to C_jD$ or $C_iD\to CC$, player $i$'s greedy action $b$ at $C_iD$ earns $\rho_D$ or $1$. Her continuation value is at least $d_\eta$, the defection floor from Lemma~\ref{lem:collusion-foundations}(ii). Every update of $Q_i(DD,C)$ leads to $C_iD$. Both entries below are updated on the closed path, so two applications of Lemma~\ref{cl:last}(i) give
\[
 Q_i(C_iD,b)\ge 1+\delta d_\eta-O(\eta),\qquad
 Q_i(DD,C)\ge \rho_C+\delta(1+\delta d_\eta)-O(\eta).
\]
Since $\rho_C+\delta>0$ and $d_\eta=O(\eta)$, the latter exceeds $Q_i(DD,D)=d_\eta$ at a $DD$ fixed point. This contradicts greedy defection. Hence $C_iD\to DD$ for either player.

\proofstep{2}{p1:own}{The experimenter's Q-values}\label{app:pure-dd-scores}
\proofpart{p1:own-A}{Updates on the first return}
Return to the closed path through both players' experiments. After $i$ experiments, player $j$ continues to defect at $DD$. Indeed, her frozen $C$-value there is at most $d_\eta$, with priority for $D$ at equality, and her $D$-value is always at least $d_\eta$. Until $i$ first defects at $DD$, her own $D$-value there stays at its departure value $d_\eta$. That first defection fixes the entry and greedy play thereafter stays at $DD$. Thus only player $i$'s experiments and their recoveries can update $Q_i(DD,C)$ and $Q_i(C_iD,D)$.

On $DD\xrightarrow{i:C}C_iD\to DD$, player $i$ experiments with $C$ at date~0 and defects at \(C_iD\) at date~1, returning memory to \(DD\) at date~2. Her Q-values after each move satisfy
\begin{equation}\label{eq:p1-own-moves}
\begin{aligned}
 Q_{i,1}(DD,C)&=\big[(1-\alpha)Q_{i,0}(DD,C)
       +\alpha\{\rho_C+\delta Q_{i,0}(C_iD,D)\}\big]_{\mathrm{grid}},\\
 Q_{i,2}(C_iD,D)&=\big[(1-\alpha)Q_{i,0}(C_iD,D)
       +\alpha\delta\max\{d_\eta,Q_{i,1}(DD,C)\}\big]_{\mathrm{grid}}.
\end{aligned}
\end{equation}
\proofpart{p1:own-B}{Q-values on the closed path}
The same targets apply if player $i$ cooperates again upon returning to $DD$. Taking maxima over the closed path, Lemma~\ref{cl:last}(i) gives
\[
\begin{aligned}
 \max Q_i(DD,C)&\le \rho_C+\delta\max Q_i(C_iD,D)+O(\eta),\\
 \max Q_i(C_iD,D)&\le \delta\max\{d_\eta,\max Q_i(DD,C)\}+O(\eta).
\end{aligned}
\]
If \(\max Q_i(DD,C)\ge d_\eta\), substitution would give
\[
 (1-\delta^2)d_\eta\le (1-\delta^2)\max Q_i(DD,C)\le \rho_C+O(\eta),
\]
impossible since \(\rho_C<0\). Hence \(i\) defects at the first return. The target \(\delta d_\eta\) for \(Q_i(C_iD,D)\) fixes \(d_\eta\) and strictly decreases larger entries (\eqref{eq:grid-floor-update}). Closure and the floor give \(Q_i(C_iD,D)=d_\eta\). Thus \(Q_i(DD,C)\) is periodic under the constant target \(\rho_C+\delta d_\eta\). Lemma~\ref{cl:last}(i) makes it a fixed point and gives
\[
 \bigl|Q_i(DD,C)-(\rho_C+\delta d_\eta)\bigr|\le\frac{\eta}{2\alpha}.
\]

\proofstep{3}{p1:partner}{The nonexperimenter's Q-values}
On \(DD\xrightarrow{i:C}C_iD\to DD\), player \(j\) defects twice and \(Q_j(DD,C)<d_\eta\) by Step~\ref{p1:own}. Hence
\begin{equation}\label{eq:p1-partner-moves}
\begin{aligned}
 Q_{j,1}(DD,D)&=\big[(1-\alpha)d_\eta+
    \alpha\{\rho_D+\delta Q_{j,0}(C_iD,D)\}\big]_{\mathrm{grid}},\\
 Q_{j,2}(C_iD,D)&=\big[(1-\alpha)Q_{j,0}(C_iD,D)
             +\alpha\delta Q_{j,1}(DD,D)\big]_{\mathrm{grid}} .
\end{aligned}
\end{equation}
Only \(i\)'s experiments update \(Q_j(C_iD,D)\). Each such experiment starts with $Q_j(DD,D)=d_\eta$. The two rounded updates thus define the same nondecreasing scalar map at every departure. On the closed path, its periodic point is fixed. Substitution in \eqref{eq:p1-partner-moves} introduces rounding errors of at most $\alpha\delta\eta/2$ and $\eta/2$, respectively. At the fixed point,
\[
 \left|\alpha(1-\alpha\delta^2)Q_j(C_iD,D)
       -\alpha^2\delta\rho_D-\alpha\delta(1-\alpha)d_\eta\right|
 \le \frac{(1+\alpha\delta)\eta}{2}.
\]
Dividing by $\alpha(1-\alpha\delta^2)$ and using $d_\eta=O(\eta)$ gives the asymmetric $D$-value in \eqref{eq:pure-dd}. At recovery both $D$-values at $DD$ again equal $d_\eta$. Equations~\eqref{eq:p1-own-moves} and~\eqref{eq:p1-partner-moves} account for every other updated entry. Each experiment therefore restores its departure state. Since the states of $X_1$ communicate under these experiments, $X_1$ is a singleton.

We will also need the exact choice among the grid fixed points for target $\rho_C+\delta d_\eta$. At a pure $DD$ singleton, prescribe $DD\to CC$. Both $C$-values at $DD$ start at $\rho_C+O(\eta)$ and update toward at least $1+\delta d_\eta$. For small $\eta$ they therefore exceed the greatest grid fixed point for target $\rho_C+\delta d_\eta$, itself $\rho_C+O(\eta)$. All later targets for these entries are at least $\rho_C+\delta d_\eta$, so monotonicity keeps both above or equal to that fixed point. Communication in $\mathcal X$ gives a path back to the singleton, where both entries are fixed. Both must therefore equal the greatest fixed point.

Combining Steps~\ref{p1:arrows}--\ref{p1:partner} with Lemma~\ref{lem:collusion-foundations}(ii) gives, for $j\ne i$,
\begin{equation}\label{eq:pure-dd}
\renewcommand{\arraystretch}{1.4}
\begin{array}{c|cc}
 m & Q_i(m,C) & Q_i(m,D)\\ \hline
 CC & [\rho_C+\delta d_\eta-\tfrac{\eta}{2\alpha},\,1+\tfrac{\delta\rho_D}{1-\delta}+\tfrac{\eta}{2\alpha}]
       & [d_\eta,\,\tfrac{\rho_D}{1-\delta}]\\
 C_iD & \le d_\eta & d_\eta\\
 C_jD & \le Q_i(C_jD,D) & \tfrac{\alpha\delta\rho_D}{1-\alpha\delta^2}+O(\eta)\\
 DD & \rho_C+O(\eta) & d_\eta
\end{array}.
\end{equation}
The two asymmetric $C$-values have the same lower bound as $Q_i(CC,C)$.

For player~1's experiment let \(T\ge2\) be the first subsequent date at which greedy play reaches a fixed point with memory \(DD\). The first move raises \(Q_2(DD,D)\) above \(d_\eta\) for small \(\eta\). Recovery therefore requires at least one \(DD\) self-loop after memory returns at date~2, so \(T>2\). In the next two displays, $\rho_C$ and $\alpha\delta\rho_D/(1-\alpha\delta^2)$ represent the corresponding Q-values up to the $O(\eta)$ errors in \eqref{eq:pure-dd}. Entries equal to $d_\eta$ are exact. In the matrices below, yellow marks every entry updated between departure and date \(T\), including entries restored to their departure values.
\begin{equation}\label{eq:p1-own-endpoint}
 \Qpair{Player 1 at departure}{CD & Q_{1,0}(CD,C) & d_\eta \\
 DD & \rho_C & d_\eta}
 {Player 1 at recovery}{CD & Q_{1,0}(CD,C) & \Y{d_\eta} \\
 DD & \Y{\rho_C} & \Y{d_\eta}} .
\end{equation}
\begin{equation}\label{eq:p1-partner-endpoint}
 \Qpair{Player 2 at departure}{CD & Q_{2,0}(CD,C) & \frac{\alpha\delta \rho_D}{1-\alpha\delta^2} \\
 DD & \rho_C & d_\eta}
 {Player 2 at recovery}{CD & Q_{2,0}(CD,C) & \Y{\frac{\alpha\delta \rho_D}{1-\alpha\delta^2}} \\
 DD & \rho_C & \Y{d_\eta}} .
\end{equation}
All displayed entries agree exactly at departure and \(T\). For player~2's experiment, interchange the players and the memories \(CD\) and \(DC\).

\proofstep{4}{p1:exist}{Existence in $\mathcal X$}\label{app:pure-dd-existence}
It suffices to reach memory $DD$ with
\begin{equation}\label{eq:p1-existence-rank}
 Q_i(m,C)<d_\eta\quad (i=1,2,\ m=CD,DC),\qquad Q_2(DD,C)<d_\eta .
\end{equation}

\proofpart{p1:exist-A}{Reach these inequalities}
From any state in $\mathcal X$, prescribe mutual defection to reach memory $DD$. For player $i$, repeat
\[
 DD\to C_iD\to C_iD\to DD\to DD .
\]
Throughout this block her opponent defects. At each of $DD$ and $C_iD$, both of $i$'s entries update once per traversal, with unrounded fixed values $(\rho_C,0)$ in $(C,D)$ order. Over one traversal the unrounded maximum error contracts by the factor $1-\alpha(1-\delta)$, since the continuation maximum is $1$-Lipschitz and each entry updates. By Lemma~\ref{lem:limiting-scores}, enough traversals bring all four rounded entries within $O(\eta)$ of these values.

Insert the three moves $DD\to C_jD\to C_iD\to DD$, repeating the four-move block before each insertion until its four entries are again within $O(\eta)$ of their fixed values. Only the middle move of an insertion updates $Q_i(C_jD,C)$. Its target is $\rho_C+\delta\max_b Q_i(C_iD,b)=\rho_C+O(\eta)$ because the first move updates only the $DD$ row. Each insertion multiplies the weight on the initial entry by $1-\alpha$. After sufficiently many insertions, repeat the four-move block until its four entries again have this accuracy. Then
\[
 \max_{m\in\{DD,CD,DC\}}|Q_i(m,C)-\rho_C|=O(\eta).
\]
Apply this construction first to player~1, then to player~2. During player~2's block, player~1 cooperates only at $DD$, so her two asymmetric $C$-values stay fixed. All prescribed moves stay in $\mathcal X$, and $\rho_C<0$ gives \eqref{eq:p1-existence-rank}.

\proofpart{p1:exist-B}{Close the set of $DD$ fixed points under single experiments}
The four asymmetric $C$-values in \eqref{eq:p1-existence-rank} lie strictly below the defection floor. Thus $CD\to DD$ and $DC\to DD$ under greedy play. Initially player~2 also defects at $DD$ and continues to do so, since her $C$-value there stays fixed. The only possible nonconstant greedy cycle is $DD\to CD\to DD$. Player~1's discounted return from cooperating at $DD$ on that cycle is $\rho_C/(1-\delta^2)<0$, contrary to Lemma~\ref{lem:collusion-foundations}(i). Finiteness therefore gives a greedy $DD$ fixed point.

From any such fixed point, let player $i$ experiment. Player $j$'s $C$-value at $DD$ is frozen at or below $d_\eta$, with priority for $D$ at equality. She therefore always defects at $DD$ during recovery. The four asymmetric $C$-values remain fixed, and the same negative-return argument excludes $DD\to C_iD\to DD$. Thus either experiment reaches another $DD$ fixed point with the same four asymmetric $C$-values. The finite graph of $DD$ fixed points reachable in this way is closed under both experiments, so any of its closed communicating classes is a pure $DD$ first-order recurrent class in $\mathcal X$.
\end{proof}

\subsection{Proof of Proposition~\ref{prop:avoid}}\label{pf:prop2}
\begin{proof}[\nopunct]
Fix a sufficiently fine grid. Suppose a first-order recurrent class $X_1\in\mathcal R_1$ contains a state with memory $CD$ or $DC$ but none with memory $CC$. We derive a contradiction.

\proofstep{1}{p2:restricted}{Restrict experiments within \(X_1\)}
\proofpart{p2:restricted-A}{Candidate cycles}
By Lemma~\ref{cl:arrow}, every zero-order recurrent class in \(X_1\) has a simple memory cycle. If a cycle visits precisely one of $CD,DC$, the player who cooperates there receives $\rho_C<0$ at that move and zero on any $DD$ move. Her return from that cooperation is negative, contradicting Lemma~\ref{lem:collusion-foundations}(i). The candidates are
\[
\begin{array}{ll}
 DD\text{ fixed point} & DD\to DD,\\
 \text{alternation} & CD\to DC\to CD,\\
 \text{Triangle 1} & CD\to DC\to DD\to CD,\\
 \text{Triangle 2} & CD\to DD\to DC\to CD .
\end{array}
\]
On a closed path through all single experiments from $X_1$ and their recoveries, no experiment starts at $CC$. Its greedy successor is therefore fixed on that path by Lemma~\ref{cl:arrow}. Since $X_1$ contains an asymmetric memory on a greedy cycle, some state on that cycle has successor $CD$ or $DC$. The player who would defect there can instead cooperate to reach $CC$. If the greedy successor of \(CC\) were \(CC\), the resulting recovery would visit only \(CC\), contradicting first-order closure. After relabeling the players if necessary, it suffices to consider $CC\to DC$ and $CC\to DD$.

\proofpart{p2:restricted-B}{Retained experiments}
Retain the experiments in Table~\ref{tab:restrict-avoid}, where \hyperref[def:asymmetric-memory]{$C_iD$} denotes the outcome in which only $i$ cooperates. The conditions in the table refer to greedy successors at departure. Each retained experiment is followed by greedy recovery to the next zero-order recurrent class (Section~\ref{par:restricted-experiments}).
\begin{table}[H]\centering\small
\caption{Experiments Retained within a First-Order Recurrent Class Avoiding \(CC\)}\label{tab:restrict-avoid}
\renewcommand{\arraystretch}{1.14}
\begin{tabular}{@{}llcl@{}}\toprule
Orbit & Condition & Player & Experimental move\\\midrule
\(DD\) fixed point & & \(i=1,2\) & \(DD\xrightarrow{i:C}C_iD\)\\
Triangle 1 & & 1 & \(DC\xrightarrow{1:C}CD\)\\
Triangle 2 & & 1 & \(DD\xrightarrow{1:C}CC\)\\
Alternation & \(CC\to DC\) & 1 & \(CD\xrightarrow{1:C}CC\)\\
Alternation & \(CC\to DD,\ DD\to DC\) & 1 & \(DC\xrightarrow{1:D}DD\)\\
Alternation & \(CC\to DD,\ DD\not\to DC\) & 2 & \(DC\xrightarrow{2:C}CC\)\\\bottomrule
\end{tabular}
\end{table}

Let \(Y\subseteq X_1\) be the union of the orbits in a closed communicating class of the restricted graph. Take a closed path through all its orbits, experiments and recoveries.
\begin{claim}\label{cl:avoid-restrict}
\(Y\) contains a nonconstant memory cycle.
\end{claim}
Otherwise the first row retains both experiments at every orbit in \(Y\). Then \(Y\) is closed under all single perturbations, so communication gives \(Y=X_1\), contradicting the presence in \(X_1\) of a state with memory \(CD\) or \(DC\).

\proofstep{2}{p2:permanent}{Exclude \(DD\) fixed points from \(Y\)}
Suppose \(Y\) contains a greedy fixed point with memory \(DD\). Player~2 never experiments at \(CD\), so Lemma~\ref{cl:arrow} fixes her action there.
\proofpart{p2:permanent-A}{Continuation values at asymmetric memories}
If she cooperates at \(CD\), every nonconstant cycle in \(Y\) updates \(Q_1(CD,D)\). Every such update earns $\rho_D$. The continuation value is at least the defection floor $d_\eta$, the lower bound on all $D$-values in Lemma~\ref{lem:collusion-foundations}(ii). Lemma~\ref{cl:last}(i) therefore gives
\begin{equation}\label{eq:avoid-reward-floor}
 Q_1(CD,D)\ge \rho_D+\delta d_\eta-\frac{\eta}{2\alpha}.
\end{equation}
Select \(i=1\) in this case. If player~2 defects at \(CD\), the nonconstant cycle must be Triangle~2. All experiments then start at \(DD\), fixing \(DC\to CD\). Select \(i=2\). Every update of \(Q_2(DC,D)\) earns \(\rho_D\), giving the same bound. In both cases \(Q_i(C_iD,D)\ge\rho_D-O(\eta)\).

\proofpart{p2:permanent-B}{The \(C\)-value at \(DD\)}
Let \(i\) experiment at this \(DD\) fixed point. Any \(DD,C\) update for \(i\) yields \(C_iD\) or \(CC\), with target at least \(\rho_C+\delta Q_i(C_iD,D)\) or \(1+\delta d_\eta\), respectively. Thus Lemma~\ref{cl:last}(i) gives at that state
\[
 Q_i(DD,C)\ge \min\{1,\delta \rho_D+\rho_C\}-O(\eta)>d_\eta=Q_i(DD,D),
\]
where \(\rho_C>-\delta\) and \(\rho_D>1\). This contradicts greedy defection.

\proofstep{3}{p2:triangle2}{Exclude Triangle~2 from \(Y\)}
If Triangle~2 occurs, player~2's fixed action at \(CD\) is \(D\), excluding alternation and Triangle~1. Step~\ref{p2:permanent} excludes \(DD\) fixed points. Only player~1 now experiments, fixing all of player~2's greedy actions.
\proofpart{p2:triangle2-A}{Greedy defection at \(DD\)}
Starting at $DD$, player~1 receives $\rho_D,\rho_C,0$ in succession. The cycle return $V(\rho_D,\rho_C,0)$ is the discounted sum obtained by repeating these payoffs in this order, as in \eqref{eq:cycle-return}. Lemma~\ref{lem:collusion-foundations}(i) gives
\[
 Q_1(DD,D)=V(\rho_D,\rho_C,0)+O(\eta),\qquad
 V(\rho_D,\rho_C,0)=\frac{\rho_D+\delta\rho_C}{1-\delta^3}>0.
\]

\proofpart{p2:triangle2-B}{Experimental cooperation at \(DD\)}
For \(DD\xrightarrow{1:C}CC\), apply Lemma~\ref{cl:last}(ii) with the discounted return on Triangle~2 from each entry.
\[
\begin{array}{c|ccc}
 \text{Q-value}&Q_1(DD,D)&Q_1(DC,C)&Q_1(CD,D)\\\hline
 \text{cycle return}&V(\rho_D,\rho_C,0)&\rho_C+\delta^2 V(\rho_D,\rho_C,0)&\delta V(\rho_D,\rho_C,0)
\end{array}
\]
All three entries update. Player~2's fixed actions give each entry its cycle successor at every update, and the three returns satisfy the corresponding discounted payoff equations.

The target for \(Q_1(CC,D)\) is bounded below by \(\rho_D+\delta Q_1(DC,C)\) if \(CC\to DC\), and \(\delta Q_1(DD,D)\) if \(CC\to DD\). Each \(DD,C\) update targets at least \(1+\delta Q_1(CC,D)\). Applying Lemma~\ref{cl:last}(i) twice gives
\begin{equation}\label{eq:triangle-return}
 Q_1(DD,C)\ge
 \begin{cases}
 1+\delta V(\rho_D,\rho_C,0)-O(\eta), &CC\to DC,\\
 1+\delta^2 V(\rho_D,\rho_C,0)-O(\eta), &CC\to DD.
 \end{cases}
\end{equation}
The smaller bound exceeds the cycle's \(D\)-value for small \(\eta\), since \(\rho_D+\delta\rho_C<1\) gives
\[
 1-(1-\delta^2)V(\rho_D,\rho_C,0)
 =\frac{\delta^2+(1+\delta)(1-\rho_D-\delta\rho_C)}{1+\delta+\delta^2}>0.
\]
Thus Triangle~2 cannot occur in \(Y\).

\proofpart{p2:triangle2-C}{The successor of \(DD\)}
On alternation and Triangle~1, player~2 cooperates at \(CD\). Neither permits experiments at \(DD\), fixing its successor by Lemma~\ref{cl:arrow}.

\proofstep{4}{p2:alternation}{Establish that \(Y\) contains alternation}
The alternating returns are
\[
 V(\rho_C,\rho_D)=\frac{\delta \rho_D+\rho_C}{1-\delta^2},\qquad
 V(\rho_D,\rho_C)=\frac{\rho_D+\delta\rho_C}{1-\delta^2}.
\]
\begin{claim}\label{cl:avoid-triangle1}
If player~2 defects at every visit to \(DC\) on the closed path, then \(Y\) contains no Triangle~1 orbit.
\end{claim}
Whenever \(Q_1(DC,C)\) or \(Q_1(CD,D)\) updates, the next memory is \(CD\) or \(DC\), respectively. Both update on alternation or on Triangle~1 with its experiment. The identities
\[
 \rho_C+\delta V(\rho_D,\rho_C)=V(\rho_C,\rho_D),\qquad \rho_D+\delta V(\rho_C,\rho_D)=V(\rho_D,\rho_C)
\]
and Lemma~\ref{cl:last}(ii) bound both entries below by their alternating returns minus \(O(\eta)\). At memory \(DC\) on Triangle~1, defection yields \(V(0,\rho_C,\rho_D)+O(\eta)\). The return to cooperating on alternation exceeds the return to defecting on Triangle~1, since
\begin{equation}\label{eq:triangle-gap}
 V(\rho_C,\rho_D)-\frac{\delta(\delta \rho_D+\rho_C)}{1-\delta^3}
 =\frac{(\delta \rho_D+\rho_C)(1-\delta)}{(1-\delta^2)(1-\delta^3)}>0.
\end{equation}
Thus the required defection at \(DC\) cannot be greedy. This proves the claim.

If every orbit followed Triangle~1, only player~1 would experiment, fixing player~2's defection at \(DC\). The claim would exclude every orbit. Thus \(Y\) contains alternation.

\proofstep{5}{p2:ccdc}{Exclude \(CC\to DC\)}
\proofpart{p2:ccdc-A}{The experiment on alternation}
Under $CC\to DC$, Table~\ref{tab:restrict-avoid} assigns every remaining experiment to player~1. Player~2 therefore defects at $DC$ throughout the closed path, as she does on alternation. Claim~\ref{cl:avoid-triangle1} excludes Triangle~1.

\proofpart{p2:ccdc-B}{Comparison of Q-values at \(CD\)}
On \(CD\xrightarrow{1:C}CC\to DC\), with local departure date zero,
\begin{equation}\label{eq:p2-ccdc-moves}
\begin{aligned}
 Q_{1,1}(CD,C)&=\big[(1-\alpha)Q_{1,0}(CD,C)+\alpha\{1+\delta\max_b Q_{1,0}(CC,b)\}\big]_{\mathrm{grid}},\\
 Q_{1,2}(CC,D)&=\big[(1-\alpha)Q_{1,0}(CC,D)+\alpha\{\rho_D+\delta\max_b Q_{1,1}(DC,b)\}\big]_{\mathrm{grid}} .
\end{aligned}
\end{equation}
Player~2 always cooperates at \(CD\), and \(CC\to DC\) is fixed, so these target functions cover all updates. Step~\ref{p2:alternation} bounds \(Q_1(DC,C)\) below by \(V(\rho_C,\rho_D)-O(\eta)\). Lemma~\ref{cl:last}(i), first at \(CC,D\), then at \(CD,C\), gives respective lower bounds \(V(\rho_D,\rho_C)-O(\eta)\) and \(1+\delta V(\rho_D,\rho_C)-O(\eta)\). On alternation, \(Q_1(CD,D)=V(\rho_D,\rho_C)+O(\eta)\), so
\[
 Q_1(CD,C)-Q_1(CD,D)\ge1-(1-\delta)V(\rho_D,\rho_C)-O(\eta)>0,
\]
since \(\rho_D+\delta\rho_C<1\) and \((1-\delta)V(\rho_D,\rho_C)=(\rho_D+\delta\rho_C)/(1+\delta)\). This contradicts greedy defection at \(CD\).

\proofstep{6}{p2:ccdd}{Exclude \(CC\to DD\)}
The successor of \(DD\) is fixed by Part~\ref{p2:triangle2-C}.

\proofpart{p2:ccdd-A}{The successor of \(DD\) is \(DD\) or \(CC\)}
From alternation, \(DC\xrightarrow{2:C}CC\to DD\) leads to a \(DD\) fixed point or to the cycle \(DD\leftrightarrow CC\), contradicting Step~\ref{p2:permanent} or avoidance of \(CC\), respectively.

\proofpart{p2:ccdd-B}{The successor of \(DD\) is \(DC\)}
Triangle~1 requires \(DD\to CD\). On alternation, \(DC\xrightarrow{1:D}DD\to DC\) updates \(Q_1(DC,D),Q_1(DD,D)\). Player~2's fixed actions give targets at least \(\delta Q_1(DD,D),\rho_D+\delta Q_1(DC,D)\), respectively. The discounted returns on this two-period path are \((\delta\rho_D,\rho_D)/(1-\delta^2)\), in the same order. Lemma~\ref{cl:last}(ii) gives at memory \(DC\) on the alternating cycle
\[
 Q_1(DC,D)-Q_1(DC,C)\ge \frac{\delta \rho_D}{1-\delta^2}-V(\rho_C,\rho_D)-O(\eta)
 =-\frac{\rho_C}{1-\delta^2}-O(\eta)>0.
\]
Alternation requires player~1 to cooperate there.

\proofpart{p2:ccdd-C}{The successor of \(DD\) is \(CD\)}
All experiments start at \(DC\), fixing \(CD\to DC\) by alternation. The remaining fixed moves are \(CC\to DD\to CD\).

At \(DC\) on Triangle~1, player~1's \(D\)-value is \(V(0,\rho_C,\rho_D)+O(\eta)\). For her $C$-value use the alternating return $V(\rho_C,\rho_D)$. Using this continuation return, the three fixed moves give the following discounted payoffs for \(Q_1(CD,D)\), \(Q_1(DD,C)\), and \(Q_1(CC,D)\), respectively.
\[
\begin{aligned}
 CD\to DC:&\quad \rho_D+\delta V(\rho_C,\rho_D)=V(\rho_D,\rho_C),\\
 DD\to CD:&\quad \rho_C+\delta V(\rho_D,\rho_C)=V(\rho_C,\rho_D),\\
 CC\to DD:&\quad 0+\delta V(\rho_C,\rho_D).
\end{aligned}
\]
When \(Q_1(DC,C)\) updates, outcome \(CD\) gives \(\rho_C+\delta V(\rho_D,\rho_C)=V(\rho_C,\rho_D)\). Outcome \(CC\) gives the excess
\[
 1+\delta^2 V(\rho_C,\rho_D)-V(\rho_C,\rho_D)=1-\delta \rho_D-\rho_C
 >(1-\delta)-(1-\delta^2)\rho_C>0.
\]
Here \(\rho_D<1-\delta\rho_C\). Alternation and \(DC\xrightarrow{2:C}CC\to DD\to CD\) update all four entries. Lemma~\ref{cl:last}(ii) gives \(Q_1(DC,C)\ge V(\rho_C,\rho_D)-O(\eta)\), contradicting Triangle~1 by \eqref{eq:triangle-gap}.

Only alternation remains. Player~2 alone experiments, fixing player~1's cooperation at \(DC\). Player~2's choices give
\[
 DC\to CD\to DC,\qquad DC\xrightarrow{2:C}CC\to DD\to CD .
\]
Whenever \(Q_2(DC,D)\) or \(Q_2(CD,C)\) updates, player~2 receives \(\rho_D\) or \(\rho_C\) and moves to the other memory. Applying the alternating payoff equations in Step~\ref{p2:alternation} gives \(Q_2(CD,C)\ge V(\rho_C,\rho_D)-O(\eta)\). Along the second path Lemma~\ref{cl:last}(i) yields successively
\[
\begin{aligned}
 Q_2(DD,D)&\ge \rho_D+\delta V(\rho_C,\rho_D)-O(\eta)=V(\rho_D,\rho_C)-O(\eta),\\
 Q_2(CC,D)&\ge \delta V(\rho_D,\rho_C)-O(\eta),\\
 Q_2(DC,C)&\ge 1+\delta^2 V(\rho_D,\rho_C)-O(\eta).
\end{aligned}
\]
At memory \(DC\) on the alternating cycle, \(Q_2(DC,D)=V(\rho_D,\rho_C)+O(\eta)\). Hence
\[
 Q_2(DC,C)-Q_2(DC,D)\ge 1-(1-\delta^2)V(\rho_D,\rho_C)-O(\eta)
 =1-\rho_D-\delta\rho_C-O(\eta)>0,
\]
contradicting defection at \(DC\). Steps~\ref{p2:ccdc} and~\ref{p2:ccdd} exclude both possible successors of \(CC\), contradicting Claim~\ref{cl:avoid-restrict}. Thus a first-order recurrent class that avoids \(CC\) contains no state with asymmetric memory and is pure \(DD\). Conversely, a pure \(DD\) recurrent class avoids \(CC\).
\end{proof}

\subsection{Proof of Proposition~\ref{prop:pure-cooperation}}\label{pf:prop3}\label{app:cooperative-closure}

\paragraph{Why pure cooperation requires punishment.}
Fix a pure $CC$ first-order recurrent class. Every departure is from a $CC$ fixed point, so Lemma~\ref{cl:arrow} fixes the greedy successor of each off-path memory on the closed path through all single experiments and recoveries. Suppose player~2 cooperates after $DC$. Retain only player~1's experiments, each followed by full recovery. Finiteness and closure give a closed path of such experiments. Player~2 never experiments on it, so her greedy action at $CC$ is always $C$ by Lemma~\ref{cl:arrow}. Starting at $CC$, play thus visits only $CC$ and $DC$, and player~2 always cooperates.

For each entry updated by player~1, use as its \hyperref[def:q-benchmark]{benchmark} the payoff against $C$ today plus the discounted return to mutual cooperation thereafter. This gives $1/(1-\delta)$ for $C$ and $\rho_D+\delta/(1-\delta)$ for $D$. Both values are at least $1/(1-\delta)$, so the entry played at the next memory meets the continuation bound in Lemma~\ref{cl:last}\textup{(ii)}. At each departure,
\[
 Q_1(CC,D)\ \ge\ \rho_D+\frac{\delta}{1-\delta}
             -\frac{\eta}{2\alpha(1-\delta)}
 \ >\ \frac{1}{1-\delta}+\frac{\eta}{2\alpha(1-\delta)}
 \ \ge\ Q_1(CC,C).
\]
The strict inequality holds for $\eta<\alpha(1-\delta)(\rho_D-1)$. The last bound follows from the $CC$ fixed-point update. This contradicts greedy cooperation at departure. Interchanging players gives the corresponding response after $CD$. Thus $DC\to\{CD,DD\}$ and $CD\to\{DC,DD\}$. By closure, greedy recovery after either experiment must reach a $CC$ fixed point. The first return to $CC$ therefore comes from $DD$, so $DD\to CC$.

\paragraph{Sufficiency of one-period punishment.}

Under one-period punishment, both players cooperate after $CC$ or $DD$ and defect after $CD$ or $DC$ (Figure~\ref{fig:cooperative-punishment}). The two columns give a player's discounted return from each current action when her partner follows this strategy and both follow it from the next period onward.
\begin{equation}\label{eq:coop-bench}
\renewcommand{\arraystretch}{1.35}
\begin{array}{c|cc}
 m & C & D\\ \hline
 CC,DD & 1/(1-\delta) & \rho_D+\delta^2/(1-\delta)\\
 CD,DC & \rho_C+\delta^2/(1-\delta) & \delta/(1-\delta)
\end{array}.
\end{equation}
The prescribed action's advantage is \(1+\delta-\rho_D\) at \(CC,DD\) and \(\delta-\rho_C\) at \(CD,DC\). The former is smaller because \(\rho_D>1\) and \(\rho_C<0\).

Let \(\eta\) be the maximum grid gap (Appendix~\ref{app:finite-grid}) and fix \(c_Q\ge[2\alpha(1-\delta)]^{-1}\). At a greedy fixed point with memory \(CC\), the preparation bounds in \eqref{eq:prepared-main} allow a rounding error of \(c_Q\eta\) in each Q-value. For each interval \([\theta_-,\theta_+]\) in that display, the grid bounds are
\begin{equation}\label{eq:cooperative-prepared}
 \theta_- - c_Q\eta \le Q_i(m,b)\le \theta_+ + c_Q\eta .
\end{equation}
For an equality, take \(\theta_-=\theta_+\). For a one-sided upper bound, take \(\theta_-=-\infty\).

\begin{lemma}[Closure under pairs of experiments]\label{lem:punishment-stay}
Suppose \eqref{eq:main-stay} holds. On every sufficiently fine grid, a single experiment from a prepared state followed by greedy recovery reaches a prepared state. Every edge of \(\mathcal G_2\) from a first-order recurrent class of prepared states leads to another such class.
\end{lemma}

\begin{proof}
\begingroup
\newcommand{\cv}{\tfrac{1}{1-\delta}}
\newcommand{\dv}{\tfrac{\delta}{1-\delta}}
\newcommand{\cdv}{\rho_D+\tfrac{\delta^2}{1-\delta}}
\newcommand{\dcv}{\rho_C+\tfrac{\delta^2}{1-\delta}}

\proofstep{1}{p3:margin}{Greedy comparisons and rounding}
Under the preparation bounds in \eqref{eq:prepared-main}, the calculation in \eqref{eq:delta-c} bounds the unrounded decrease in \(Q_i(CC,C)\) by \(\Delta_C\) when player \(i\) cooperates and her partner defects. By \eqref{eq:main-stay}, for all sufficiently small \(\eta\),
\begin{equation}\label{eq:coop-margin}
 (2-\alpha)\Delta_C+2c_Q\eta<1+\delta-\rho_D,
 \qquad \Delta_C=\alpha(1+\delta-\rho_C+\delta^3\Delta_C).
\end{equation}
On a greedy move prescribed by the punishment policy, the return in \eqref{eq:coop-bench} equals the current payoff plus $\delta$ times the prescribed action's return at the next memory. Hence a uniform lower or upper error in the prescribed Q-values enters the target with factor \(\delta\). Rounding preserves the allowance \(c_Q\eta\) since
\[
 (1-\alpha)c_Q\eta+\alpha\delta c_Q\eta+\eta/2\le c_Q\eta .
\]
In the matrices below, each displayed value or bound for a grid entry allows the error $c_Q\eta$ in \eqref{eq:cooperative-prepared}. Parentheses identify the players to whom a bound applies. As in \eqref{eq:p1-own-endpoint}, yellow marks entries updated between the two dates.

\proofstep{2}{p3:one}{One defection at \(CC\)}
By symmetry, let player~1 defect at date~0. The proposed return is
\[
 \underbrace{CC}_{0}\xrightarrow{1:D}\underbrace{DC}_{1}
 \to\underbrace{DD}_{2}\to\underbrace{CC}_{3}\to CC\to\cdots .
\]
At \(DC\), \eqref{eq:prepared-main} and \eqref{eq:coop-margin} make \(D\) strictly greedy. The defector's target is at most \(\rho_D+\delta(\dv+c_Q\eta)\). For her partner, \eqref{eq:grid-update} and \eqref{eq:coop-margin} give
\[
\begin{aligned}
 Q_{1,1}(CC,D)&\le\cdv+c_Q\eta,\\
 Q_{2,1}(CC,C)&\ge(1-\alpha)\cv+\alpha[\rho_C+\delta(\dv-\delta^2\Delta_C)]-c_Q\eta
               =\cv-\Delta_C-c_Q\eta,\\
 Q_{2,1}(CC,C)&\le(1-\alpha)\cv+\alpha(\rho_C+\delta\dv)+c_Q\eta
               =\cv-\alpha(1+\delta-\rho_C)+c_Q\eta .
\end{aligned}
\]
On \(DC\to DD\) the lower target, before rounding allowances, is \(\delta(\cv-\delta\Delta_C)=\dv-\delta^2\Delta_C\). On \(DD\to CC\) it is \(1+\delta(\cv-\Delta_C)=\cv-\delta\Delta_C\). The respective upper targets are \(\dv\) and \(\cv\). Thus all upper bounds persist and the greedy advantage at every arrival is at least \(1+\delta-\rho_D-\Delta_C-2c_Q\eta>0\), including subsequent \(CC\) self-loops.

Memory first returns to \(CC\) at date~3. Subsequent self-loops update each \(CC,C\) entry toward the fixed target \(\cv\) with effective step size \(\alpha(1-\delta)\). Lemma~\ref{cl:last}(i) therefore gives a finite first recovery date \(T\) at which both rounded entries are fixed. Then \(T>3\), since on a sufficiently fine grid \(Q_{2,3}(CC,C)=Q_{2,1}(CC,C)<\cv-c_Q\eta\), whereas both \(C\)-values at a \(CC\) fixed point are within \(c_Q\eta\) of \(\cv\) by Lemma~\ref{lem:collusion-foundations}(i). Both players therefore update \((CC,C)\) during recovery.
\begin{equation}\label{eq:coop-one-return}
\Qpair{Prepared \(CC\), date 0}{
 CC\ (1)&\cv&\le\cdv\\
 CC\ (2)&\cv&\le\cdv\\
 DC\ (1,2)&\le\dcv&\ge\dv-\delta^2\Delta_C\\
 DD\ (1,2)&\ge\cv-\delta\Delta_C&\le\cdv
}{\(CC\) fixed point, date \(T\)}{
 CC\ (1)&\Y{\cv}&\Y{\le\cdv}\\
 CC\ (2)&\Y{\cv}&\le\cdv\\
 DC\ (1,2)&\le\dcv&\Y{\ge\dv-\delta^2\Delta_C}\\
 DD\ (1,2)&\Y{\ge\cv-\delta\Delta_C}&\le\cdv
}
\end{equation}

\proofstep{3}{p3:second}{Possible second experiments}
If the next experiment occurs at or after the recovery date \(T\), Step~\ref{p3:one} applies again from a prepared state. It remains to consider a simultaneous experiment by both players or a second experiment at \(1\le t<T\) (Table~\ref{tab:cooperative-second-move}). For experiments at distinct dates, relabel the players so that player~1 defects first. Here \hyperref[def:asymmetric-memory]{\(C_jD\)} denotes the memory in which only player \(j\) cooperated. Either player may make the second experiment. In the last two rows, \(j\) is the partner of the second defector \(i\).
\begin{table}[H]\centering\small
\caption{Cost-Two Perturbations from a Prepared State}\label{tab:cooperative-second-move}
\begin{tabular}{@{}lll@{}}\toprule
Experiments & Date of last experiment & Move and greedy return\\\midrule
Joint defection & \(0\) & \(CC\xrightarrow{1:D,\,2:D}DD\to CC\)\\
Second cooperation & \(1\) & \(DC\xrightarrow{j:C}C_jD\to DD\to CC\)\\
Second defection & \(2\) & \(DD\xrightarrow{i:D}C_jD\to DD\to CC\)\\
Second defection & \(3\le t<T\) & \(CC\xrightarrow{i:D}C_jD\to DD\to CC\)\\\bottomrule
\end{tabular}
\end{table}

\proofpart{p3:second-A}{Joint defection}
On \(CC\to DD\to CC\) the first target is at most \(\dv+\delta c_Q\eta\), and \(\cdv-\dv=\rho_D-\delta>0\). The second target lies within \(\delta c_Q\eta\) of \(\cv\). Thus both updates preserve the prepared bounds and \eqref{eq:coop-margin} gives strict greedy choices. Both \(CC,C\) entries retain their fixed values, so recovery ends at date~2.
\begin{equation}\label{eq:coop-joint}
\Qpair{Prepared \(CC\), date 0}{
 CC&\cv&\le\cdv\\
 DD&\ge\cv-\delta\Delta_C&\le\cdv
}{\(CC\) fixed point, date 2}{
 CC&\cv&\Y{\le\cdv}\\
 DD&\Y{\ge\cv-\delta\Delta_C}&\le\cdv
}
\end{equation}

\proofpart{p3:second-B}{Successive experiments}
Let \(t\) denote the second departure date and \(\widetilde T\) the subsequent recovery date. The left panels below include the first experiment and all greedy updates through arrival at \(t\).

\proofstep{4}{p3:symmetric}{A second defection at a symmetric memory}
\proofpart{p3:symmetric-A}{Departure}
Player \(i\) defects at \((t,m)=(2,DD)\) or at \(m=CC\) for \(3\le t<T\). Before departure, Step~\ref{p3:one} gives, for each player \(i'\in\{1,2\}\),
\[
 Q_{i',t}(DD,C)\ge\cv-\delta\Delta_C-c_Q\eta,\quad
 Q_{1,t}(CC,C)=Q_{1,0}(CC,C),\quad Q_{2,t}(CC,C)\ge\cv-\Delta_C-c_Q\eta.
\]
The defector retains the upper bound \(\cdv+c_Q\eta\). For her partner \(j\), the continuation \(Q_{j,t}(C_jD,D)\ge\dv-\delta^2\Delta_C-c_Q\eta\) gives
\[
 \cv-Q_{j,t+1}(m,C)
 \le (1-\alpha)\Delta_C+\alpha(1+\delta-\rho_C+\delta^3\Delta_C)+c_Q\eta
 =(2-\alpha)\Delta_C+c_Q\eta .
\]
Her target is also at most \(\dcv+\delta c_Q\eta<\cv+\delta c_Q\eta\). Each prescribed Q-value is now at least its discounted return in \eqref{eq:coop-bench} minus \((2-\alpha)\Delta_C+c_Q\eta\). Each Q-value also satisfies the upper bound in \eqref{eq:prepared-main} with allowance \(c_Q\eta\). Step~\ref{p3:margin} propagates these bounds along \(C_jD\to DD\to CC\to CC\), with strictly positive greedy advantages by \eqref{eq:coop-margin}.

\proofpart{p3:symmetric-B}{Later single perturbations}
At a \(CC\) fixed point the cooperator's \(CC,C\) value is within \(c_Q\eta\) of \(\cv\). If a later single perturbation starts with a defection at date \(\tau\), write \(j\) for the player who cooperates. The update gives
\[
 \cv-Q_{j,\tau+1}(CC,C)-c_Q\eta
 \le \alpha[1+\delta-\rho_C+\delta(2-\alpha)\Delta_C]
 \le[1+\alpha\delta(2-\alpha)]\Delta_C<(2-\alpha)\Delta_C ,
\]
where the last inequality follows from \(\alpha[1+\delta(2-\alpha)]<\alpha(2-\alpha)(1+\delta)<(2-\alpha)\Delta_C<1+\delta-\rho_D<1\). The defector's upper bound also persists. Part~\ref{p3:symmetric-A} therefore applies to each such single perturbation.

In the display for the second experiment, \(m'\) is the other symmetric memory. At the first return to \(CC\) after the second experiment, player~2 retains her date-1 \(CC,C\) value if \(m=DD\). If \(m=CC\), the second experiment gives the same upper bound as in Step~\ref{p3:one} for player \(j\)'s \(CC,C\) entry. In either case the entry is below \(\cv-c_Q\eta\) on a sufficiently fine grid. Recovery thus includes a \(CC\) self-loop.
\begin{equation}\label{eq:coop-sym-depart}
\Qpair{Second departure at \(m\), date \(t\)}{
 m\ (i)&\ge\cv-\Delta_C&\le\cdv\\
 m\ (j)&\ge\cv-\Delta_C&\le\cdv\\
 m'\ (i,j)&\ge\cv-\Delta_C&\le\cdv\\
 C_jD\ (i,j)&\le\dcv&\ge\dv-\delta^2\Delta_C
}{\(CC\) fixed point, date \(\widetilde T\)}{
 m\ (i)&\Y{\ge\cv-(2-\alpha)\Delta_C}&\Y{\le\cdv}\\
 m\ (j)&\Y{\ge\cv-(2-\alpha)\Delta_C}&\le\cdv\\
 m'\ (i,j)&\Y{\ge\cv-(2-\alpha)\Delta_C}&\le\cdv\\
 C_jD\ (i,j)&\le\dcv&\Y{\ge\dv-(2-\alpha)\Delta_C}
}
\end{equation}

\proofstep{5}{p3:asymmetric}{A second cooperation at an asymmetric memory}
\proofpart{p3:asymmetric-A}{Departure}
At \(t=1\), let \(j\) cooperate at \(DC\) while \(i\ne j\) defects. Even when \(C_jD=DC\), both continuations in \eqref{eq:grid-update} use the date-1 values. The cooperator's target is at most \(\rho_C+\delta(\dv+c_Q\eta)\). The defector's satisfies
\[
 \rho_D-\delta-\delta^3\Delta_C-\delta c_Q\eta
 \le \rho_D+\delta Q_{i,1}(C_jD,D)-\dv
 \le \rho_D-\delta+\delta c_Q\eta .
\]
Since \(\rho_D>\delta\) and \(\delta^3<\delta^2\), averaging with the old value yields
\[
 -\delta^2\Delta_C-c_Q\eta\le Q_{i,2}(DC,D)-\dv\le\alpha(\rho_D-\delta)+c_Q\eta .
\]

\proofpart{p3:asymmetric-B}{Greedy recovery and later experiments}
On \(C_jD\to DD\to CC\to CC\), the same lower targets as in Step~\ref{p3:one} preserve its lower bounds. The rounding estimate in Step~\ref{p3:margin} also preserves the uniform upper allowance \(\alpha(\rho_D-\delta)+c_Q\eta\). When a subsequent single perturbation begins with a defection from a \(CC\) fixed point, the defector's and cooperator's targets are bounded above by
\[
 \cdv+\delta[\alpha(\rho_D-\delta)+c_Q\eta],\qquad
 \dcv+\delta[\alpha(\rho_D-\delta)+c_Q\eta],
\]
respectively. The cooperator again starts within \(c_Q\eta\) of \(\cv\), so her updated \(C\)-value is at least \(\cv-\Delta_C-c_Q\eta\) by Step~\ref{p3:one}. On every such recovery the greedy advantage is therefore at least
\[
 1+\delta-\rho_D-\Delta_C-\alpha(\rho_D-\delta)-2c_Q\eta>0,
\]
since \(\alpha(\rho_D-\delta)<\alpha(1-\Delta_C)<(1-\alpha)\Delta_C\) by \eqref{eq:coop-margin} and \(\Delta_C>\alpha\).

On both branches player~2's \(CC,C\) value from date~1 is below \(\cv-c_Q\eta\) at the first return, so recovery includes a self-loop at \(CC\). For \(j=1\), both players update \((CD,D)\) on \(DC\xrightarrow{1:C}CD\to DD\to CC\).
\begin{equation}\label{eq:coop-asym-depart}
\Qpair{Second departure at \(DC\), date 1}{
 DC\ (1)&\le\dcv&\le\dv\\
 DC\ (2)&\le\dcv&\le\dv\\
 CD\ (1,2)&\le\dcv&\ge\dv-\delta^2\Delta_C\\
 DD\ (1,2)&\ge\cv-\delta\Delta_C&\le\cdv\\
 CC\ (1,2)&\ge\cv-\Delta_C&\le\cdv
}{Player 1 cooperates, recovery at \(\widetilde T\)}{
 DC\ (1)&\Y{\le\dcv}&\le\dv\\
 DC\ (2)&\le\dcv&\Y{\le\dv+\alpha(\rho_D-\delta)}\\
 CD\ (1,2)&\le\dcv&\Y{\ge\dv-\delta^2\Delta_C}\\
 DD\ (1,2)&\Y{\ge\cv-\delta\Delta_C}&\le\cdv\\
 CC\ (1,2)&\Y{\cv}&\le\cdv
}
\end{equation}
For \(j=2\) the path is \(DC\xrightarrow{2:C}DC\to DD\to CC\). Player~2 updates both actions at \(DC\). Player~1 updates \((DC,D)\) twice, with second target at most \(\dv+\delta c_Q\eta\).
\begin{equation}\label{eq:coop-asym-self}
\Qpair{Second departure at \(DC\), date 1}{
 DC\ (1)&\le\dcv&\le\dv\\
 DC\ (2)&\le\dcv&\le\dv\\
 DD\ (1,2)&\ge\cv-\delta\Delta_C&\le\cdv\\
 CC\ (1,2)&\ge\cv-\Delta_C&\le\cdv
}{Player 2 cooperates, recovery at \(\widetilde T\)}{
 DC\ (1)&\le\dcv&\Y{\le\dv+\alpha(\rho_D-\delta)}\\
 DC\ (2)&\Y{\le\dcv}&\Y{\le\dv}\\
 DD\ (1,2)&\Y{\ge\cv-\delta\Delta_C}&\le\cdv\\
 CC\ (1,2)&\Y{\cv}&\le\cdv
}
\end{equation}

\proofstep{6}{p3:prepare}{Recovering the prepared bounds}\label{par:restore-preparation}
Start in a first-order recurrent class of prepared states. After a cost-two perturbation and greedy recovery, consider any first-order recurrent class reachable by zero or more single perturbations. In each such recurrent class, Steps~\ref{p3:second}--\ref{p3:asymmetric} show that every state is a \(CC\) fixed point and that each single perturbation follows \(CC\xrightarrow{i:D}C_jD\to DD\to CC\), with both players cooperating on return. Alternate the experimenters with full recovery between turns.

\begin{claim}\label{claim:alternation-prepare}
Suppose the players take turns defecting in single perturbations from \(CC\) fixed points, and every return is direct. If both players satisfy the prepared upper bounds at \((CD,C)\), \((DC,C)\), and \((DD,D)\), a prepared state is reached after finitely many turns.
\end{claim}
\par\noindent\textbf{Proof of the claim.}\enspace
Finiteness gives two departures from the same state with the same next experimenter. The intervening closed path includes both players' experiments. At each departure state insert one greedy self-loop. It leaves the Q-values unchanged.

\proofpart{p3:prepare-A}{Upper bounds}
Both actions at \(CC\), \(D\) at \(CD,DC\), and \(C\) at \(DD\) are updated for each player. Substituting the discounted return in \eqref{eq:coop-bench} for the prescribed action at the next memory gives the following targets on a direct return.
\[
\begin{aligned}
 CC\xrightarrow{i:D}C_jD &: &\rho_D+\delta\dv&=\cdv, & \rho_C+\delta\dv&\le\cv,\\
 C_jD\to DD &: & \delta\cv&=\dv,\\
 DD\to CC,\quad CC\to CC &: & 1+\delta\cv&=\cv .
\end{aligned}
\]
The continuation maximum is attained by the prescribed action at each successor memory along these returns. Lemma~\ref{cl:last}(ii) thus gives all five upper bounds with allowance \(c_Q\eta\).

\proofpart{p3:prepare-B}{Lower bounds}
Let \(\underline Q(CC,C)\) be the minimum of \(Q_{i,t}(CC,C)\) over both players and all dates on this closed path. Apply Lemma~\ref{cl:last}(i) first on \(DD\to CC\), then on \(C_jD\to DD\). Since \(\delta c_Q\eta+\eta/(2\alpha)\le c_Q\eta\),
\[
\begin{aligned}
 Q_i(DD,C)&\ge 1+\delta[\underline Q(CC,C)+c_Q\eta]-c_Q\eta,\\
 Q_i(C_jD,D)&\ge\delta\{1+\delta[\underline Q(CC,C)+c_Q\eta]\}-c_Q\eta .
\end{aligned}
\]
Since each player updates \((CC,C)\) on the closed path, an update attains this minimum. If it occurs on a \(CC\) self-loop, \eqref{eq:grid-update} gives \(\underline Q(CC,C)\ge\cv-\eta/[2\alpha(1-\delta)]\ge\cv-c_Q\eta\). Otherwise the partner defects at a \(CC\) fixed point. Using the departure lower bound \(\cv-c_Q\eta\) and the second inequality above gives
\[
\begin{aligned}
 \underline Q(CC,C)+c_Q\eta
 &\ge(1-\alpha)\cv+\alpha\{\rho_C+\delta^2(1+\delta[\underline Q(CC,C)+c_Q\eta])\},\\
 (1-\alpha\delta^3)[\underline Q(CC,C)+c_Q\eta]
 &\ge(1-\alpha)\cv+\alpha(\rho_C+\delta^2)
   =(1-\alpha\delta^3)(\cv-\Delta_C).
\end{aligned}
\]
In either case \(\underline Q(CC,C)\ge\cv-\Delta_C-c_Q\eta\). Substitution gives \(Q_i(DD,C)\ge\cv-\delta\Delta_C-c_Q\eta\) and \(Q_i(C_jD,D)\ge\dv-\delta^2\Delta_C-c_Q\eta\). At each \(CC\) fixed point both \(CC,C\) values are within \(c_Q\eta\) of \(\cv\). Together with Part~\ref{p3:prepare-A} and the three frozen upper bounds this proves the claim.\hfill\(\diamond\)\par

For a second experiment at a symmetric memory, Steps~\ref{p3:second}--\ref{p3:symmetric} preserve the \(DD,D\) upper bound and both asymmetric \(C\)-values stay fixed. For a second experiment at \(DC\), Part~\ref{p3:asymmetric-A} preserves the updated \(C\)-value's upper bound. All three bounds persist under later single perturbations initiated by defection. The claim therefore gives the following comparison for either player, ending on the closed alternating path.
\begin{equation}\label{eq:closure-reprepared}
\Qpair{\(CC\) fixed point before alternation}{
 CC&\cv&\le\cdv+\alpha(\rho_D-\delta)\\
 CD,DC&\le\dcv&\ge\dv-(2-\alpha)\Delta_C\\
 DD&\ge\cv-(2-\alpha)\Delta_C&\le\cdv
}{Prepared \(CC\) after alternation}{
 CC&\Y{\cv}&\Y{\le\cdv}\\
 CD,DC&\le\dcv&\Y{\ge\dv-\delta^2\Delta_C}\\
 DD&\Y{\ge\cv-\delta\Delta_C}&\le\cdv
}
\end{equation}
In the destination first-order recurrent class, every state is reachable from this prepared state by single perturbations. Step~\ref{p3:one} preserves preparation at each move.
\endgroup
\end{proof}

\begin{proof}[Proof of Proposition~\ref{prop:pure-cooperation}\textup{(ii)}]

\proofstep{7}{p3:terminal}{Closure at order two}
Every vertex of a finite directed graph reaches a closed communicating class. Apply this first in \(\mathcal G_1\) from the singleton zero-order recurrent class of the prepared state, then in \(\mathcal G_2\) from any resulting first-order recurrent class. Lemma~\ref{lem:punishment-stay} preserves preparation along both paths. Thus every reachable second-order recurrent class consists of prepared states with memory \(CC\). By \eqref{eq:coop-margin}, for both players,
\[
 Q_i(m,C)>Q_i(m,D)\quad(m\in\{CC,DD\}),\qquad
 Q_i(m,D)>Q_i(m,C)\quad(m\in\{CD,DC\}).
\]
\end{proof}

\subsection{Proof of Proposition~\ref{prop:escape}}\label{pf:prop4}
\begin{proof}[\nopunct]
By \eqref{eq:main-stay} and \(\rho_D>1\),
\[
 \alpha(1+\delta)<\alpha(2-\alpha)(1+\delta-\rho_C)<1+\delta-\rho_D<\delta.
\]
Thus \(\alpha<\delta/(1+\delta)<1/2\). Together with \(\alpha+(1-\alpha)\rho_C>0\), this gives
\begin{equation}\label{eq:entry-payoff-order}
 -\delta<-\frac{\alpha}{1-\alpha}<\rho_C .
\end{equation}
Since \(\alpha(1-\delta)<1/2\), Lemma~\ref{lem:collusion-foundations}(ii) gives \(d_\eta\ge0\) and \(Q_i(DD,D)=d_\eta\) at every greedy fixed point with memory \(DD\).

Proposition~\ref{prop:collusion-defection} now gives a pure \(DD\) first-order recurrent class in every closed communicating class \(\mathcal X\) of the positive-exploration chain on sufficiently fine grids. At date \(T_0\), start in any such pure \(DD\) class. The dates \(T_1,\ldots,T_6\) mark the ends of the corresponding steps, including greedy recovery, whenever those steps are taken. Each new cost-two perturbation begins at a recovered first-order recurrent class. The maximum grid gap is \(\eta\) (Appendix~\ref{app:finite-grid}). Numerical matrix entries carry an \(O(\eta)\) rounding error unless specified as exact. Yellow marks entries updated between the two dates shown, as in \eqref{eq:p1-own-endpoint}.

Step~\ref{p4:start} reaches a pure \(DD\) first-order recurrent class with
\begin{equation}\label{eq:four-negative}
 Q_{i,T_1}(m,C)<0\qquad (i\in\{1,2\},\ m\in\{CD,DC\}).
\end{equation}
Step~\ref{p4:prepare} starts at \(T_2\) if Step~\ref{p4:first} reaches a \(CC\) fixed point and at \(T_5\) on the two-cycle branch. At \(T_6\) both branches reach a prepared state, where the Q-values meet \eqref{eq:prepared-main} within the grid tolerance in \eqref{eq:cooperative-prepared}.

\proofstep{1}{p4:start}{Reduce the asymmetric \(C\)-values at the initial \(DD\) fixed point}
\hypertarget{entry-calibration}{}%
\begingroup
Each pair below starts at a pure \(DD\) first-order recurrent class. No move in this step visits \(CC\).

\proofpart{p4:start-A}{Own \(C\)-values}
Player~1 experiments twice on the path
\[
 \underbrace{DD}_t\xrightarrow{1:C}\underbrace{CD}_{t+1}
 \xrightarrow{1:C}\underbrace{CD}_{t+2}\to\underbrace{DD}_{t+3}.
\]
At \(t+1\), \eqref{eq:pure-dd} gives \(Q_1(CD,C)\le Q_1(CD,D)=d_\eta\). The second move gives
\begin{equation}\label{eq:calibration-double}
\begin{aligned}
 Q_{1,t+2}(CD,C)&=\big[(1-\alpha)Q_{1,t+1}(CD,C)+\alpha(\rho_C+\delta d_\eta)\big]_{\mathrm{grid}},\\
 Q_{2,t+2}(CD,D)&=\big[(1-\alpha)Q_{2,t+1}(CD,D)+\alpha\{\rho_D+\delta Q_{2,t+1}(CD,D)\}\big]_{\mathrm{grid}} .
\end{aligned}
\end{equation}
Thus \(Q_{1,t+2}(CD,C)\le\alpha\rho_C+O(\eta)<0\). Player~2's target exceeds her old \(D\)-value by \(\rho_D-(1-\delta)Q_{2,t+1}(CD,D)=(1-\alpha\delta)\rho_D/(1-\alpha\delta^2)+O(\eta)>0\). Both defect at \(t+2\). The second experiment and the return move update only the \(CD\) rows. At the first return to \(DD\), both players' \(DD\) rows match those at the first return after a single experiment. Greedy play then reaches a \(DD\) fixed point.

Repeat player~1's single perturbation. During these repetitions, only \(Q_2(CD,D)\) can change between successive \(DD\) fixed points. The extra defection raises this entry before the usual return update, whose target is unchanged. Monotone rounding therefore leaves it at least as high as at the initial fixed point. The return map in Step~\ref{p1:partner} of Appendix~\ref{pf:prop1} is nondecreasing and fixes the original value, so every subsequent iterate stays above that value and eventually reaches a grid fixed point. Greedy recovery from player~1's experiment now restores the departure state, as does recovery from player~2's through the unchanged \(DC\) row. Interchange the players and repeat from this pure \(DD\) singleton. The resulting singleton satisfies
\[
 Q_1(CD,C)<0,\qquad Q_2(DC,C)<0,\qquad
 \max\{Q_2(CD,C),Q_1(DC,C)\}\le
 \frac{\alpha\delta\rho_D}{1-\alpha\delta^2}+O(\eta).
\]

\proofpart{p4:start-B}{Player 2 at \(CD\)}
To reduce \(Q_2(CD,C)\), prescribe
\[
 \underbrace{DD}_t\xrightarrow{1:C}\underbrace{CD}_{t+1}
 \xrightarrow{2:C}\underbrace{DC}_{t+2}\to\underbrace{DD}_{t+3}.
\]
The \(DC\) rows retain their singleton values through \(t+2\), so both players defect there. From \eqref{eq:pure-dd} the first two moves give
\begin{equation}\label{eq:crosspair-three-moves}
\begin{aligned}
 Q_{2,t+1}(DD,D)&=\frac{\alpha \rho_D}{1-\alpha\delta^2}+O(\eta),\\
 Q_{2,t+2}(CD,C)&=(1-\alpha)Q_{2,t}(CD,C)+\alpha\rho_C+O(\eta),\\
 Q_{1,t+2}(CD,D)&=\frac{\alpha \rho_D}{1-\alpha\delta^2}+O(\eta).
\end{aligned}
\end{equation}
The two \(DD,C\) values are negative. On \(DC\to DD\), the continuation maxima are therefore \(d_\eta\) for player~1 and \(Q_{2,t+1}(DD,D)\) for player~2, giving
\[
 Q_{1,t+3}(DC,D)=\frac{(1-\alpha)\alpha\delta\rho_D}{1-\alpha\delta^2}+O(\eta),\qquad
 Q_{2,t+3}(DC,D)=\frac{\alpha^2\delta\rho_D}{1-\alpha\delta^2}+O(\eta).
\]
Greedy \(DD\) self-loops restore both \(DD,D\) values to \(d_\eta\) and preserve
\begin{equation}\label{eq:crosspair}
\begin{aligned}
 Q_2(CD,C)&\le\frac{(1-\alpha)\alpha\delta \rho_D}{1-\alpha\delta^2}+\alpha\rho_C+O(\eta),
 &Q_1(DC,C)&\le\frac{\alpha\delta \rho_D}{1-\alpha\delta^2}+O(\eta),\\
 Q_1(CD,C)&<0, &Q_2(DC,C)&<0 .
\end{aligned}
\end{equation}

Before revisiting \(DC\), repeat player~1's single perturbation to restore \(Q_1(CD,D)=d_\eta\). Player~1 defects at \(CD\) by \eqref{eq:crosspair}. Player~2 also defects on the first visit by \eqref{eq:crosspair} and \eqref{eq:pure-dd}. On any traversal \(DD\to CD\to DD\) the defection floor gives
\begin{equation}\label{eq:asymmetric-defection-update}
\begin{aligned}
 Q_{2,t+1}(DD,D)&\ge \alpha\{\rho_D+\delta Q_{2,t}(CD,D)\}-O(\eta),\\
 Q_{2,t+2}(CD,D)&\ge (1-\alpha)Q_{2,t}(CD,D)+\alpha\delta Q_{2,t+1}(DD,D)-O(\eta)\\
 &\ge (1-\alpha+\alpha^2\delta^2)Q_{2,t}(CD,D)+\alpha^2\delta \rho_D-O(\eta).
\end{aligned}
\end{equation}
The last affine bound has fixed point \(\alpha\delta\rho_D/(1-\alpha\delta^2)\) before rounding and slope \(1-\alpha+\alpha^2\delta^2<1\). Player~2 starts within \(O(\eta)\) of this fixed point. The accumulated lower-bound error is at most \(O(\eta)/[\alpha(1-\alpha\delta^2)]\). Hence \eqref{eq:crosspair} gives, inductively,
\[
 Q_2(CD,D)-Q_2(CD,C)\ge
 \frac{\alpha^2\delta\rho_D}{1-\alpha\delta^2}-\alpha\rho_C-O(\eta)>0.
\]
Player~2's negative \(DD,C\) value stays fixed. The only possible nonconstant greedy cycle, \(DD\leftrightarrow CD\), would give player~1 payoffs \(\rho_C,0\), contrary to Lemma~\ref{lem:collusion-foundations}(i). After each experiment, greedy play thus reaches a \(DD\) fixed point. When a fixed point recurs, Steps~\ref{p1:own} and~\ref{p1:partner} of Appendix~\ref{pf:prop1} give
\[
 Q_1(CD,D)=d_\eta,\qquad Q_2(CD,D)=\frac{\alpha\delta\rho_D}{1-\alpha\delta^2}+O(\eta),
 \qquad Q_1(DD,C)<d_\eta .
\]
The four asymmetric \(C\)-values in \eqref{eq:crosspair} stay fixed.

Now let player~2 experiment at \(DD\). On the ensuing visit to \(DC\), player~2 defects since \(Q_2(DC,C)<0\). For player~1 there are two cases.

\begin{itemize}
\item If she defects, \(Q_1(DC,C)\le Q_1(DC,D)=(1-\alpha)\alpha\delta\rho_D/(1-\alpha\delta^2)+O(\eta)\). The interchanged bound \eqref{eq:asymmetric-defection-update} raises \(Q_1(DC,D)\) by a fixed positive amount, making this preference strict.
\item If she cooperates, let \(t\) be the date of player~2's experiment at \(DD\). Player~1's target at \(DC\) is \(\rho_C+\delta d_\eta\). Thus
\[
 Q_{1,t+2}(DC,C)\le
 \frac{(1-\alpha)\alpha\delta\rho_D}{1-\alpha\delta^2}+\alpha\rho_C+O(\eta)<Q_1(DC,D).
\]
Both players defect at the ensuing \(CD\) by the rankings at departure. On \(CD\to DD\), \(Q_2(CD,D)\) remains at least \((1-\alpha)\alpha\delta\rho_D/(1-\alpha\delta^2)-O(\eta)\), above its competitor by \(-\alpha\rho_C-O(\eta)>0\).
\end{itemize}

Write \hyperref[def:asymmetric-memory]{\(C_jD\)} for the memory in which only player \(j\) cooperated. For \(j\ne i\), both cases give, with a fixed positive margin,
\[
 Q_i(C_jD,C)<\min\left\{Q_i(C_jD,D),\frac{\alpha\delta\rho_D}{1-\alpha\delta^2}\right\}.
\]
The affine bound \eqref{eq:asymmetric-defection-update} preserves a lower bound strictly between that \(C\)-value and the displayed minimum. The other player's \(C\)-value is negative. Hence both asymmetric memories continue to lead to \(DD\).

At the first return player~1 has \(Q_1(DD,C)<d_\eta\). At any subsequent \(DD\) fixed point, if player \(i\) starts a single perturbation, her partner \(j\) has \(Q_j(DD,C)\le d_\eta\), with priority for \(D\) at equality. This entry stays fixed, so only the experimenter can cooperate during recovery. Lemma~\ref{lem:collusion-foundations}(i) excludes \(DD\leftrightarrow C_iD\) as above. Thus a reachable closed communicating class under single perturbations yields a pure \(DD\) first-order recurrent class, preserving the reduced \(Q_2(CD,C)\).

\proofpart{p4:start-C}{Player 1 at \(DC\)}
Use Part~\ref{p4:start-B} at least once and repeat while \(Q_2(CD,C)\ge0\). By \eqref{eq:crosspair-three-moves} each pair lowers a nonnegative value by at least \(-\alpha\rho_C/2>0\), and an update toward \(\rho_C+\delta d_\eta\) keeps a negative value negative on a fine grid. Now interchange the players and again use at least one pair to lower \(Q_1(DC,C)\). Any intervening cooperation by player~2 at \(CD\) also targets \(\rho_C+\delta d_\eta\), since \(Q_2(DC,D)=d_\eta\) has been restored. Finitely many pairs give \eqref{eq:four-negative}. At the final singleton, reached at date \(T_1\), each player has used both actions at \(CD,DC,DD\), and the \(CC\) row has remained fixed. For \(j\ne i\),
\begin{equation}\label{eq:calibration-final}
\Qpair{Pure \(DD\) at \(T_0\)}{
 CC & Q_{i,T_0}(CC,C) & Q_{i,T_0}(CC,D)\\
 C_iD & \le d_\eta & d_\eta\\
 C_jD & \le Q_{i,T_0}(C_jD,D) & \frac{\alpha\delta \rho_D}{1-\alpha\delta^2}\\
 DD & \rho_C & d_\eta}
 {Pure \(DD\) at \(T_1\)}{
 CC & Q_{i,T_0}(CC,C) & Q_{i,T_0}(CC,D)\\
 C_iD & \Y{<0} & \Y{d_\eta}\\
 C_jD & \Y{<0} & \Y{\frac{\alpha\delta \rho_D}{1-\alpha\delta^2}}\\
 DD & \Y{\rho_C} & \Y{d_\eta}} .
\end{equation}
\endgroup

\proofstep{2}{p4:first}{Reach a \(CC\) fixed point or the cycle \(CC\leftrightarrow DD\)}
Both players experiment with \(C\) at \(T_1\). Allow subsequent single perturbations only from states with memory \(CC\) on a greedy orbit.

\proofpart{p4:first-A}{Greedy successors outside \(CC\)}
By \eqref{eq:calibration-final} and \(\max_b Q_{i,T_1}(CC,b)\ge d_\eta\ge0\),
\begin{equation}\label{eq:entry-joint-row}
\begin{aligned}
 Q_{i,T_1+1}(DD,C)
 &=\big[(1-\alpha)Q_{i,T_1}(DD,C)
    +\alpha(1+\delta\max_{b}Q_{i,T_1}(CC,b))\big]_{\mathrm{grid}}\\
 &\ge \alpha+(1-\alpha)\rho_C-O(\eta)>d_\eta .
\end{aligned}
\end{equation}
At \(DD\) the frozen defection value is \(d_\eta\), and each later cooperation target is at least \(1+\delta d_\eta\). Monotonicity preserves the strict ranking on sufficiently fine grids. At either asymmetric memory the negative \(C\)-values are frozen and defection values are at least \(d_\eta\). Thus \(C_jD\to DD\to CC\) and every greedy orbit visits \(CC\).

\proofpart{p4:first-B}{Exclude asymmetric greedy successors at \(CC\)}
Fix a reachable closed communicating class \(\mathcal C\) of the graph restricted to these perturbations (Appendix~\ref{par:restricted-experiments}). Figure~\ref{fig:entry-closed-path} gives the candidate successors.

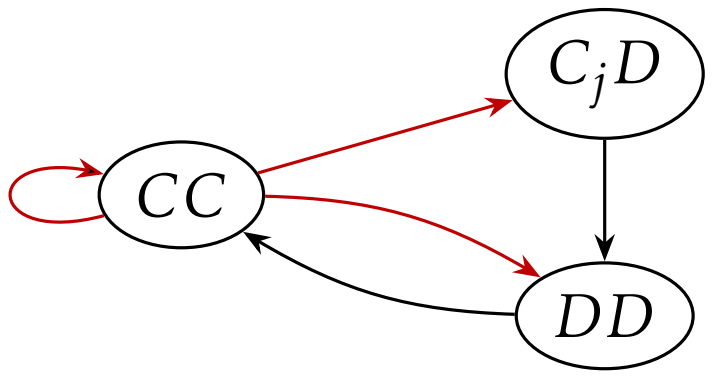
\begin{figure}[htbp]\centering
\begin{tikzpicture}[x=1cm,y=1cm]
 \node[memory] (cc) at (0,0) {\(CC\)};
 \node[memory] (as) at (2.8,.8) {\(C_jD\)};
 \node[memory] (dd) at (2.8,-.8) {\(DD\)};
 \path[transition,draw=red!75!black] (cc) edge[loop left] (cc);
 \draw[transition,draw=red!75!black] (cc) -- (as);
 \draw[transition] (as) -- (dd);
 \draw[transition,draw=red!75!black] (cc) to[bend left=15] (dd);
 \draw[transition] (dd) to[bend left=15] (cc);
\end{tikzpicture}
\caption{Possible Greedy Successors after Joint Cooperation at \(DD\). Red edges give the alternatives at \(CC\). Both asymmetric memories have the same successor. If the greedy action pair at \(CC\) is symmetric, the two unilateral experiments lead to \(CD\) and \(DC\). If it is \(C_jD\), the cooperator's experiment gives \(DD\) and the defector's gives \(CC\).}
\label{fig:entry-closed-path}\label{fig:post-joint-dd}
\end{figure}

Take a closed path traversing every member orbit and every allowed edge of \(\mathcal C\). As in \eqref{eq:cycle-return}, \(V(\pi_{i,0},\ldots,\pi_{i,\ell-1})\) is player \(i\)'s discounted return when her listed payoffs repeat in order, starting with \(\pi_{i,0}\). For either player and each visited asymmetric memory \(m\), use the following lower and upper \hyperref[def:q-benchmark]{benchmarks} for the entries updated on this path. Subtracting \(\eta/[2\alpha(1-\delta)]\) from the lower column and adding it to the upper column gives bounds on the grid entries.
\begin{equation}\label{eq:entry-cycle-bounds}
\begin{array}{c|cc}
 \text{Entry} & \text{Lower benchmark} & \text{Upper benchmark}\\ \hline
 Q_i(CC,D) & V(0,1) & \rho_D+\delta^2 V(1)\\
 Q_i(CC,C) & \text{---} & V(1)\\
 Q_i(DD,C) & V(1,0) & V(1)\\
 Q_i(m,D) & V(0,1) & \delta V(1)
\end{array}.
\end{equation}
Each player uses both actions at \(CC\) because her own experiment and the greedy choice are available. Each visited \(C_jD\) updates both \(D\)-values. The path visits \(DD\) even when every member orbit consists of a \(CC\) fixed point, since the experiments reach asymmetric memories.

The next table evaluates the current payoff plus the discounted continuation value using each column of \eqref{eq:entry-cycle-bounds}. A dash indicates that only the upper bound is needed.
\[
\renewcommand{\arraystretch}{1.2}
\begin{array}{lcc}
 \text{Move and player} & \text{Lower target} & \text{Upper target}\\ \hline
 CC\to DD,\ C_jD\to DD & \delta V(1,0) & \delta V(1)\\
 DD\to CC & 1+\delta V(0,1) & 1+\delta V(1)\\
 CC\to CC & \text{---} & 1+\delta V(1)\\
 CC\to C_jD,\ i\ne j & \rho_D+\delta V(0,1) & \rho_D+\delta^2 V(1)\\
 CC\to C_jD,\ i=j & \text{---} & \rho_C+\delta^2 V(1)
\end{array}
\]
Since \(\delta V(1,0)=V(0,1)\), \(1+\delta V(0,1)=V(1,0)\), and \(1+\delta V(1)=V(1)\), the remaining comparisons reduce to
\[
 \rho_D-(1-\delta)V(0,1)=\rho_D-\frac{\delta}{1+\delta}>0,\qquad
 \delta V(1)<\rho_D+\delta^2V(1)<V(1),
\]
using \(1<\rho_D<1+\delta\). Lemma~\ref{cl:last}(ii) gives \eqref{eq:entry-cycle-bounds}.

A greedy \(CC\to C_jD\) would give the cycle \(CC\to C_jD\to DD\to CC\) in Figure~\ref{fig:entry-closed-path}. By Lemma~\ref{lem:collusion-foundations}(i), the cooperator's advantage from defection would be
\[
 Q_j(CC,D)-Q_j(CC,C)\ge V(0,1)-V(\rho_C,0,1)-O(\eta)
 =\frac{\delta(1-\delta)}{(1-\delta^2)(1-\delta^3)}
   -\frac{\rho_C}{1-\delta^3}-O(\eta)>0 .
\]
This excludes both asymmetric successors. The two unilateral experiments from either remaining orbit visit both asymmetric memories.

\proofpart{p4:first-C}{Select the state at \(T_2\)}
Traverse the closed path above, then stop at a state with memory \(CC\) as specified below. In each case, the highlighted entries are exactly those updated. Their bounds follow from \eqref{eq:entry-cycle-bounds} and the cycle returns, with \(j\ne i\).

If every member orbit consists of a \(CC\) fixed point, stop at any of these states. Denote the date by \(T_2\) and continue at Part~\ref{p4:prepare-B}.
\begin{equation}\label{eq:first-permanent}
\Qpair{Pure \(DD\) at \(T_1\)}{
 CC& Q_{i,T_1}(CC,C)&Q_{i,T_1}(CC,D)\\
 C_iD&[\rho_C,0)&d_\eta\\
 C_jD&[\rho_C,0)&\frac{\alpha\delta \rho_D}{1-\alpha\delta^2}\\
 DD&\rho_C&d_\eta
}{\(CC\) fixed point at \(T_2\)}{
 CC&\Y{V(1)}&\Y{[V(0,1),\rho_D+\delta^2V(1)]}\\
 C_iD&[\rho_C,0)&\Y{[V(0,1),\delta V(1)]}\\
 C_jD&[\rho_C,0)&\Y{[V(0,1),\delta V(1)]}\\
 DD&\Y{[V(1,0),V(1)]}&d_\eta
}
\end{equation}

Otherwise stop at the state with memory \(CC\) on a two-cycle and denote the date by \(T_2\). Here \(Q_i(CC,C)\le Q_i(CC,D)\) exactly.
\begin{equation}\label{eq:first-cycle}
\Qpair{Pure \(DD\) at \(T_1\)}{
 CC& Q_{i,T_1}(CC,C)&Q_{i,T_1}(CC,D)\\
 C_iD&[\rho_C,0)&d_\eta\\
 C_jD&[\rho_C,0)&\frac{\alpha\delta \rho_D}{1-\alpha\delta^2}\\
 DD&\rho_C&d_\eta
}{Two-cycle, \(m_{T_2}=CC\)}{
 CC&\Y{[\rho_C,V(0,1)]}&\Y{V(0,1)}\\
 C_iD&[\rho_C,0)&\Y{[V(0,1),\delta V(1)]}\\
 C_jD&[\rho_C,0)&\Y{[V(0,1),\delta V(1)]}\\
 DD&\Y{V(1,0)}&d_\eta
}
\end{equation}

\proofstep{3}{p4:train}{Train the \(C\)-values at \(CC\)}
From \eqref{eq:first-cycle}, let player~1, then player~2, repeatedly experiment with \(C\) at \(CC\), with full recovery after each experiment.

\proofpart{p4:train-A}{Player 1 cooperates}
Starting at \(t\), the first three moves give
\[
 \underbrace{CC}_{t}\xrightarrow{1:C}\underbrace{CD}_{t+1}\to\underbrace{DD}_{t+2}\to\underbrace{CC}_{t+3}.
\]
By \eqref{eq:entry-cycle-bounds} and \eqref{eq:first-cycle}, player~2's defection target exceeds her departure value.
\begin{equation}\label{eq:entry-partner-training}
 \rho_D+\delta Q_{2,t}(CD,D)-Q_{2,t}(CC,D)
 \ge \rho_D-(1-\delta)V(0,1)-O(\eta)
 =\rho_D-\frac{\delta}{1+\delta}-O(\eta)>0 .
\end{equation}
At departure, \((Q_{2,t}(CC,D),Q_{2,t}(DD,C))\) is fixed by each update on the two-cycle (Lemma~\ref{lem:collusion-foundations}(i)). Monotonicity of these updates preserves the pair as a coordinatewise lower bound. During recovery \(CC\to CD\) has the same lower target relative to the departure value, and \(CD\to DD\) leaves the pair fixed. Player~2 therefore defects at every \(CC\) visit, since her \(CC,C\) value and priority at equality stay fixed. Part~\ref{p4:first-B} leaves two possible memory cycles in \(\mathcal C\). Since player~2 defects at \(CC\), recovery reaches a \(CC\leftrightarrow DD\) cycle.

Allow one greedy traversal between recovery and the next experiment. On the closed path between successive departures from the same state, player~1's four updated entries have targets
\begin{equation}\label{eq:entry-coop-updates}
\begin{aligned}
 CC\to CD&:\quad \rho_C+\delta Q_{1,t}(CD,D),\\
 CD\to DD,\quad CC\to DD&:\quad \delta Q_{1,t}(DD,C),\\
 DD\to CC&:\quad 1+\delta\max_{b}Q_{1,t}(CC,b).
\end{aligned}
\end{equation}
Hold the unplayed entries at their grid values. The following values of \(\widetilde Q_1\), the Q-matrix updated without rounding in Lemma~\ref{lem:limiting-scores}, are fixed by all four updates in \eqref{eq:entry-coop-updates}.
\[
 \widetilde Q_1(CD,D)=\widetilde Q_1(CC,D)=\delta\widetilde Q_1(DD,C)=V(0,1),\qquad
 \widetilde Q_1(CC,C)=\rho_C+\delta V(0,1).
\]
Indeed, the frozen $CD,C$ value is negative and the frozen $DD,D$ value is $d_\eta=O(\eta)$. Thus the positive values $\widetilde Q_1(CD,D)$ and $\widetilde Q_1(DD,C)$ make $D$ greedy at $CD$ and $C$ greedy at $DD$ in the unrounded comparison. At $CC$ the defection advantage is $-\rho_C+\delta/(1+\delta)>0$. Lemma~\ref{lem:limiting-scores} bounds the difference between the rounded entries and the displayed fixed values by \(O(\eta)\) throughout the closed path, so both players defect on return at \(t+3\) and resume the two-cycle. The only \(CD\) visit in each repetition is then at \(t+1\), before any update to the departure \(DD\) row. Every update of \(Q_2(CD,D)\) therefore targets \(\delta Q_{2,t}(DD,C)=V(0,1)+O(\eta)\). Lemma~\ref{cl:last}(i) therefore gives \(Q_2(CD,D)=V(0,1)+O(\eta)\) on the closed path.

\proofpart{p4:train-B}{Player 2 cooperates}
When the departure state recurs, interchange the players, using
\[
 \underbrace{CC}_{t}\xrightarrow{2:C}\underbrace{DC}_{t+1}\to\underbrace{DD}_{t+2}\to\underbrace{CC}_{t+3}.
\]
Interchanging the players in Part~\ref{p4:train-A} gives \(Q_2(CC,C)=\rho_C+\delta V(0,1)+O(\eta)\) and \(Q_i(DC,D)=V(0,1)+O(\eta)\) for \(i=1,2\). Player~1's \(CC,C\) value and both \(CD\) rows are frozen. One greedy step now gives memory \(DD\) at date \(T_3\). The row labeled \(m\) applies to both asymmetric memories.
\begin{equation}\label{eq:train-2}
\Qpair{Two-cycle, \(m_{T_2}=CC\)}{
 CC&[\rho_C,V(0,1)]&V(0,1)\\
 m&[\rho_C,0)&[V(0,1),\delta V(1)]\\
 DD&V(1,0)&d_\eta
}{Two-cycle, \(m_{T_3}=DD\)}{
 CC&\Y{\rho_C+\delta V(0,1)}&\Y{V(0,1)}\\
 m&[\rho_C,0)&\Y{V(0,1)}\\
 DD&\Y{V(1,0)}&d_\eta
}
\end{equation}

\proofstep{4}{p4:release}{Return to pure \(DD\) with the \(C\)-values at \(CC\) fixed}
\proofpart{p4:release-A}{Player 2 defects at \(DD\)}
From \(T_3\), allow one greedy traversal and at each recovered two-cycle departure prescribe
\[
 \underbrace{DD}_{t}\xrightarrow{2:D}\underbrace{CD}_{t+1}\to\underbrace{DD}_{t+2}.
\]
The asymmetric \(C\)-values are negative. Thus both players defect at \(CD\), and
\begin{equation}\label{eq:entry-release-rows}
\begin{aligned}
 Q_{1,t+1}(DD,C)&=\big[(1-\alpha)Q_{1,t}(DD,C)
                  +\alpha(\rho_C+\delta Q_{1,t}(CD,D))\big]_{\mathrm{grid}},\\
 Q_{2,t+1}(DD,D)&=\big[(1-\alpha)Q_{2,t}(DD,D)
                  +\alpha(\rho_D+\delta Q_{2,t}(CD,D))\big]_{\mathrm{grid}}.
\end{aligned}
\end{equation}

\textbf{Player 1's rankings.} Up to grid error, the bounds
\[
 Q_1(DD,C)\ge V(0,1),\qquad \min\{Q_1(CC,D),Q_1(CD,D)\}\ge\delta V(0,1)
\]
hold at \(T_3\) by \eqref{eq:train-2}. They imply strict preference for \(C\) at \(DD\) and \(D\) at \(CC\), since the competing values are \(d_\eta\) and \(\rho_C+\delta V(0,1)+O(\eta)\). At every recovered departure \(Q_{1,t}(DD,C)=V(1,0)+O(\eta)\), so \eqref{eq:entry-release-rows} gives
\[
 Q_{1,t+1}(DD,C)-V(0,1)\ge
 \frac{1-\alpha[1+\delta-\rho_C+\delta(\delta-\rho_C)]}{1+\delta}-O(\eta)>0.
\]
Indeed \(\alpha(2-\alpha)(1+\delta-\rho_C)<\delta\) by \eqref{eq:main-stay}, and \((1-\alpha)(1+\delta-\rho_C)>1-\rho_C>\delta(\delta-\rho_C)\). To propagate the lower bounds, substitute \(V(0,1)\) for \(Q_1(DD,C)\) in the targets on \(CD\to DD\) and \(CC\to DD\). This gives \(\delta V(0,1)\). Substituting \(\delta V(0,1)\) for \(Q_1(CC,D)\) on \(DD\to CC\) gives \(1+\delta^2V(0,1)=V(0,1)+1-\delta\). A common error allowance of at least \(\eta/[2\alpha(1-\delta)]\) covering the initial errors is preserved by every greedy update, by the rounding estimate in Step~\ref{p3:margin}.

For the exact comparison across departures, the same moves preserve the upper bounds \(V(1,0)+O(\eta)\) on \(Q_1(DD,C)\) and \(V(0,1)+O(\eta)\) on \(Q_1(CC,D)\) and \(Q_1(CD,D)\). The experimental \(DD,C\) target is at most \(\rho_C+\delta V(0,1)+O(\eta)=V(1,0)-(1-\rho_C)+O(\eta)\). Thus the experiment strictly lowers \(Q_1(DD,C)\) and fixes \(Q_1(CC,D)\). The rounded two-cycle updates fix the departure pair and are nondecreasing in it. Hence player~1's \(CC,D\) value never increases from one departure to the next.

\textbf{Player 2's switch.} The first two moves leave \(Q_2(DD,C)\) and \(Q_2(CC,D)\) fixed. If she cooperates at \(t+2\), the two-cycle resumes with these same selected values. Each \(CD\to DD\) target for \(Q_2(CD,D)\) is at least \(\delta Q_2(DD,C)=V(0,1)+O(\eta)\). Since \(Q_{2,t}(DD,D)\le Q_{2,t}(DD,C)=V(1,0)+O(\eta)\),
\[
 Q_{2,t+1}(DD,D)-Q_{2,t}(DD,D)\ge
 \alpha[\rho_D+\delta V(0,1)-V(1,0)]-O(\eta)=\alpha(\rho_D-1)-O(\eta)>0 .
\]
Recovery preserves this gain. After finitely many experiments she defects at \(t+2\).

\proofpart{p4:release-B}{Reach a pure \(DD\) first-order recurrent class}
While player~1 cooperates at \(DD\), play alternates \(DD\to CD\to DD\). Player~2's frozen \(Q_2(DD,C)\) stays below her defection target by at least \(\rho_D-1-O(\eta)\), by the preceding \(CD,D\) bound. Indefinite alternation would give player~1 the repeating payoffs \((\rho_C,0)\), excluded by Lemma~\ref{lem:collusion-foundations}(i). Once she defects at \(DD\), her \(C\)-value there is at most \(d_\eta\), with priority for \(D\) at equality. The defection floor preserves her choice. The only remaining nonconstant cycle, \(DD\leftrightarrow DC\), gives player~2 the same excluded payoffs.

From a \(DD\) fixed point, a single perturbation starting with \(DD\xrightarrow{i:C}C_iD\to DD\) leaves the partner's \(C\)-value at \(DD\) fixed at or below \(d_\eta\). She continues to defect, and \(DD\leftrightarrow C_iD\) is excluded for player \(i\). Greedy recovery from each single perturbation therefore reaches a \(DD\) fixed point. The union of the orbits in any reachable closed communicating class is a pure \(DD\) first-order recurrent class.

\proofpart{p4:release-C}{Q-values before the second joint experiment}
At the resulting singleton, let each player in turn start a single perturbation by cooperating. Both recoveries restore the singleton by Proposition~\ref{prop:collusion-defection}. Write \(T_4\) for the last recovery date. All \(CC\) departures since \(T_3\) selected \(DD\) on a two-cycle or its recovery. Part~\ref{p4:release-A} therefore gives exactly
\[
\begin{aligned}
 Q_{i,T_4}(CC,C)&=Q_{i,T_3}(CC,C)\quad(i=1,2),\\
 Q_{2,T_4}(CC,D)&=Q_{2,T_3}(CC,D),\qquad Q_{1,T_4}(CC,D)\le Q_{1,T_3}(CC,D).
\end{aligned}
\]
The discounted return to defection at \(CC\) on the last recovered two-cycle is \(V(0,1)\), giving \(Q_{i,T_4}(CC,D)=V(0,1)+O(\eta)\) for both players. The other rows follow from Proposition~\ref{prop:collusion-defection}, with \(j\ne i\).
\begin{equation}\label{eq:release-to-pure}
\Qpair{Two-cycle, \(m_{T_3}=DD\)}{
 CC&\rho_C+\delta V(0,1)&V(0,1)\\
 C_iD&[\rho_C,0)&V(0,1)\\
 C_jD&[\rho_C,0)&V(0,1)\\
 DD&V(1,0)&d_\eta
}{Pure \(DD\) at \(T_4\)}{
 CC&\rho_C+\delta V(0,1)&\Y{V(0,1)}\\
 C_iD&[\rho_C,0)&\Y{d_\eta}\\
 C_jD&[\rho_C,0)&\Y{\frac{\alpha\delta \rho_D}{1-\alpha\delta^2}}\\
 DD&\Y{\rho_C}&\Y{d_\eta}
}
\end{equation}

\proofstep{5}{p4:replay}{Lower the \(D\)-values at \(CC\) until both players cooperate}
\hypertarget{entry-grid-tie}{}%
\proofpart{p4:replay-A}{First strict crossing}
Starting at \(T_4\), prescribe \(DD\xrightarrow{1:C,\,2:C}CC\). For the unrounded updates, initialize \((DD,C),(CC,C),(CC,D)\) at \(\rho_C,\rho_C+\delta V(0,1),V(0,1)\), respectively, as in \eqref{eq:release-to-pure}. The joint experiment gives
\begin{equation}\label{eq:replay-initial-row}
\begin{aligned}
 \widetilde Q_{i,T_4+1}(DD,C)&=\alpha V(1,0)+(1-\alpha)\rho_C>0,\\
 \widetilde Q_{i,T_4+1}(CC,D)-\widetilde Q_{i,T_4+1}(CC,C)
 &=-\rho_C+\frac{\delta}{1+\delta}>0 .
\end{aligned}
\end{equation}
The first sign uses \(\alpha+(1-\alpha)\rho_C>0\). Play therefore starts \(DD\to CC\to DD\to CC\). Until the first change at \(CC\), visit \(n\), counted from zero, occurs at \(T_4+2n+1\). Both players start with the same three entries. While play alternates, their unrounded updates agree, and the $CC$ row does not change between $T_4+2n$ and $T_4+2n+1$.

During one traversal \(DD\to CC\to DD\), set the local departure date to zero. When \(D\) is greedy upon arrival at \(CC\) and \(C\) at the subsequent return to \(DD\), the unrounded updates are
\begin{equation}\label{eq:cycle-two-updates}
\begin{aligned}
 \widetilde Q_{i,1}(DD,C)&=(1-\alpha)\widetilde Q_{i,0}(DD,C)+\alpha[1+\delta \widetilde Q_{i,0}(CC,D)],\\
 \widetilde Q_{i,2}(CC,D)&=(1-\alpha)\widetilde Q_{i,0}(CC,D)+\alpha\delta \widetilde Q_{i,1}(DD,C).
\end{aligned}
\end{equation}
Subtracting each Q-value from its cycle return, \(1/(1-\delta^2)\) at \((DD,C)\) and \(\delta/(1-\delta^2)\) at \((CC,D)\), shows that one traversal multiplies the vector of these differences, in this order, by \(\mathbf M\) in \eqref{eq:replay-matrix}.

Starting with differences $(V(1,0)-\rho_C,0)^{\mathsf T}$, iterate the two affine maps in \eqref{eq:cycle-two-updates} for every $n\ge0$, keeping the $CC,C$ entry fixed. Write $\widetilde Q^{(n)}$ for these values after $n$ traversals. They agree with the unrounded learning path while the indicated actions are greedy and chosen. Thus
\begin{equation}\label{eq:general-replay}
\begin{aligned}
 \widetilde Q^{(n)}(CC,C)&=\rho_C+\delta V(0,1),\\
 \widetilde Q^{(n)}(CC,D)&=V(0,1)-(\mathbf M^n)_{21}[V(1,0)-\rho_C],\\
 \widetilde Q^{(n)}(CC,D)-\widetilde Q^{(n)}(CC,C)
 &=-\rho_C+\frac{\delta}{1+\delta}-(\mathbf M^n)_{21}[V(1,0)-\rho_C].
\end{aligned}
\end{equation}
By \eqref{eq:main-enter}, the last difference first becomes negative at some finite \(n^*\ge1\). After the joint experiment, the unrounded values of cooperation at \(DD\) and defection at \(CC\) remain positive through visit \(n^*\) by \eqref{eq:cycle-two-updates}. Thus \(C\) is strictly greedy at \(DD\) through the first switch at \(CC\).

Write \(\theta_C=\widetilde Q^{(0)}(CC,C)=\rho_C+\delta V(0,1)\) for the cooperation value at \(CC\), which stays fixed during alternation. Suppose \(\widetilde Q^{(n)}(CC,D)=\theta_C\) and \(\widetilde Q^{(n+1)}(CC,D)\ge \theta_C\). The \(CC,D\) update requires \(\delta\widetilde Q^{(n+1)}(DD,C)\ge \theta_C\), and
\[
 \delta[1+\delta\widetilde Q^{(n+1)}(CC,D)]-\theta_C
 \ge\delta-(1-\delta^2)\theta_C
 =\delta(1-\delta)-(1-\delta^2)\rho_C>0 .
\]
The next two updates give \(\delta\widetilde Q^{(n+2)}(DD,C)>\theta_C\) and \(\widetilde Q^{(n+2)}(CC,D)>\theta_C\). Induction preserves both inequalities, precluding a later crossing. Hence equality before \(n^*\) is possible only at \(n^*-1\). Lemma~\ref{lem:limiting-scores} transfers the strict comparisons to all sufficiently fine grids. If the actions at \(n^*-1\) agree, both players cooperate at that visit or at \(n^*\).

\proofpart{p4:replay-B}{A split choice at the preceding return}
Use the exact grid entries and the fixed action priorities at this return. Suppose \(i\) would cooperate and \(j\) defect at \(T_4+2n^*-1\). Instead, restart at \(T_3\) and prescribe \(DD\xrightarrow{j:D}C_iD\to DD\). On return, each player's cooperation advantage at \(DD\) differs by \(O(\eta)\) from the corresponding expression below, in the order \(i,j\).
\[
 V(1,0)-\alpha(1-\rho_C)>0,\qquad
 V(1,0)-\alpha[\rho_D+\delta V(0,1)]\ge(1-\alpha\rho_D)V(1,0)>0,
\]
since \(\alpha(1-\rho_C)<1\) and \(\alpha\rho_D<1\) by \eqref{eq:main-stay} and the initial parameter bounds. Both resume the two-cycle by Part~\ref{p4:release-A}. The \(C_iD\to DD\) target for player \(i\) falls by \(\alpha\delta(1-\rho_C)\), giving
\begin{equation}\label{eq:release-first}
 Q_{i,T_3+2}(C_iD,D)=V(0,1)-\alpha^2\delta(1-\rho_C)+O(\eta).
\end{equation}

Now repeat \(CC\xrightarrow{i:C}C_iD\to DD\to CC\) from \(n'\) recovered two-cycles. To verify each return, note that \(Q_i(C_iD,D)\le V(0,1)+O(\eta)\) initially by \eqref{eq:release-first}. Its update on \(C_iD\to DD\) targets \(\delta Q_i(DD,C)=V(0,1)+O(\eta)\) at the departure values. Hence player \(i\)'s experiment keeps \(Q_i(CC,C)\le\rho_C+\delta V(0,1)+O(\eta)<Q_i(CC,D)\). On recovery her played pair \((Q_i(CC,D),Q_i(DD,C))\) is therefore fixed by the two-cycle updates. For \(j\), each \(C_iD\to DD\) update targets \(\delta Q_j(DD,C)=V(0,1)+O(\eta)\) at the departure values. Thus \(Q_j(C_iD,D)=V(0,1)+O(\eta)\) throughout these returns, as at \(T_3\) and after the preliminary defection at \(DD\). By \eqref{eq:entry-partner-training} her next experiment-period update strictly raises \(Q_j(CC,D)\), while \(Q_j(CC,C)\) stays fixed. Monotonicity preserves her departure pair as a lower bound during recovery, so she too defects at \(CC\) and cooperates at \(DD\). Each recovery thus returns to a two-cycle. At its end the two played pairs are again within \(O(\eta)\) of their cycle returns. Iterating yields the exact comparisons
\begin{equation}\label{eq:replay-adjusted-j}
 Q_j(CC,D)\ge Q_{j,T_3}(CC,D),\qquad Q_j(CC,C)=Q_{j,T_3}(CC,C).
\end{equation}
At each recovered two-cycle, \(Q_i(DD,C)=V(1,0)+O(\eta)\) by Lemma~\ref{lem:collusion-foundations}(i). Each \(C_iD\to DD\) therefore multiplies \(V(0,1)-Q_i(C_iD,D)\) by \(1-\alpha\), up to \(O(\eta)\). The preceding \(CC,C\) update uses the difference before this multiplication. After \(n'\) repetitions, at recovery date \(\widetilde T_3\), iteration from \eqref{eq:release-first} gives
\begin{equation}\label{eq:tie-adjustment}
\begin{aligned}
 Q_{i,\widetilde T_3}(C_iD,D)&=V(0,1)-(1-\alpha)^{n'}\alpha^2\delta(1-\rho_C)+O(\eta),\\
 Q_{i,\widetilde T_3}(CC,C)&=\rho_C+\delta V(0,1)-n'(1-\alpha)^{n'-1}\alpha^3\delta^2(1-\rho_C)+O(\eta).
\end{aligned}
\end{equation}
Here \(\sum_{\tau=1}^{n'}(1-\alpha)^{n'-\tau}(1-\alpha)^{\tau-1}=n'(1-\alpha)^{n'-1}\). Choose \(n'\) so that
\[
\begin{aligned}
 0<n'(1-\alpha)^{n'-1}\alpha^3\delta^2(1-\rho_C)
 &<\widetilde Q^{(n^*-1)}(CC,D)-\widetilde Q^{(n^*)}(CC,D),\\
 (1-\alpha)^{n'}\alpha^2\delta(1-\rho_C)&<(1-\delta)V(0,1).
\end{aligned}
\]
Both corrections tend to zero. A split on arbitrarily fine grids requires \(\widetilde Q^{(n^*-1)}(CC,D)=\theta_C\), so the first right-hand side is positive by the strict crossing at \(n^*\). The second is positive since \(V(0,1)>0\). Fix such an \(n'\). For sufficiently small \(\eta\), the errors in \eqref{eq:tie-adjustment} are smaller than the strict margins above, giving
\begin{equation}\label{eq:replay-adjusted}
 \widetilde Q^{(n^*)}(CC,D)<Q_{i,\widetilde T_3}(CC,C)<\widetilde Q^{(n^*-1)}(CC,D),
 \qquad Q_{i,\widetilde T_3}(C_iD,D)>\delta V(0,1).
\end{equation}
\begin{equation}\label{eq:adjust-cycle-early}
\Qpair{Player \(i\) at \(T_3\)}{
 CC&\rho_C+\delta V(0,1)&V(0,1)\\
 C_iD&[\rho_C,0)&V(0,1)\\
 C_jD&[\rho_C,0)&V(0,1)\\
 DD&V(1,0)&d_\eta
}{Player \(i\) at \(\widetilde T_3\)}{
 CC&\Y{Q_{i,\widetilde T_3}(CC,C)}&\Y{V(0,1)}\\
 C_iD&[\rho_C,0)&\Y{Q_{i,\widetilde T_3}(C_iD,D)}\\
 C_jD&[\rho_C,0)&V(0,1)\\
 DD&\Y{V(1,0)}&d_\eta
}.
\end{equation}
\begin{equation}\label{eq:adjust-cycle-partner}
\Qpair{Player \(j\) at \(T_3\)}{
 CC&\rho_C+\delta V(0,1)&V(0,1)\\
 C_iD&[\rho_C,0)&V(0,1)\\
 C_jD&[\rho_C,0)&V(0,1)\\
 DD&V(1,0)&d_\eta
}{Player \(j\) at \(\widetilde T_3\)}{
 CC&\rho_C+\delta V(0,1)&\Y{V(0,1)}\\
 C_iD&[\rho_C,0)&\Y{V(0,1)}\\
 C_jD&[\rho_C,0)&V(0,1)\\
 DD&\Y{V(1,0)}&\Y{\alpha[\rho_D+\delta V(0,1)]}
}.
\end{equation}

Repeat Step~\ref{p4:release} with player \(j\) defecting at \(DD\). By \eqref{eq:replay-adjusted}, \(i\) retains the lower bound on \(Q_i(C_iD,D)\) used in Part~\ref{p4:release-A} and a smaller \(Q_i(CC,C)\), so her rankings persist. Player \(j\)'s \(Q_j(DD,D)\) starts higher but still below \(Q_j(DD,C)\), gaining at least \(\alpha(\rho_D-1)-O(\eta)\) per experiment until she switches. Part~\ref{p4:release-B} applies since \(Q_i(DD,D)=d_\eta\) and all asymmetric \(C\)-values are negative. Write \(\widetilde T_4\) for the resulting departure date from pure \(DD\).

Following joint cooperation at \(\widetilde T_4\), player \(i\)'s lower frozen \(C\)-value preserves defection before \(n^*-1\). The strict margins in \eqref{eq:replay-adjusted} give \(D\) at \(n^*-1\) and \(C\) at \(n^*\). For \(j\), \(Q_j(DD,C)\) agrees exactly at the two pure \(DD\) departures by Proposition~\ref{prop:collusion-defection}, \(Q_j(CC,C)\) is fixed, and \eqref{eq:replay-adjusted-j} and Part~\ref{p4:release-C} give
\[
 Q_{j,\widetilde T_4}(CC,D)\ge Q_{j,T_3}(CC,D)\ge Q_{j,T_4}(CC,D).
\]
Monotonicity on the common updates and the same priority at equality give \(D\) for \(j\) at \(n^*-1\). Her unrounded \(CC\) values at visit \(n^*\) still satisfy the strict comparison in \eqref{eq:general-replay}. Together with \eqref{eq:replay-adjusted}, this gives joint cooperation at \(\widetilde T_4+2n^*+1\) on sufficiently fine grids.

\proofpart{p4:replay-C}{Reaching a \(CC\) fixed point}
At the first \(CC\) self-loop, \(Q_i(CC,D)\le Q_i(CC,C)\le\rho_C+\delta V(0,1)+O(\eta)<V(1)\). Further self-loops weakly increase \(Q_i(CC,C)\) to its rounded fixed point and leave \(Q_i(CC,D)\) fixed. Let \(T_5\) be the first date at which both rounded \(CC,C\) entries are fixed. The whole state is then a \(CC\) fixed point. During replay, \(Q_i(DD,C)>d_\eta\) after the joint experiment, and its target is at most \(1+\delta V(0,1)=V(1,0)\) up to grid error. The departure date \(t\) in the next display is \(T_4\) on the original path and \(\widetilde T_4\) on the adjusted path. On the adjusted path, the early cooperator's \(CC,C\) entry is the value in \eqref{eq:tie-adjustment}. The other player's entry is unchanged.
\begin{equation}\label{eq:replay-permanent}
\Qpair{Pure \(DD\) at \(t\)}{
 CC&Q_{i,t}(CC,C)&V(0,1)\\
 C_iD&[\rho_C,0)&d_\eta\\
 C_jD&[\rho_C,0)&\frac{\alpha\delta \rho_D}{1-\alpha\delta^2}\\
 DD&\rho_C&d_\eta
}{\(CC\) fixed point at \(T_5\)}{
 CC&\Y{V(1)}&\Y{[d_\eta,\,Q_{i,t}(CC,C)]}\\
 C_iD&[\rho_C,0)&d_\eta\\
 C_jD&[\rho_C,0)&\frac{\alpha\delta \rho_D}{1-\alpha\delta^2}\\
 DD&\Y{(d_\eta,\,V(1,0)]}&d_\eta
}.
\end{equation}

\proofstep{6}{p4:prepare}{Obtain a prepared state}
\hypertarget{entry-preparation}{}%
Start from the \(CC\) fixed point at \(T_2\) or \(T_5\) and let the players take turns defecting in single perturbations. For a direct return, both players must cooperate at \(t+3\) on the path from Part~\ref{p4:first-A},
\[
 \underbrace{CC}_{t}\xrightarrow{j:D}\underbrace{C_iD}_{t+1}
 \to\underbrace{DD}_{t+2}\to\underbrace{CC}_{t+3},\qquad i\ne j .
\]
Greedy play then repeats \(CC\) until the Q-values reach a fixed point. The return to defection at \(CC\) followed by one period of mutual defection and cooperation thereafter is \(\bar\theta_D=\rho_D+\delta^2 V(1)\). At either departure, \(Q_i(CC,D)\le\bar\theta_D\), \(\max_{m\in\{CD,DC\}}Q_i(m,D)\le\delta V(1)\), and \(Q_i(DD,C)\le V(1)\), each up to \(O(\eta)\). The rounded update \eqref{eq:grid-update} preserves these upper bounds along the displayed moves and subsequent self-loops. The \(CC\) row on first return is
\begin{equation}\label{eq:entry-first-return-score}
\begin{aligned}
 Q_{i,t+3}(CC,C)&=(1-\alpha)V(1)+\alpha[\rho_C+\delta Q_{i,t}(C_iD,D)]+O(\eta),\\
 Q_{i,t+3}(CC,D)&=Q_{i,t}(CC,D),\\
 Q_{j,t+3}(CC,D)&=(1-\alpha)Q_{j,t}(CC,D)+\alpha[\rho_D+\delta Q_{j,t}(C_iD,D)]+O(\eta).
\end{aligned}
\end{equation}
The experimenter retains \(Q_j(CC,C)=V(1)+O(\eta)\), hence an advantage of at least \(V(1)-\bar\theta_D-O(\eta)=1+\delta-\rho_D-O(\eta)>0\). It suffices to check player \(i\). For either player \(i'\), the recovery updates are
\begin{equation}\label{eq:direct-return-rows}
\begin{aligned}
 Q_{i',t+2}(C_iD,D)&=(1-\alpha)Q_{i',t}(C_iD,D)+\alpha\delta Q_{i',t}(DD,C)+O(\eta),\\
 Q_{i',t+3}(DD,C)&=(1-\alpha)Q_{i',t}(DD,C)+\alpha[1+\delta\max_b Q_{i',t+2}(CC,b)]+O(\eta).
\end{aligned}
\end{equation}
On a direct return the maximum is \(Q_{i',t+3}(CC,C)\). Both displayed entries then remain fixed until the next departure.

\begin{claim}\label{cl:next-direct-return}
When the players take turns defecting in single perturbations, three consecutive direct returns imply a fourth.
\end{claim}
\par\noindent\textbf{Proof of the claim.}\enspace
Let \(i,j,i,j\) depart at \(t_0<t_1<t_2<t_3\), respectively. At \(t_0\) player \(i\)'s \(CC,C\) entry stays at \(V(1)+O(\eta)\). Thus the \(DD,C\) target is \(V(1)+O(\eta)\), giving \(Q_{i,t_0}(DD,C)\le Q_{i,t_1}(DD,C)+O(\eta)\). By \eqref{eq:direct-return-rows},
\[
 Q_{i,t_1}(C_jD,D)\le(1-\alpha)\delta V(1)+\alpha\delta Q_{i,t_1}(DD,C)+O(\eta).
\]
From departure at \(t_1\) up to departure at \(t_3\), only the return following \(t_1\) updates \(Q_i(C_iD,D)\), and only the experiment at \(t_2\) updates \(Q_i(CC,D)\). Hence \eqref{eq:entry-first-return-score} gives
\begin{equation}\label{eq:successive-returns}
\begin{aligned}
 Q_{i,t_3+3}(CC,C)&=(1-\alpha)Q_{i,t_1+3}(CC,C)\\
 &\quad+\alpha[(1-\alpha)V(1)+\alpha\rho_C+\alpha\delta^2Q_{i,t_1}(DD,C)]+O(\eta),\\
 Q_{i,t_3+3}(CC,D)&=(1-\alpha)Q_{i,t_1+3}(CC,D)
                  +\alpha[\rho_D+\delta Q_{i,t_1}(C_jD,D)]+O(\eta).
\end{aligned}
\end{equation}
At \(t_1+3\) player \(i\)'s cooperation advantage was nonnegative. Subtracting and using the bound on \(Q_{i,t_1}(C_jD,D)\) cancels the terms in \(Q_{i,t_1}(DD,C)\), giving
\[
\begin{aligned}
 \frac{Q_{i,t_3+3}(CC,C)-Q_{i,t_3+3}(CC,D)}{\alpha}
 &\ge (1-\alpha)(1-\delta^2)V(1)+\alpha\rho_C-\rho_D-O(\eta)\\
 &=1+\delta-\rho_D-\alpha(1+\delta-\rho_C)-O(\eta)>0 .
\end{aligned}
\]
The sign follows from \eqref{eq:main-stay}. The error is uniform over the four departures because each trip uses two recovery moves outside \(CC\), and each departure starts with \(Q_i(CC,C)=V(1)+O(\eta)\), independently of the number of intervening self-loops. \hfill\(\diamond\)\par

\proofpart{p4:prepare-A}{Three direct returns from \(T_5\)}\label{p4:cc-a}
Let \(2,1,2\) defect in turn. The cooperator starts with \(Q_i(CC,D)\le V(0,1)+O(\eta)\) by \eqref{eq:replay-permanent}. Before each test she has defected at most once, with target at most \(\bar\theta_D+O(\eta)\). Her asymmetric \(D\)-value is nonnegative. By \eqref{eq:entry-first-return-score} her cooperation advantage is at least
\[
\begin{aligned}
 &(1-\alpha)[V(1)-V(0,1)]+\alpha(\rho_C-\bar\theta_D)-O(\eta)\\
 &=\frac{1-\alpha(2+\delta)}{1-\delta^2}+\alpha(1+\delta-\rho_D+\rho_C)-O(\eta)>0.
\end{aligned}
\]
To verify the sign, \(\alpha(1+\delta)<\delta\) gives \((1-\alpha)(1+\delta)>1\), and \eqref{eq:main-stay} gives
\begin{equation}\label{eq:entry-margin}
 \alpha(2+\delta-\rho_C)<\alpha(2-\alpha)(1+\delta-\rho_C)<1+\delta-\rho_D<\delta .
\end{equation}
In particular, \(1-\alpha(2+\delta)>-\alpha\rho_C>0\). Since \(1/(1-\delta^2)>1\), the lower bound before rounding exceeds \(\alpha(1+\delta-\rho_D)>0\). All three returns are direct.

\proofpart{p4:prepare-B}{Three direct returns from \(T_2\)}\label{p4:cc-b}
Every orbit in the closed communicating class \(\mathcal C\) selected on this branch consists of a \(CC\) fixed point. By closure in the restricted graph, each single perturbation recovers to one of these fixed points.

\textbf{Repeated defections by player 2.}\phantomsection\label{p4:cc-b1} Let player~2 defect at each recovered \(CC\) fixed point until one recurs. On the closed path player~1 always cooperates at \(CC\) by Lemma~\ref{cl:arrow}. Player~2's strict advantage on return gives direct returns throughout. Every \(DD\) visit follows \(CD\to DD\), and each departure yields \(CC\to CD\). Let \(\Delta_C\) be the bound in \eqref{eq:delta-c} on the cooperator's unrounded \(CC\)-row loss after one defection. The lower-bound calculation of Claim~\ref{claim:alternation-prepare} on this visited row yields
\[
 Q_i(DD,C)\ge V(1)-\delta\Delta_C-O(\eta),\qquad
 Q_i(CD,D)\ge\delta[V(1)-\delta\Delta_C]-O(\eta).
\]

\textbf{One defection by player 1.}\phantomsection\label{p4:cc-b2} Let \(t_0\) be the date of player~1's defection and \(\hat t\) the recovery date. Set \(q_i=Q_{i,\hat t}(CC,D)\). From \(t_0+1\) through recovery only greedy actions are updated, so the minimum in the \(CC\) row cannot increase. Its terminal value is \(q_i\), hence
\begin{equation}\label{eq:entry-smaller-score}
 \max_{b}Q_{i,t}(CC,b)\ge q_i\quad(t_0<t\le\hat t),\qquad Q_{2,t_0+1}(CC,C)\ge q_2 .
\end{equation}
By \eqref{eq:main-stay}, \(\bar\theta_D<V(1)-\Delta_C\). Since \(q_i\le\bar\theta_D+O(\eta)\), the preceding bounds at \(t_0\) imply the following inequalities. By \eqref{eq:entry-smaller-score}, the $DD\to CC$ target is at least $1+\delta q_i$. As long as $Q_i(DD,C)\ge1+\delta q_i-c_Q\eta$, the $CD\to DD$ target is at least $\delta(1+\delta q_i)-\delta c_Q\eta$. Choose $c_Q$ large enough to cover the initial errors and satisfy $(1-\alpha+\alpha\delta)c_Q\eta+\eta/2\le c_Q\eta$. Induction up to $\hat t$ gives
\begin{equation}\label{eq:entry-recovery-levels}
 Q_{i,t}(DD,C)\ge1+\delta q_i-O(\eta),\qquad
 Q_{i,t}(CD,D)\ge\delta(1+\delta q_i)-O(\eta).
\end{equation}
Every \(DC,D\) update through the first \(DC\to DD\) after \(\hat t\) also targets at least \(\delta(1+\delta q_i)-O(\eta)\). Substituting \(\delta(1+\delta q_i)\) for the asymmetric-memory continuation value in the first line of \eqref{eq:entry-first-return-score} gives the following lower estimate up to \(O(\eta)\).
\begin{equation}\label{eq:entry-return-weight}
\begin{aligned}
 (1-\alpha)V(1)+\alpha[\rho_C+\delta^2(1+\delta q_i)]
 &=q_i+(1-\alpha\delta^3)[V(1)-\Delta_C-q_i]\\
 &>q_i+\frac{\bar\theta_D-q_i}{2-\alpha}.
\end{aligned}
\end{equation}
The margin is uniform because \(V(1)-\Delta_C>\bar\theta_D\), \(q_i\le\bar\theta_D+O(\eta)\), and \eqref{eq:entry-margin} gives \(\alpha<\delta/(2+\delta)<1/3\), so \((1-\alpha\delta^3)(2-\alpha)>1\).

\textbf{Defections by players 1, 2, and 1 at \(\hat t,t_1,t_2\).}\phantomsection\label{p4:cc-b3} Let \(t_1\) be the recovery date after the defection at \(\hat t\), and \(t_2\) the recovery date after the defection at \(t_1\). After \(n\) updates of \(DC,D\), its value at \(t_0\) has weight \((1-\alpha)^n\), and all rounding errors together are bounded by \((\eta/2)\sum_{\tau\ge0}(1-\alpha)^\tau=\eta/(2\alpha)\). Apply the affine \(CC,C\) update in \eqref{eq:entry-first-return-score} to this convex combination.
\begin{enumerate}[label=\textup{(\roman*)}]
\item At \(\hat t\), the old \(Q_{2,t_0}(DC,D)\) alone would give a \(C\)-value at least \(q_2-O(\eta)\), by \eqref{eq:entry-smaller-score}. At least one \(DC,D\) update since \(t_0\) puts weight at least \(\alpha\) on targets satisfying \eqref{eq:entry-return-weight}. Thus player~2's \(C\)-value at \(\hat t+3\) exceeds \(q_2\). This direct return updates \(DC,D\) once more.
\item At \(t_1\), player~1's \(CD,D\) still satisfies \eqref{eq:entry-recovery-levels}. Her resulting \(C\)-value exceeds \(q_1+(\bar\theta_D-q_1)/(2-\alpha)\) by a fixed margin. Her only intervening defection at \(\hat t\) gives a \(D\)-value at most \(q_1+\alpha(\bar\theta_D-q_1)+O(\eta)\). Since \(1/(2-\alpha)>\alpha\) and \(q_1\le\bar\theta_D+O(\eta)\), she cooperates on return.
\item At \(t_2\), at least two \(DC,D\) updates put total weight at least \(1-(1-\alpha)^2=\alpha(2-\alpha)\) on the improved targets. The experiment at \(t_1\) fixed this row, so \eqref{eq:entry-return-weight} gives player~2 a \(C\)-value exceeding \(q_2+\alpha(\bar\theta_D-q_2)\) by a fixed margin. Her only defection since \(\hat t\), at \(t_1\), bounds her \(D\)-value by the same expression plus \(O(\eta)\). This return is direct.
\end{enumerate}

\proofpart{p4:prepare-C}{Prepared state}
Continue alternating. Claim~\ref{cl:next-direct-return} gives direct returns indefinitely. Choose a recovery date \(T_6\) at which the same \(CC\) fixed point and the same next experimenter recur. The three frozen entries satisfy \eqref{eq:cooperative-prepared} because \(Q_i(DD,D)=d_\eta\) and both asymmetric \(C\)-values are negative, whereas \(\rho_C+\delta^2V(1)>0\) by the positive crossing value in \eqref{eq:general-replay}. Claim~\ref{claim:alternation-prepare} gives the remaining five bounds. Each pair of experiments in Steps~\ref{p4:start}, \ref{p4:first} and~\ref{p4:replay} starts in a pure \(DD\) first-order recurrent class. Between pairs, every single experiment starts on a recovered greedy orbit. Under \eqref{eq:graph-resistance} these single perturbations have zero first-order resistance, and each pair uses at most one unit of first-order resistance. Thus each passage to a distinct first-order recurrent class gives an edge of \(\mathcal G_2\), splitting at intervening first-order recurrent classes when necessary. From the prepared state, Proposition~\ref{prop:pure-cooperation} gives the remaining path to a pure \(CC\) second-order recurrent class.

For player \(i\), \(j\ne i\), the two branch comparisons use the grid allowance of \eqref{eq:cooperative-prepared} at \(T_6\).
\begin{equation}\label{eq:entry-prepared-end}
\Qpair{\(CC\) fixed point at \(T_2\)}{
 CC&V(1)&[V(0,1),\,\rho_D+\delta^2V(1)]\\
 C_iD&[\rho_C,0)&[V(0,1),\,\delta V(1)]\\
 C_jD&[\rho_C,0)&[V(0,1),\,\delta V(1)]\\
 DD&[V(1,0),\,V(1)]&d_\eta
}{Prepared \(CC\) at \(T_6\)}{
 CC&\Y{V(1)}&\Y{\le \rho_D+\delta^2V(1)}\\
 C_iD&[\rho_C,0)&\Y{[\delta V(1)-\delta^2\Delta_C,\,\delta V(1)]}\\
 C_jD&[\rho_C,0)&\Y{[\delta V(1)-\delta^2\Delta_C,\,\delta V(1)]}\\
 DD&\Y{[V(1)-\delta\Delta_C,\,V(1)]}&d_\eta
}.
\end{equation}
\begin{equation}\label{eq:entry-prepared-replay}
\Qpair{\(CC\) fixed point at \(T_5\)}{
 CC&V(1)&[d_\eta,\,\rho_C+\delta V(0,1)]\\
 C_iD&[\rho_C,0)&d_\eta\\
 C_jD&[\rho_C,0)&\frac{\alpha\delta \rho_D}{1-\alpha\delta^2}\\
 DD&(d_\eta,\,V(1,0)]&d_\eta
}{Prepared \(CC\) at \(T_6\)}{
 CC&\Y{V(1)}&\Y{\le \rho_D+\delta^2V(1)}\\
 C_iD&[\rho_C,0)&\Y{[\delta V(1)-\delta^2\Delta_C,\,\delta V(1)]}\\
 C_jD&[\rho_C,0)&\Y{[\delta V(1)-\delta^2\Delta_C,\,\delta V(1)]}\\
 DD&\Y{[V(1)-\delta\Delta_C,\,V(1)]}&d_\eta
}.
\end{equation}
\end{proof}

\subsection{Proof of Theorem~\ref{thm:main}}\label{pf:main}

\begin{proof}[\nopunct]
\(\rho_C>-\delta\) by \eqref{eq:entry-payoff-order}, and \(\rho_D<1-\delta\rho_C\) by \eqref{eq:main-pay}. Thus Proposition~\ref{prop:avoid} applies. Fix any closed communicating class \(\mathcal X\) of the positive-exploration chain on a sufficiently fine grid. By Definition~\ref{def:orders}, each \(X_2\in\mathcal R_2\) is the union of the first-order recurrent classes in a closed communicating class of \(\mathcal G_2\). Suppose some \(X_2\) contains no state with memory \(CC\). By Proposition~\ref{prop:avoid}, every \(X_1\in\mathcal R_1\) with \(X_1\subseteq X_2\) is pure \(DD\). By Proposition~\ref{prop:escape}, such an \(X_1\) reaches a first-order recurrent class \(X'_1\) contained in a pure \(CC\) second-order recurrent class. Closure gives \(X'_1\subseteq X_2\), a contradiction.

By Lemma~\ref{lem:support}, some \(X_2\) has positive mass under the limiting stationary distribution \(\mu_0\). Choose \(x\in X_2\) with \(m(x)=CC\). The same lemma gives \(\mu_0(CC)\ge\mu_0(x)>0\).
\end{proof}

\section{Payoff Regions and Tie-Breaking}\label{app:robustness}

\subsection{Two Sufficient Payoff Regions}\label{app:strip}

\begin{proof}[Proof of Remark~\ref{rem:payoff-regions}\textup{(i)}]
\proofstep{1}{strip:closure}{Payoffs and closure}
Together, $\rho_C>-\alpha/(1-\alpha)$ and \eqref{eq:small-learning-strip} imply \eqref{eq:main-pay}, \(\rho_C>-1/9\), and \(1+\delta-\rho_D>\delta(1+\rho_C)\). Thus \eqref{eq:main-stay} follows from
\[
 \alpha(2-\alpha)(1+\delta-\rho_C)
 \le \tfrac{2}{10}(2+\tfrac19)
 <\tfrac7{10}(1-\tfrac19)(1-\tfrac1{10})
 \le \delta(1+\rho_C)(1-\alpha\delta^3).
\]
\proofstep{2}{strip:iterate}{The entry coefficient}
In \eqref{eq:replay-matrix}, \(\mathbf M\) updates the deviations of the \((DD,C)\) and \((CC,D)\) entries from their cycle returns over one traversal of \(DD\to CC\to DD\). Set \(n=\lfloor1/\alpha\rfloor\). The \((2,1)\) entries of the first three powers of the nonnegative matrix \(\mathbf M-(1-\alpha)\mathbf I\) are
\[
 (1-\alpha)\alpha\delta,\quad
 (1-\alpha)(\alpha\delta)^3,\quad
 (1-\alpha)^2(\alpha\delta)^3+(1-\alpha)(\alpha\delta)^5 .
\]
In the binomial expansion of \(\mathbf M^n\), retain the terms involving these three powers and drop the positive summand proportional to \((\alpha\delta)^5\). Since \(\binom n2+\binom n3=n(n^2-1)/6\),
\[
 \frac{(\mathbf M^n)_{21}}{\delta}
 \ge n\alpha(1-\alpha)^n
 \left(1+\frac{(n^2-1)\alpha^2\delta^2}{6(1-\alpha)}\right).
\]
Now \((n^2-1)\alpha^2\ge1-2\alpha\) since \(n\ge1/\alpha-1\). Weighted AM--GM gives \(n\alpha=1-\alpha(1/\alpha-n)\ge(1-\alpha)^{1/\alpha-n}\). Hence
\begin{equation}\label{eq:strip-entry-coeff}
 \frac{(\mathbf M^n)_{21}}{\delta}\ge
 (1-\alpha)^{1/\alpha}
 \left(1+\frac{(1-2\alpha)\delta^2}{6(1-\alpha)}\right).
\end{equation}

\proofstep{3}{strip:cross}{Verify the strict crossing}
Dividing the right-hand side of \eqref{eq:main-enter} by \(\delta[(1-\delta^2)^{-1}-\rho_C]\) gives
\[
 \frac{(1-\delta)-\rho_C(1-\delta^2)/\delta}{1-\rho_C(1-\delta^2)}.
\]
This averages \(1-\delta\) and \(1/\delta\) with relative weights \(1\) and \(-\rho_C(1-\delta^2)\). Both values decrease with \(\delta\), and the weight on the larger decreases with either \(\rho_C\) or \(\delta\). The lower bound in \eqref{eq:strip-entry-coeff} increases with \(\delta\) and decreases with \(\alpha\), since \((1-2\alpha)/(1-\alpha)\) and \(\log(1-\alpha)/\alpha=-\int_0^1(1-\alpha z)^{-1}\,dz\) both decrease. It suffices to check \((\alpha,\delta,\rho_C)=(1/10,7/10,-1/9)\), where
\[
 \left(\tfrac9{10}\right)^{10}\left(1+\tfrac{49}{675}\right)
 >\frac{(1+7/10)^{-1}+(1/9)/(7/10)}
          {(1-(7/10)^2)^{-1}+1/9}.
\]
\end{proof}

\begin{proof}[Proof of Remark~\ref{rem:payoff-regions}\textup{(ii)}]
At $\delta=1$, the common bound on $\rho_C$ and the two inequalities in part~\textup{(ii)} give \eqref{eq:main-pay} and \eqref{eq:main-stay} with strict inequality. By continuity, both hold for $\delta$ sufficiently close to one. For \eqref{eq:main-enter}, take $n=1$. Since $(\mathbf M)_{21}=\alpha(1-\alpha)\delta$,
\[
 (\mathbf M)_{21}\left(\frac{1}{1-\delta^2}-\rho_C\right)\longrightarrow\infty,
 \qquad \frac{\delta}{1+\delta}-\rho_C\longrightarrow\tfrac12-\rho_C
 \qquad(\delta\uparrow1).
\]
Theorem~\ref{thm:main} now applies.
\end{proof}

\subsection{Random Tie-Breaking}\label{sec:prescribed}

\begin{proof}
Under the full-support rule of Remark~\ref{rem:random-ties}, each player assigns positive probability to every maximizing action and the players draw independently given the state.
\proofstep{1}{random:rule}{A deterministic rule with the same zero-order recurrent classes}
\proofpart{random:rule-A}{Exceptional discounts}
For each player \(i\) and memory \(m\), consider the simple cycles \(m=m_0\to\cdots\to m_\ell=m\), where \(m_{t+1}=\boldsymbol a_t\). Starting at \(m_0\), player \(i\)'s discounted return from repeating the cycle is given by \eqref{eq:cycle-return},
\[
 V\bigl(\pi_i(\boldsymbol a_0),\ldots,\pi_i(\boldsymbol a_{\ell-1})\bigr).
\]
Group these returns by the first action \(a_{i,0}\in\{C,D\}\). Both groups are nonempty. For two cycles in different groups, clearing denominators in the difference of their returns gives a polynomial in \(\delta\). Its constant term is the difference between the first payoffs, one in \(\{1,\rho_C\}\) and the other in \(\{\rho_D,0\}\). These sets are disjoint. The polynomial therefore has finitely many roots. Taking the union over players, memories and pairs of cycles gives a finite exceptional set. Fix \(\delta\in(0,1)\) outside this set. At a tie, compute the distance from the tied Q-value to each action's group of returns. Select the action with the larger distance, choosing \(C\) if the distances are equal.

\proofpart{random:rule-B}{Periodic orbits}
For each player and memory, rank an action by its Q-value and, at equality, by whether the rule selects it at that value. An unplayed action retains both coordinates. The ordering argument in Lemma~\ref{cl:arrow} therefore gives a simple memory cycle on every periodic orbit. If a tie occurred at a visited memory, the distance from the tied Q-value to the selected group would be at least half the minimum distance between the two groups, by the triangle inequality. But the cycle return belongs to the selected group and differs from the tied value by at most \(\eta/[2\alpha(1-\delta)]\) by \eqref{eq:cycle-values}. The two finite groups are disjoint at each player and memory, so on sufficiently fine grids all choices at visited memories are strict. Every periodic orbit of the selected rule is therefore closed under full support. Conversely, following the rule within a full-support zero-order recurrent class reaches one of these orbits. Since the orbit is closed under full support and the class communicates, it equals the class.

\proofstep{2}{random:singleton}{Strict defection at asymmetric memories}
Let \(X_1\) be a full-support first-order recurrent class avoiding \(CC\). Retain both single perturbations at each orbit, following the selected rule during recovery. Under full support, the prescribed recovery has positive probability and the initial experiment is the only move of positive resistance. First-order closure therefore puts the recovered orbit in \(X_1\). In the restricted graph, edges run from the departure orbit to the recovered orbit (Appendix~\ref{par:restricted-experiments}). Each of its closed communicating classes gives a selected-rule pure \(DD\) singleton by Propositions~\ref{prop:avoid} and~\ref{prop:collusion-defection}, whose proofs need only a fixed priority at each tied value.

\begin{claim}\label{cl:fullsupport-dd}
If a pure \(DD\) first-order recurrent class under the selected rule is a singleton and both players strictly prefer \(D\) at both asymmetric memories there, the same singleton is a first-order recurrent class under full support.
\end{claim}
\par\noindent\textbf{Proof.}\enspace
Write \(C_iD\) for the memory in which only player \(i\) cooperated (Part~\ref{def:asymmetric-memory} of Appendix~\ref{pf:prop1}). Either single perturbation follows \(DD\xrightarrow{i:C}C_iD\to DD\). At a \(DD\) fixed point, both players' \(DD,D\) entries equal the defection floor \(d_\eta\) (Lemma~\ref{lem:collusion-foundations}\textup{(ii)}). By \eqref{eq:pure-dd}, both \(C\)-values at \(DD\) start at \(\rho_C+O(\eta)\). The experiment updates one toward \(\rho_C+\delta d_\eta\), so both remain strictly below \(d_\eta\) at the return, while the \(D\)-values stay at least \(d_\eta\). Every recovery therefore follows the selected rule back to the singleton.\hfill\(\diamond\)\par

\proofpart{random:singleton-A}{Ties at \(C_iD\)}
First resolve all ties of player \(i\) at \(m=C_iD\) for \(i=1,2\). Then resolve any remaining tie at \(m=C_jD\), where \(j\ne i\).
\begin{equation}\label{eq:ties-asymmetric}
 \begin{aligned}
  m=C_iD\quad &DD\xrightarrow{i:C} C_iD\longrightarrow C_iD,\\
  m=C_jD\quad &DD\xrightarrow{j:C} C_jD\longrightarrow C_iD .
 \end{aligned}
\end{equation}
Start each correction at a selected-rule singleton at local date \(0\). At date \(1\), the memory is \(m\), player \(i\) chooses \(C\) at the tie, and \(j\) chooses \(D\) greedily. Only the first move costs an experiment. The asymmetric rows still have their initial values, with \(Q_{i,0}(m,C)=Q_{i,0}(m,D)\ge d_\eta\) and \(\max_{b}Q_{i,0}(C_iD,b)=d_\eta=O(\eta)\). Thus
\begin{equation}\label{eq:ties-row-update}
 Q_{i,2}(m,C)=
 \bigl[(1-\alpha)Q_{i,0}(m,D)+\alpha(\rho_C+\delta d_\eta)\bigr]_{\mathrm{grid}}
 \le Q_{i,0}(m,D)+\alpha\rho_C+O(\eta).
\end{equation}
When \(m=C_iD\), the tied value is \(d_\eta\). The same-player recovery and single perturbations of Step~\ref{p4:start} in Appendix~\ref{pf:prop4} yield a selected-rule singleton with \(Q_i(C_iD,C)<d_\eta\). Resolving the other player's own-memory tie preserves this inequality. An initially strict own-memory ranking already satisfies it.

\proofpart{random:singleton-B}{Ties at \(C_jD\)}
For \(m=C_jD\), each player's \(C\)-value at her own asymmetric memory is strictly below \(d_\eta\). The defection floor therefore preserves the strict rankings used in Part~\ref{p4:start-B} of Appendix~\ref{pf:prop4}. Player \(i\) therefore defects at \(C_jD\) during these recoveries, leaving the corrected \(C\)-value fixed. At every recovered singleton,
\[
 Q_i(C_iD,D)=d_\eta,\qquad Q_i(C_jD,D)=\frac{\alpha\delta\rho_D}{1-\alpha\delta^2}+O(\eta).
\]
By \eqref{eq:ties-row-update}, the corrected \(C\)-value is at most \(\alpha\delta\rho_D/(1-\alpha\delta^2)+\alpha\rho_C+O(\eta)\). Later updates to it target \(\rho_C+O(\eta)\), below the same bound since \(\rho_C<\alpha\rho_C<0\). At every subsequent recovered singleton, \(Q_i(C_jD,D)-Q_i(C_jD,C)\ge-\alpha\rho_C-O(\eta)>0\).

For player \(i\), let \(m'\) be the other asymmetric memory and \(T\) the date of the recovered singleton after the intervening single perturbations. When \(m=C_iD\), only \(DD\) and \(m\) are visited. When \(m=C_jD\), player \(i\) defects at \(m'=C_iD\) during recovery. Yellow marks entries updated between dates \(0\) and \(T\), as in \eqref{eq:p1-own-endpoint}.
\begin{equation}\label{eq:ties-endpoints}
\Qpair{Selected-rule singleton, date \(0\)}
 {CC&Q_{i,0}(CC,C)&Q_{i,0}(CC,D)\\
  m &Q_{i,0}(m,D)&Q_{i,0}(m,D)\\
  m'&Q_{i,0}(m',C)&Q_{i,0}(m',D)\\
  DD&Q_{i,0}(DD,C)&d_\eta}
 {Recovered singleton, date \(T\)}
 {CC&Q_{i,0}(CC,C)&Q_{i,0}(CC,D)\\
  m&\Y{Q_{i,2}(m,C)}&\Y{Q_{i,T}(m,D)}\\
  m'&Q_{i,0}(m',C)&\begin{array}{@{}c@{}}Q_{i,0}(m',D)\ (m=C_iD)\\\Y{d_\eta\ (m=C_jD)}\end{array}\\
  DD&\Y{Q_{i,0}(DD,C)}&\Y{d_\eta}}
\end{equation}
Both \(DD\) entries equal their departure values at the recovered singleton. The \(D\)-value equals \(d_\eta\), and Step~\ref{p1:partner} of Appendix~\ref{pf:prop1} identifies the \(C\)-value at every pure \(DD\) singleton as the greatest grid fixed point for the target \(\rho_C+\delta d_\eta\). The partner follows the corresponding recovery of Step~\ref{p4:start}, including her possible cooperation at \(m'\) when \(m=C_jD\). Strict rankings require no correction. Within at most four corrections, each followed by single perturbations in \(X_1\), Claim~\ref{cl:fullsupport-dd} gives a closed singleton in \(\mathcal G_1\). Communication forces \(X_1\) to equal it.

\proofstep{3}{random:entry}{Entry into pure cooperation}
\proofpart{random:entry-A}{Negative asymmetric \(C\)-values}
Apply the pairs of Step~\ref{p4:start}. Between pairs, resolve any ties at the recovered selected-rule singleton by \eqref{eq:ties-asymmetric}. Claim~\ref{cl:fullsupport-dd} gives the next full-support first-order departure. The \(CC\) rows remain fixed. Each targeted nonnegative \(C\)-value decreases by at least \(-\alpha\rho_C/2>0\) on a fine grid because its target is \(\rho_C+\delta d_\eta\). Other asymmetric cooperation updates target \(\rho_C+O(\eta)\), so nonnegative values cannot rise and negative ones stay negative by monotone rounding. Finitely many pairs give \eqref{eq:calibration-final}.

\proofpart{random:entry-B}{Joint cooperation and recovery}
After joint cooperation at \(DD\), follow Step~\ref{p4:first}. Each prescribed finite greedy recovery has positive probability. If recovery reaches a \(CC\) fixed point, proceed to Step~\ref{p4:prepare}. On the two-cycle branch, Steps~\ref{p4:train}--\ref{p4:release} reach a pure \(DD\) singleton with negative asymmetric \(C\)-values. Condition~\eqref{eq:main-stay} gives \(\alpha<\delta/(1+\delta)<1/2\), hence \(d_\eta\ge0\) by Lemma~\ref{lem:collusion-foundations}\textup{(ii)}. Claim~\ref{cl:fullsupport-dd} therefore permits the second joint experiment. If choices split at the visit preceding the strict crossing, the defector's \(C\)-value agrees on the original and adjusted paths. At equality the same priority applies, as required by Step~\ref{p4:replay}. By Step~\ref{p4:prepare}, either route reaches a prepared state, a \(CC\) fixed point satisfying the grid bounds in \eqref{eq:cooperative-prepared}. The strict comparisons in Lemma~\ref{lem:punishment-stay} give closure under full support, and Proposition~\ref{prop:pure-cooperation} gives entry into a pure \(CC\) second-order recurrent class.

\proofstep{4}{random:mass}{Limiting mass}
Steps~\ref{random:singleton}--\ref{random:entry} exclude any second-order recurrent class avoiding \(CC\). Lemma~\ref{lem:support} gives positive limiting stationary frequency \(\mu_0(CC)>0\), as in Appendix~\ref{pf:main}. Corollary~\ref{cor:cooling} also applies. With fixed tie probabilities, each transition probability remains a polynomial in \(\varepsilon\). Steps~\ref{random:singleton}--\ref{random:entry} give the first-order classification and escape from pure \(DD\) used in part~\textup{(ii)}. For part~\textup{(i)}, the existence construction in Step~\ref{p1:exist} places all four asymmetric \(C\)-values strictly below the defection floor. Claim~\ref{cl:fullsupport-dd} thus supplies a full-support pure \(DD\) singleton in every \(\mathcal X\). The pure \(CC\) class reached in Step~\ref{random:entry} has strict single-perturbation recoveries by Lemma~\ref{lem:punishment-stay}.
\end{proof}

\section{Exploration Schedules}\label{app:exploration-schedules}

\subsection{Asymptotically Constant Exploration}\label{app:positive-exploration}
\begin{proof}
Fix a closed communicating class $\mathcal X$ of the positive-exploration chain and $x_0\in\mathcal X$. As in Remark~\ref{rem:stationary-frequencies}, $\mu_\varepsilon$ is the stationary distribution on $\mathcal X$ when the exploration rate is fixed at $\varepsilon$. Suppose $\varepsilon_t\to\varepsilon\in(0,1)$. For each $y\in\mathcal X$, the strong law for bounded martingale differences gives
\[
 \frac1T\sum_{t=0}^{T-1}
 \bigl[\mathbf{1}\{x_{t+1}=y\}-P_{\varepsilon_t}(x_t,y)\bigr]
 \longrightarrow0\qquad\text{almost surely}.
\]
Replacing $x_{t+1}$ by $x_t$ in the indicator changes the average by at most $1/T$. Since $\mathbf P_{\varepsilon_t}\to\mathbf P_\varepsilon$ entrywise and $\mathcal X$ is finite, replacing $P_{\varepsilon_t}(x_t,y)$ by $P_\varepsilon(x_t,y)$ changes the average by $o(1)$. Thus every subsequential limit $\boldsymbol\nu$ of the empirical frequency vectors satisfies $\boldsymbol\nu=\boldsymbol\nu\mathbf P_\varepsilon$ almost surely. Uniqueness of the stationary distribution on $\mathcal X$ gives $\boldsymbol\nu=\mu_\varepsilon$. Summing the limiting frequencies over $y$ with $m(y)=CC$ gives $\mu_\varepsilon(CC)$.
\end{proof}

\subsection{Proof of Corollary~\ref{cor:cooling}}\label{app:cooling}
\begin{proof}[\nopunct]
\textbf{(i) Fast decay.} Fix $x_0\in\mathcal X$ and $m\in\{CC,DD\}$. It suffices that $\sum_{t\ge0}\varepsilon_t^2<\infty$, which follows from $\varepsilon_t^2\le c^2t^{-2\lambda}$ with $2\lambda>1$. For $m=DD$, take the pure $DD$ singleton constructed in Step~\ref{p1:exist} of the proof of Proposition~\ref{prop:collusion-defection}. For $m=CC$, take a first-order recurrent class of prepared $CC$ states in the pure $CC$ second-order recurrent class reached by Proposition~\ref{prop:escape}. In either case the chosen first-order recurrent class $X_1$ consists entirely of states with memory $m$.

Greedy play stays in $X_1$. After a single experiment, greedy recovery returns to $X_1$ by first-order closure (Definition~\ref{def:order-k-graph}). Under fixed priorities the greedy path cannot repeat a state before it returns, so recovery takes at most $|\mathcal X|$ periods. Under full-support tie-breaking, the same bound holds from every state of the chosen $X_1$, since all greedy choices along recovery are strict (Claim~\ref{cl:fullsupport-dd} for $DD$ and Step~\ref{p3:one} of Appendix~\ref{pf:prop3} for $CC$). Once $0<\varepsilon_t<1$, every finite path within the communicating class $\mathcal X$ has positive probability from its starting state. Thus $X_1$ can be reached with positive probability and greedy play can stay there until any sufficiently late date $t_0$. In particular, $\Pr(x_{t_0}\in X_1\mid x_0)>0$.

Conditional on $x_{t_0}\in X_1$, the probability of two experiments at the same date or within $|\mathcal X|$ periods of one another after the start of date $t_0$ is at most
\[
 \sum_{t\ge t_0}\varepsilon_t^2+
 4\sum_{\tau=1}^{|\mathcal X|}\sum_{t\ge t_0}\varepsilon_t\varepsilon_{t+\tau}
 \le (1+4|\mathcal X|)\sum_{t\ge t_0}\varepsilon_t^2,
\]
by independence and Cauchy--Schwarz. Choose $t_0$ so the bound is less than one. With positive probability play then returns to $X_1$ between successive experiments. Each experiment accounts for at most $|\mathcal X|$ dates with $m_t\ne m$. The strong law for the independent experiment draws and $T^{-1}\sum_{t<T}2\varepsilon_t\to0$ imply that experiments per period converge to zero almost surely. Hence on this positive-probability event $T^{-1}\sum_{t<T}\mathbf{1}\{m_t=m\}\to1$ almost surely.

For the exponential schedule, $\sum_t\varepsilon_t<\infty$. Conditional on $x_{t_0}\in X_1$, the probability of no further experiments is $\prod_{t\ge t_0}(1-\varepsilon_t)^2>0$. On that event $m_t=m$ for every $t\ge t_0$.

\textbf{(ii) Slow decay.} Put $f(x)=\mathbf{1}\{m(x)=CC\}$. Condition on the state at the start of the positive, nonincreasing tail. A finite time shift preserves the limiting frequencies and the power bounds after increasing $c$ if necessary.

\textbf{Resetting to a state.} For $y\in\mathcal X$ and $k\in\{1,2,3\}$, reset to $y$ with probability $\varepsilon^k/(1+\varepsilon^k)$ and otherwise use $\mathbf P_\varepsilon$. The stationary distribution of this chain is row $y$ of $\mathbf K_\varepsilon^{(k)}$. The stationarity equations give
\begin{equation}\label{eq:cool-reset}
 \mathbf K_\varepsilon^{(k)}=\varepsilon^k[(1+\varepsilon^k)\mathbf I-\mathbf P_\varepsilon]^{-1},
 \qquad
 (\mathbf I-\mathbf P_\varepsilon)\mathbf K_\varepsilon^{(k)}
 =\varepsilon^k(\mathbf I-\mathbf K_\varepsilon^{(k)}).
\end{equation}
Every entry of $\mathbf K_\varepsilon^{(k)}$ is bounded and rational, so $\mathbf K_0^{(k)}=\lim_{\varepsilon\downarrow0}\mathbf K_\varepsilon^{(k)}$ exists. The reset chain retains every original transition of positive probability, so it is irreducible on $\mathcal X$. A transition to $y$ has resistance equal to the smaller of $k$ and its original resistance. Every other transition keeps its original resistance. The tree argument of Lemma~\ref{lem:support} applies.

\textbf{Time spent in second-order recurrent classes.} We show that the fraction of dates outside $\bigcup\mathcal R_2$, the union of the second-order recurrent classes in $\mathcal X$, tends to zero. A cost-three reset preserves all paths of cost at most two. The greedy graph $\mathcal G_0$ and the single-perturbation graph $\mathcal G_1$ are therefore unchanged. Since $r_1$ counts experiments beyond the first (Section~\ref{sec:orders}), the reset also preserves every value of $r_1$ equal to zero or one. By \eqref{eq:graph-resistance}, these values determine $\mathcal E_2$. Hence Lemma~\ref{lem:support} gives
\[
 \mathbf K_0^{(3)}\mathbf{1}_{\mathcal X\setminus\bigcup\mathcal R_2}=0,
 \qquad
 u_t^{(3)}:=\mathbf K_{\varepsilon_t}^{(3)}\mathbf{1}_{\mathcal X\setminus\bigcup\mathcal R_2}
 =O(\varepsilon_t)
\]
uniformly on the finite set $\mathcal X$, by rationality. The coordinates of $u_t^{(3)}/\varepsilon_t$ are bounded and eventually monotone, since they are rational in $\varepsilon_t$. Their products with the bounded nonincreasing weights $t^{2\lambda-1}$ therefore have finite total variation. By \eqref{eq:cool-reset} and conditioning at each date,
\[
 \begin{aligned}
 \mathbb{E}\sum_{t=1}^T t^{2\lambda-1}\varepsilon_t^2
               \mathbf{1}\{x_t\notin\bigcup\mathcal R_2\}
 &=\mathbb{E}\sum_{t=1}^T
    t^{2\lambda-1}\left[\frac{u_t^{(3)}(x_t)-u_t^{(3)}(x_{t+1})}{\varepsilon_t}
       +\varepsilon_t^2u_t^{(3)}(x_t)\right]\\
 &=O\!\left(1+\sum_{t\ge1} t^{2\lambda-1}\varepsilon_t^3\right)<\infty .
 \end{aligned}
\]
The first term telescopes with an error bounded by the total variation just obtained. The second is summable since $t^{2\lambda-1}\varepsilon_t^3\le c^3t^{-1-\lambda}$. Since $t^{2\lambda-1}\varepsilon_t^2\ge 1/(c^2t)$ eventually, monotone convergence and Kronecker's lemma give
\begin{equation}\label{eq:cool-critical-time}
 \sum_{t\ge1}\frac{\mathbf{1}\{x_t\notin\bigcup\mathcal R_2\}}{t}<\infty
 \quad\Longrightarrow\quad
 \frac1T\sum_{t<T}\mathbf{1}\{x_t\notin\bigcup\mathcal R_2\}\to0
 \quad\text{almost surely}.
\end{equation}

Next fix $y\in X_1\subseteq X_2$, with $X_1\in\mathcal R_1$ and $X_2\in\mathcal R_2$. If $X_1$ avoided $CC$, Proposition~\ref{prop:avoid} would make it pure $DD$. By Proposition~\ref{prop:escape}, it would reach a pure $CC$ second-order recurrent class in $\mathcal G_2$. Closure forces that class to equal $X_2$, contradicting $X_1\subseteq X_2$. Thus every first-order constituent of every second-order recurrent class contains a state with memory $CC$. With a cost-one reset to $y$, every zero-order recurrent class can reach the one containing $y$. Any one-experiment path using a reset spends its entire cost on that reset and ends in the zero-order recurrent class containing $y$. Every newly available first-order edge ends in $X_1$, and each original first-order edge from a constituent of $X_1$ ends in $X_1$. Thus $X_1$ is the unique first-order recurrent class of the reset chain. Lemma~\ref{lem:support} yields $\min_{y\in\bigcup\mathcal R_2}(\mathbf K_0^{(1)}f)(y)>0$.

\textbf{Averaging along the realized path.} Write $v_t=\mathbf K_{\varepsilon_t}^{(1)}f/\varepsilon_t$. By \eqref{eq:cool-reset},
\[
 (\mathbf I-\mathbf P_{\varepsilon_t})v_t
   = f-\mathbf K_{\varepsilon_t}^{(1)}f,\qquad
 \|v_t\|_\infty\le 1/\varepsilon_t=O(t^\lambda).
\]
For $p=1,2$, each coordinate of the entrywise power $v_t^p$ is eventually monotone because it is rational in $\varepsilon_t$. On the finite state space, telescoping therefore gives
\[
 \left|\sum_{t<T}\big[v_t^p(x_t)-v_t^p(x_{t+1})\big]\right|
 \le 2\max_{t<T}\|v_t\|_\infty^p+
     \sum_{t=1}^{T-1}\|v_t^p-v_{t-1}^p\|_\infty=O(T^{p\lambda}).
\]
The sum $S_T=\sum_{t<T}[v_t(x_{t+1})-(\mathbf P_{\varepsilon_t}v_t)(x_t)]$ is a martingale. Its date-$t$ conditional increment variance is at most $[(\mathbf P_{\varepsilon_t}-\mathbf I)v_t^2](x_t)+2\|v_t\|_\infty$, since $\|v_t-\mathbf P_{\varepsilon_t}v_t\|_\infty\le1$. Taking expectations and applying the preceding bound for $p=2$ gives $\mathbb E[S_T^2]=O(T^{2\lambda}+T^{1+\lambda})$. As $\lambda\le1/2$, the martingale maximal inequality yields
\[
 \sum_{n\ge1}\mathbb E\!\left[
       2^{-2n}\max_{T\le2^n}|S_T|^2\right]
 \le 4\sum_{n\ge1}2^{-2n}\mathbb E[S_{2^n}^2]<\infty .
\]
Thus $S_T/T\to0$ almost surely, by taking $2^{n-1}<T\le2^n$. Using the telescoping bound for $p=1$ now gives
\begin{equation}\label{eq:cool-average}
 \frac1T\sum_{t<T}\big[f(x_t)-(\mathbf K_{\varepsilon_t}^{(1)}f)(x_t)\big]
 =\frac{S_T+O(T^\lambda)}{T}\longrightarrow0
 \quad\text{almost surely}.
\end{equation}
By \eqref{eq:cool-critical-time}, the fraction of dates outside $\bigcup\mathcal R_2$ vanishes almost surely. Uniform convergence on $\mathcal X$ and the positive minimum on $\bigcup\mathcal R_2$ therefore give
\[
 \liminf_{T\to\infty}\frac1T\sum_{t<T}\mathbf{1}\{m_t=CC\}
 =\liminf_{T\to\infty}\frac1T\sum_{t<T}(\mathbf K_{\varepsilon_t}^{(1)}f)(x_t)
 \ge\min_{y\in\bigcup\mathcal R_2}(\mathbf K_0^{(1)}f)(y)>0
 \quad\text{almost surely}.
\]

\textbf{General monotone schedules.} We now characterize when a limiting $DD$ frequency of one has probability zero. Fix $x_0\in\mathcal X$ and any eventually positive, nonincreasing schedule $\varepsilon_t\to0$. A cost-two reset preserves all paths of cost at most one. Thus $\mathcal G_0$ and $\mathcal G_1$ are unchanged. The reset can only lower $r_1$, and each original path whose $r_1$-cost is one still costs one if it connects distinct first-order recurrent classes, since no path of $r_1$-cost zero leaves such a class. Thus \eqref{eq:graph-resistance} preserves every original edge of $\mathcal G_2$. From any vertex of a closed communicating class of the new $\mathcal G_2$, follow an original path to an original closed communicating class. Closure keeps the path and every vertex reachable from its endpoint in the new class. Thus the new class contains the entire original closed class. By the proof of Theorem~\ref{thm:main}, the union of the constituents of the original closed class contains a state with memory $CC$. Lemma~\ref{lem:support} now gives
\begin{equation}\label{eq:cool-order-two}
 \min_{y\in\mathcal X}(\mathbf K_0^{(2)}f)(y)>0 .
\end{equation}
Suppose $W_T:=\sum_{t<T}\varepsilon_t^2\to\infty$. Write $u_t^{(2)}=\mathbf K_{\varepsilon_t}^{(2)}f$ and write $\mathbb{E}_{t_0}[\cdot]$ for expectation conditional on the history through date $t_0$, before the actions at that date. The coordinates of $u_t^{(2)}$ have finite total variation on the monotone tail because they are bounded rational functions of $\varepsilon_t$. By \eqref{eq:cool-reset},
\[
 \left|\mathbb{E}_{t_0}\sum_{t=t_0}^{T-1}\varepsilon_t^2[f(x_t)-u_t^{(2)}(x_t)]\right|
 =\left|\mathbb{E}_{t_0}\sum_{t=t_0}^{T-1}[u_t^{(2)}(x_t)-u_t^{(2)}(x_{t+1})]\right|
 \le 2+\sum_{t\ge t_0}\|u_{t+1}^{(2)}-u_t^{(2)}\|_\infty .
\]
Divide by $W_T$. The finite prefix vanishes and $u_t^{(2)}\to\mathbf K_0^{(2)}f$ uniformly. Conditional reverse Fatou and \eqref{eq:cool-order-two} give
\[
 \mathbb{E}_{t_0}\!\left[\limsup_{T\to\infty}\frac{\sum_{t<T}\varepsilon_t^2 f(x_t)}{W_T}\right]
 \ge \limsup_{T\to\infty}\mathbb{E}_{t_0}\!\left[\frac{\sum_{t<T}\varepsilon_t^2 f(x_t)}{W_T}\right]
 \ge \min_{y\in\mathcal X}(\mathbf K_0^{(2)}f)(y)>0 .
\]
As $t_0\to\infty$, martingale convergence gives the same lower bound for the weighted upper limit almost surely. Summation by parts gives
\[
 \sum_{t<T}\varepsilon_t^2 f(x_t)
 =\varepsilon_{T-1}^2\sum_{t<T}f(x_t)
  +\sum_{\tau=1}^{T-1}(\varepsilon_{\tau-1}^2-\varepsilon_\tau^2)\sum_{t<\tau}f(x_t).
\]
On the monotone tail the coefficients are nonnegative, and taking $f\equiv1$ gives $W_T$. After division by $W_T$, every fixed prefix has vanishing weight. Thus the unweighted $CC$ frequency has at least the same upper limit. Since $\mathbf{1}\{m_t=DD\}\le1-f(x_t)$, the square-summability argument in part~\textup{(i)} supplies the converse and gives
\[
 \Pr\!\left(\lim_{T\to\infty}\frac1T\sum_{t=0}^{T-1}\mathbf{1}\{m_t=DD\}=1\,\middle|\,x_0\right)=0
 \quad\Longleftrightarrow\quad
 \sum_{t\ge0}\varepsilon_t^2=\infty .\qedhere
\]
\end{proof}

\end{document}